%% file: main.tex
\documentclass[11pt,a4paper,twoside]{article}
\usepackage[inner=25mm,outer=25mm,top=28mm,bottom=26mm,headheight=15pt,headsep=13pt]{geometry}
\usepackage{amsmath,amssymb,amsthm,mathtools,mathrsfs,bm}
\usepackage{graphicx,booktabs,array,float,microtype,xcolor}
\usepackage[shortlabels]{enumitem}
\usepackage{caption,fancyhdr,needspace}
\usepackage[round,authoryear]{natbib}
\usepackage[hypertexnames=false,bookmarksdepth=3,bookmarksopen=false]{hyperref}
\definecolor{linkink}{RGB}{22,68,103}
\hypersetup{
  colorlinks=true,linkcolor=linkink,citecolor=linkink,urlcolor=linkink,
  pdfauthor={Zhenhao Gong and Min Seong Kim},
  pdftitle={Bootstrap Inference for Interactive Fixed Effects Models under Heteroskedasticity and Serial Dependence},
  pdfkeywords={Interactive fixed effects, block wild bootstrap, serial dependence, incidental parameters, panel data},
  pdfdisplaydoctitle=true
}
\allowdisplaybreaks[2]
\numberwithin{equation}{section}

\newtheorem{theorem}{Theorem}[section]
\newtheorem{proposition}{Proposition}[section]
\newtheorem{lemma}{Lemma}[section]

\theoremstyle{definition}
\newtheorem{assumption}{Assumption}[section]
\newtheorem{remark}{Remark}[section]
\newcommand{\I}[1]{\mathbf{1}\left\{{#1}\right\}}

\newcommand{\entry}[2]{\noindent\hyperref[#1]{#2\hfill\pageref*{#1}}\par}
\renewenvironment{abstract}{\begin{center}\textbf{Abstract}\end{center}%
  \fontsize{12}{15.5}\selectfont\noindent\ignorespaces}{\par}
\title{Bootstrap Inference for Interactive Fixed Effects Models under Heteroskedasticity and Serial Dependence}
\author{Zhenhao Gong \and Min Seong Kim}
\date{December 2026}

\begin{document}
\thispagestyle{empty}
\pdfbookmark[0]{Bootstrap Inference for Interactive Fixed Effects Models}{title}
\begin{center}
  {\fontsize{20.74}{25}\selectfont\mdseries
    Bootstrap Inference for\\
    Interactive Fixed Effects Models\par}
  \vspace{4pt}
  {\fontsize{17.28}{21}\selectfont
    under Heteroskedasticity and Serial Dependence\par}
  \vspace{32pt}
  \begin{minipage}[t]{0.52\linewidth}\centering
    {\large Zhenhao Gong}\\[4pt]
    {\small Shanxi University of Finance and Economics\\
    Taiyuan, China\\[2pt]
    \href{mailto:zhenhao.gong@sxufe.edu.cn}{\nolinkurl{zhenhao.gong@sxufe.edu.cn}}}
  \end{minipage}%
  \begin{minipage}[t]{0.46\linewidth}\centering
    {\large Min Seong Kim}\\[4pt]
    {\small University of Connecticut\\
    Storrs, CT, USA\\[2pt]
    \href{mailto:minseong_kim@uconn.edu}{\nolinkurl{minseong_kim@uconn.edu}}}
  \end{minipage}\par
  \vspace{23pt}
  December 2026
\end{center}
\vspace{14pt}
\begin{abstract}
We study bootstrap inference in linear panel models with interactive fixed effects under heteroskedasticity and serial dependence. Estimating the factors and loadings can induce asymptotic bias in the least squares estimator. We establish high-level conditions under which a residual-based bootstrap reproduces the limiting distribution of the least squares estimator, including its possibly nonzero mean. Because the fitted residuals are orthogonal to the estimated factors,
a single wild bootstrap multiplier per individual cannot reproduce a nonzero temporal bias. We propose a within-individual block wild bootstrap and verify that it satisfies these conditions, allowing valid inference without explicit bias correction. We also propose a data-driven block length selection rule. In simulations, our bootstrap $t$ tests provide better size control on average than competing tests. We examine the effects of divorce law reforms on divorce rates and of water and sewerage interventions on~child~mortality.
\end{abstract}
\bigskip
{\raggedright\noindent\hangindent=9em\makebox[9em][l]{\textit{Keywords}}Interactive fixed effects, block wild bootstrap, serial dependence, \mbox{incidental parameters}, panel data.\par}
\medskip
\noindent\makebox[9em][l]{\textit{JEL classification}}C23, C15, C12

\vfill
\noindent\rule{\linewidth}{0.35pt}\par
\smallskip
\noindent\textbf{Contents}\par
\medskip
\noindent
\begin{minipage}[t]{0.475\linewidth}
  \small\setlength{\parskip}{3pt}
  \entry{Section: Introduction}{1\quad Introduction}
  \entry{Section: Review for Bai(2009) under Serial dependence}{2\quad Model and least squares estimation}
  \entry{Section: Bootstrap inference}{3\quad Residual-based bootstrap}
  \entry{Section:block wild bootstrap}{4\quad Block wild bootstrap}
  \entry{sec:simulations}{5\quad Monte Carlo simulations}
\end{minipage}\hfill
\begin{minipage}[t]{0.465\linewidth}
  \small\setlength{\parskip}{3pt}
  \entry{sec:divorce}{6\quad Unilateral divorce laws}
  \entry{Section: Conclusion}{7\quad Conclusion}
  \entry{app:proofs}{Appendix A.\enspace Bootstrap proofs}
  \entry{supplement}{Supplementary Appendix}
  \entry{bibliography}{References}
\end{minipage}
\clearpage

\input{paper}
\par\Needspace{13\baselineskip}
\appendix
\input{proofs}

\clearpage
\setcounter{section}{0}
\setcounter{figure}{0}
\setcounter{table}{0}
\renewcommand{\thesection}{S\arabic{section}}
\renewcommand{\thetable}{S\arabic{table}}
\renewcommand{\thefigure}{S\arabic{figure}}
\fancyhead[LO]{\small\itshape Supplementary Appendix}
\phantomsection\label{supplement}
\pdfbookmark[0]{Supplementary Appendix}{supplement-start}
\section*{Supplementary Appendix}
\noindent
Section~\ref{sup:alg} gives the inference algorithms.
Sections~\ref{sup:mc}--\ref{sup:empirical} cover the simulations,
applications and sensitivity checks. Sections~\ref{sup:general}--\ref{sup:variance}
derive Theorem~\ref{Thm1} and establish the auxiliary results for
the bootstrap theorems. Sections~\ref{sup:prop-general}
and~\ref{sup:prop-variance} give the full proofs of
Propositions~\ref{prop: general bootstrap} and~\ref{prop:variance-reduction}
outlined in Appendix~\ref{app:proofs}. Section~\ref{app:gpy-proof} derives
the limiting variance of the dependent wild bootstrap statistic of
\citet{GaoPengYan2024}. Unprefixed section, theorem and equation numbers refer to the main paper.

\input{supplement}

\clearpage
\fancyhead[LO]{\small\itshape References}
\phantomsection\label{bibliography}
\pdfbookmark[0]{References}{ref-list}
\bibliographystyle{plainnat}
\bibliography{references}
\end{document}

%% file: paper.tex
\section{Introduction}
\label{Section: Introduction}
We study bootstrap inference in linear panel models with interactive
fixed effects and heteroskedastic, serially dependent errors. Consider
\begin{equation} \label{equ:1}
    Y_{it} = X_{it}' \beta + u_{it}, \qquad
    u_{it} = \lambda_i' F_t^0 + \varepsilon_{it},
    \quad i = 1, \ldots, n,\ t = 1, \ldots, T,
\end{equation}
where $Y_{it}$ is a scalar outcome, $X_{it}$ is a $d_\beta$-vector
of regressors and $\varepsilon_{it}$ is an idiosyncratic error.
The $r$ common factors $F_t^0$ have individual-specific loadings
$\lambda_i$. These interactive fixed effects (IFE) allow a common
shock to affect individuals differently and the influence of
unobserved individual characteristics to change over time. Two widely used approaches to estimating $\beta$ exploit panels with large $n$ and $T$; the common correlated effects (CCE) estimator of
\citet{Pesaran2006} and the least squares (LS) estimator of \citet{Bai2009}.

We study inference for Bai's LS estimator. IFE capture cross-sectional dependence arising from unobserved common factors. We assume that the idiosyncratic errors $\varepsilon_{it}$ are independent across individuals while allowing for heteroskedasticity and serial correlation. Both features are common in panel data. For example, a job loss can depress a worker's earnings for several years, and the variance of earnings shocks can differ across workers. In placebo-law experiments, \citet{Bertrand2004} find that ignoring serial correlation leads to overrejection.

Estimating the factors and loadings gives rise to an incidental parameters problem \citep{NeymanScott1948}. Serial correlation or heteroskedasticity over time in $\varepsilon_{it}$ can generate a bias of order $T^{-1}$, while heteroskedasticity across individuals can generate a bias of order $n^{-1}$. When $n/T$ tends to a positive finite constant, both bias terms can be of the same order as the standard error. As a result, even with a consistent variance estimator, confidence intervals based on a standard normal approximation can have incorrect asymptotic coverage.

\citet{Bai2009} proposes an analytical correction for the two leading
bias terms. His Theorem~4 establishes its validity under heteroskedasticity
when the idiosyncratic errors are uncorrelated across individuals and
over time. For serially correlated errors, \citet[Remark~6]{Bai2009}
proposes using heteroskedasticity and autocorrelation consistent (HAC)
estimators \citep{NeweyWest1987} of covariance products involving the
regressors, factors and idiosyncratic errors. The temporal correction
combines these estimates with the estimated loadings. 

We account for the incidental parameters bias through bootstrap
critical values. We first develop a general residual-based bootstrap
framework and give high-level conditions on the bootstrap errors
under which the bootstrap consistently estimates the limiting
distribution of $\sqrt{nT}(\hat\beta-\beta)$, including its possibly
nonzero mean. We then propose a within-individual block wild bootstrap and establish
its consistency by verifying these conditions under primitive assumptions
on the model and rate restrictions on the block length. We draw an
independent multiplier for each block of each individual's residuals
and estimate the factors and loadings in each bootstrap sample.
The procedure reproduces both bias terms and the asymptotic variance,
allowing valid inference without explicitly estimating either bias term.

A natural approach to bootstrap inference in linear panel data
models with heteroskedasticity and serial correlation is the
wild cluster bootstrap
\citep{BrownstoneValletta2001,CameronGelbachMiller2008}.
Treating each individual as a cluster, this procedure multiplies
the entire vector of residuals for each individual by a single
random variable to preserve the within-individual
dependence structure of the residuals. However, we show that this seemingly natural approach can fail
in IFE models. For each individual, the LS residuals are orthogonal to the estimated factors over the full time series. Assigning a single multiplier to each individual preserves this orthogonality, forcing the temporal component of the bootstrap asymptotic bias to zero even when its population counterpart is nonzero.

This orthogonality need not hold within shorter time blocks, which motivates our within-individual block wild bootstrap. We establish consistency for block lengths satisfying $\ell\to\infty$ and $\ell=o(\sqrt{T})$. We adapt the automatic Bartlett bandwidth rule of \citet[Section~6]{Andrews1991}, which yields a block length of order $T^{1/3}$ when the plug-in parameter converges to a positive finite limit.

\citet{GaoPengYan2024} develop higher-order expansions for panel
sums under serial and cross-sectional dependence. In their
application to IFE models, they use a time jackknife to correct
the $T^{-1}$ bias and an analytical correction for the $n^{-1}$
bias. Their dependent wild bootstrap targets the centred
distribution of the bias-corrected LS estimator while holding
the estimated loading space fixed. We show that holding the estimated loading space fixed can
prevent the bootstrap from reproducing the asymptotic variance
of the bias-corrected estimator, leading to substantial size
distortions. In particular, we provide two designs satisfying
their assumptions in which the limiting bootstrap
variance is only half the asymptotic variance of the
bias-corrected estimator, even under independent and
homoskedastic errors (see Remark~\ref{rem:fixed-loading} and
Proposition~\ref{prop:gpy-variance} of the Supplementary Appendix).

\citet{GoncalvesKaffo2015} show that a recursive wild bootstrap can reproduce the bias in an autoregressive panel with individual effects. \citet{HigginsJochmans2023} obtain a related result for a recursive parametric bootstrap in nonlinear fixed effects likelihood models. \citet{HigginsJochmansMBB} show that resampling blocks of consecutive cross sections reproduces the biased distribution of the within-group estimator when regressors can respond to past shocks. We maintain strict exogeneity and study bias arising from joint
estimation of the slope, factors and loadings.

For nonlinear IFE models, \citet[Theorem~3.2]{XuEtAl2026} show that a parametric bootstrap reproduces the limiting distribution of
the maximum likelihood estimator, including its bias. They generate outcomes from the fitted conditional distribution and estimate the factors and loadings in each bootstrap sample. \citet{KimSun2016} use bootstrap and $k$-step bootstrap methods to estimate and remove the bias in nonlinear fixed effects models. \citet[Section~3]{GoncalvesPerron2014} estimate factors from an auxiliary panel in each bootstrap sample to capture the effect of factor estimation on a second-stage slope. 

Other work on IFE inference addresses cross-sectional dependence and factor strength. \citet{GongKim2024a} develop a spatial HAC bias
correction and variance estimator for the LS slope under cross-sectional
dependence. \citet{BaiLiao2017} use the inverse of a thresholded
cross-sectional covariance estimator to improve efficiency when the
idiosyncratic errors are serially uncorrelated.
\citet{armstrong2026} construct bias-aware confidence intervals that
allow for weak factors. We maintain strong factors and allow for
heteroskedasticity and serial correlation within individuals.

The remainder of the paper is organized as follows.
Section~\ref{Section: Review for Bai(2009) under Serial dependence}
presents the model and the asymptotic expansion of the LS estimator
and discusses the incidental parameters problem.
Section~\ref{Section: Bootstrap inference} introduces a general
residual-based bootstrap framework and establishes sufficient
conditions for bootstrap consistency.
Section~\ref{Section:block wild bootstrap} proposes a within-individual
block wild bootstrap and establishes its consistency by verifying
these conditions. Section~\ref{sec:simulations} examines the
finite-sample performance of the proposed bootstrap through Monte
Carlo simulations. Section~\ref{sec:divorce} presents an empirical
application to the effects of unilateral divorce laws.
Section~\ref{Section: Conclusion} concludes.
Appendix~\ref{app:proofs} contains the proofs of the bootstrap theorems.
The Supplementary Appendix provides the remaining proofs, implementation
details, additional simulation results and a second empirical application.

\section{Model and least squares estimation}
\label{Section: Review for Bai(2009) under Serial dependence}

\subsection{Least squares estimation}
Stack observations over time in $Y_i$, $X_i$, $F^0$ and $\varepsilon_i$.
Let $\Lambda=(\lambda_1,\ldots,\lambda_n)'$. Then
\begin{equation} \label{equ:2}
    Y_i = X_i \beta + F^0 \lambda_i + \varepsilon_i.
\end{equation}
We take $r$ as given.\footnote{For conditions under which
overestimating $r$ leaves the asymptotic distribution of the LS slope
unchanged, see \citet{MoonWeidner2015}.}
Following \citet{Bai2009}, we minimize
\begin{equation}\label{equ:SSR}
 Q_{nT}(\beta,F,\Lambda)=\sum_i\|Y_i-X_i\beta-F\lambda_i\|^2
\end{equation}
subject to
\begin{equation} \label{normalization}
F'F/T = I_r, \qquad \Lambda' \Lambda \ \text{is diagonal}.
\end{equation}
Write $M_F=I_T-F(F'F)^{-1}F'$. Concentrating out the loadings gives
\begin{align}
&\hat{\beta} = \left( \sum_{i=1}^n X_i' M_{\hat{F}} X_i \right)^{-1}
\sum_{i=1}^n X_i' M_{\hat{F}} Y_i, \label{equ:beta_hat} \\
&\left[ \frac{1}{nT} \sum_{i=1}^n (Y_i - X_i \hat{\beta})(Y_i - X_i \hat{\beta})' \right] \hat{F}
= \hat{F} \Gamma_{nT}, \label{equ:F_hat}
\end{align}
where $\Gamma_{nT}$ contains the $r$ largest eigenvalues on its
diagonal and $\hat F$ contains the corresponding eigenvectors scaled
by $\sqrt T$. The loading estimates are
\begin{equation} \label{equ:LS estimator for Lambda}
\hat{\lambda}_i = \frac{1}{T} \hat{F}' (Y_i - X_i \hat{\beta}), \qquad
\hat{\Lambda} = (\hat{\lambda}_1, \ldots, \hat{\lambda}_n)'.
\end{equation}
We iterate between \eqref{equ:beta_hat} and \eqref{equ:F_hat}.
To guard against local minima, one can use several starting values
and retain the solution with the smallest objective.

\subsection{Assumptions and limiting distribution}
Let $G=\Lambda'\Lambda/n$, $a_{ik}=\lambda_i'G^{-1}\lambda_k$,
$V_i=n^{-1}\sum_k a_{ik}X_k$ and $Z_i(F)=M_F(X_i-V_i)$.
All bounds below hold uniformly in the indices and sample sizes.
\begin{assumption}\label{assu:1}
$E\|X_{it}\|^4\le M$ and, for some $d>0$,
\[
 P\!\left\{\inf_{F'F/T=I_r}\lambda_{\min}\{D_{nT}(F)\}\ge d\right\}\to1,
 \qquad D_{nT}(F)=\frac1{nT}\sum_i Z_i(F)'Z_i(F).
\]
\end{assumption}
\begin{assumption}\label{assu:2}
(i) $E\|F_t^0\|^4\le M$ and $F^{0\prime}F^0/T\xrightarrow{p}\Sigma_F>0$.
(ii) $E\|\lambda_i\|^4\le M$ and $G\xrightarrow{p}\Sigma_\Lambda>0$.
\end{assumption}
Assumption~\ref{assu:1} requires identifying variation after
projecting out the interactive effects. Assumption~\ref{assu:2}
ensures that the factors are strong.

\begin{assumption}\label{assu:3}
(i) $E\varepsilon_{it}=0$, $\operatorname{Var}(\varepsilon_{it})=
\sigma_{it}^2>0$ and $E|\varepsilon_{it}|^8\le M$.
(ii) The vectors $\varepsilon_i$ are independent across $i$.
For $\Omega_i=E(\varepsilon_i\varepsilon_i')$,
$\lambda_{\max}(\Omega_i)\le M$,
$|\Omega_i(t,s)|\le\tau_{ts}$ and $T^{-1}\sum_{t,s}\tau_{ts}\le M$.
(iii) For every $t,s$,
$E|n^{-1/2}\sum_i\{\varepsilon_{it}\varepsilon_{is}-\Omega_i(t,s)\}|^4\le M$.
(iv) The following bounds hold.
\begin{align*}
 (nT^2)^{-1}\sum_{i,j}\sum_{t,s,\tau,v}
 |\operatorname{Cov}(\varepsilon_{it}\varepsilon_{is},
                     \varepsilon_{j\tau}\varepsilon_{jv})|&\le M,\\
 (n^2T)^{-1}\sum_{i,j,k,\ell}\sum_{t,s}
 |\operatorname{Cov}(\varepsilon_{it}\varepsilon_{jt},
                     \varepsilon_{ks}\varepsilon_{\ell s})|&\le M.
\end{align*}
\end{assumption}
\begin{assumption} \label{assu:4}
$\{\varepsilon_{it}\}$ is independent of
$\bigl(\{X_{it}\},\,\{F_t^0\},\,\{\lambda_i\}\bigr).$
\end{assumption}
The errors may be heteroskedastic across individuals and over time,
with weak serial dependence. Assumption~\ref{assu:4} allows regressors
to depend on the interactive effects but rules out lagged dependent
variables. For estimation methods that allow the regressors to be correlated
with the idiosyncratic errors, see \citet{MoonShumWeidner2018}
and \citet{GongKim2024b}.

Let $Z_i=Z_i(F^0)$, $D_{nT}=D_{nT}(F^0)$ and
$J_{nT}=(nT)^{-1}\sum_i E(Z_i'\Omega_i Z_i)$.
\begin{assumption}\label{assu:5}
(i) $J_{nT}\to J>0$.
(ii) $(nT)^{-1}\sum_i Z_i'\Omega_i Z_i-J_{nT}=o_P(1)$.
\par\noindent (iii) $J_{nT}^{-1/2}(nT)^{-1/2}\sum_i Z_i'\varepsilon_i
\xrightarrow{d}N(0,I_{d_\beta})$.
\end{assumption}
Write $D_0=\operatorname{plim}D_{nT}$, $\Omega=n^{-1}\sum_i\Omega_i$
and $Q_F=F^{0\prime}F^0/T$.
Throughout, we take the probability limits $D_0$, $C_0$ and $\Psi_0$
in the following result to exist, with $D_0$ positive definite.
\begin{theorem} \label{Thm1}
    Let Assumptions~\ref{assu:1}--\ref{assu:5} hold. As $n,T \to \infty$ such that $n/T \to c > 0$,
    \begin{equation*}
    \sqrt{nT}(\hat{\beta} - \beta)
    \overset{d}{\to}
    N\left( c^{1/2} C_{0} + c^{-1/2} \Psi_0,\
    D_{0}^{-1}JD_{0}^{-1} \right),
    \end{equation*}
     where $C_0 = \operatorname{plim}_{n,T \rightarrow \infty}C_{nT}$ and $\Psi_0 = \operatorname{plim}_{n,T \rightarrow \infty}\Psi_{nT}$ with
\begin{align*}
 C_{nT}&=-D_{nT}^{-1}\frac1{nT}\sum_i X_i'M_{F^0}\Omega F^0 Q_F^{-1}G^{-1}\lambda_i,\\
 \Psi_{nT}&=-D_{nT}^{-1}\frac1{nT}\sum_i(X_i-V_i)'F^0 Q_F^{-1}G^{-1}\lambda_i
 \left(\frac1T\sum_t\sigma_{it}^2\right).
\end{align*}
\end{theorem}
Theorem~\ref{Thm1} is a special case of \citet[Theorem~3, p.~1247]{Bai2009} under cross-sectional independence of the idiosyncratic errors. Section~\ref{sup:general} of the Supplementary Appendix gives the corresponding LS expansion. In IFE models, heteroskedasticity and
serial dependence can affect both the asymptotic variance and
the asymptotic bias of $\hat\beta$. Their effect on the variance
operates through the long-run variance $J$. The term
$c^{1/2}C_0$ captures the bias associated with serial correlation
and heteroskedasticity over time, while $c^{-1/2}\Psi_0$
captures the bias associated with heteroskedasticity across
individuals. As a result, even a consistent estimator of the
asymptotic variance does not generally suffice for valid inference
based on a standard normal approximation without bias correction.

Estimating the temporal bias term $C_0$ is particularly challenging when the idiosyncratic errors are serially correlated. As \citet[Remark~6, p.~1251]{Bai2009} explains, the analytical correction involves weighted averages of $T^{-1}X_i'\Omega_j F^0$ and $T^{-1}F^{0\prime}\Omega_j F^0$, where $\Omega_j=E(\varepsilon_j\varepsilon_j')$. To see how these products can be estimated, let $W_i=[X_i,F^0]$. Both products are subblocks of
$T^{-1}W_i'\Omega_j W_i$, whose limit gives the long-run covariance of $T^{-1/2}W_i'\varepsilon_j$. For a given pair $(i,j)$, Bai proposes
estimating this matrix by applying a HAC estimator to the sequence $\{\hat{ W}_{it} \hat{\varepsilon}_{jt}\}_{t=1}^T$ and aggregating the resulting estimates with the weights that enter $C_0$.

Our bootstrap targets the distribution in Theorem~\ref{Thm1},
including its location shift, without requiring separate estimates
of $C_0$ and $\Psi_0$.

\section{General residual-based bootstrap inference}\label{Section: Bootstrap inference}

\subsection{Bootstrap data generation and estimation}
Construct bootstrap errors $\varepsilon_{it}^\ast$ from the LS residuals
$\hat\varepsilon_{it}=Y_{it}-X_{it}'\hat\beta-\hat\lambda_i'\hat F_t$
and generate
\begin{align} \label{eq:residual-based-bootstrap-DGP}
 Y_{it}^\ast = X_{it}^\prime \hat{\beta} + \hat{\lambda}_i^\prime \hat{F}_t + \varepsilon_{it}^\ast.
\end{align}
Here we leave the construction of the bootstrap errors open.
 Holding the regressors fixed, we estimate the slope, factors and
loadings of (\ref{eq:residual-based-bootstrap-DGP}) by LS under \eqref{normalization}. The bootstrap counterparts
of \eqref{equ:beta_hat}--\eqref{equ:LS estimator for Lambda} are
\begin{align}
&\hat{\beta}^\ast = \left( \sum_{i=1}^n X_i' M_{\hat{F}^\ast} X_i \right)^{-1}
\sum_{i=1}^n X_i' M_{\hat{F}^\ast} Y_i^\ast, \label{equ:betastar_hat} \\
&\left[ \frac{1}{nT} \sum_{i=1}^n (Y_i^\ast - X_i \hat{\beta}^\ast)(Y_i^\ast - X_i \hat{\beta}^\ast)^\prime \right] \hat{F}^\ast
= \hat{F}^\ast \Gamma_{nT}^\ast, \label{equ:Fstar_hat}\\
&\hat{\lambda}_{i}^\ast = T^{-1} \hat{F}^{\ast\prime} (Y_i^\ast - X_i \hat{\beta}^\ast), \qquad
\hat{\Lambda}^\ast = (\hat{\lambda}_{1}^\ast, \ldots, \hat{\lambda}_{n}^\ast)'.
\label{equ:Lambdastar_hat}
\end{align}

\subsection{Bootstrap asymptotics}
Write $P^*$ and $E^*$ for probability and expectation conditional
on the original data. Define $\Omega_i^*=E^*(\varepsilon_i^*\varepsilon_i^{*\prime})$,
$\Omega^*=n^{-1}\sum_i\Omega_i^*=(\gamma_{ts}^*)_{t,s}$,
$\sigma_{it}^{*2}=\operatorname{Var}^*(\varepsilon_{it}^*)$ and
\[
 R^*=\frac1{\sqrt n}\sum_i
  (\varepsilon_i^*\varepsilon_i^{*\prime}-\Omega_i^*).
\]
\begin{assumption}\label{bootstrap assu:1}
(i) $E^*\varepsilon_{it}^*=0$ and $(nT)^{-1}\sum_{i,t}\sigma_{it}^{*2}=O_P(1)$.\\
(ii) The $\varepsilon_i^*$ are conditionally independent across $i$ and
$T^{-1}\|\Omega^*\|_F^2=O_P(1)$.\\
(iii) $(nT^2)^{-1}\sum_i\operatorname{tr}(X_i'\Omega_i^*X_i)=O_P(1)$
and $T^{-2}E^*\|R^*\|_F^2=O_P(1)$.\\
(iv) $n^{-1}\sum_i\|X_i'\Omega^*\hat F/T\|^2=O_P(1)$ and
$\|\hat F'\Omega^*\hat F/T\|=O_P(1)$.
\end{assumption}
\begin{assumption}\label{bootstrap assu:2}
(i) $T^{-1}\sum_t E^*\|n^{-1/2}\sum_i\hat\lambda_i\varepsilon_{it}^*\|^2=O_P(1)$.\\
(ii) For $\psi_{ts}^*=n^{-1}\sum_i\Omega_i^*(t,s)\|\hat\lambda_i\|^2$, we have
\[
 \frac1T\sum_{t,s}\gamma_{ts}^*\hat F_t'\hat F_s=O_P(1),\qquad
 \frac1T\sum_{t,s}\psi_{ts}^*\hat F_t'\hat F_s=O_P(1).
\]
(iii) The following three quantities are $O_P(1)$.
\[
 \frac1n\sum_i E^*\left\|\frac{X_i'R^*\hat F}{T}\right\|^2,\quad
 \frac1n\sum_i E^*\left\|\frac{X_i'R^*}{T}\right\|_F^2,\quad
 E^*\left\|\frac{\hat F'R^*\hat F}{T}\right\|^2.
\]
\end{assumption}
Define $\hat G$, $\hat a_{ik}$, $\hat V_i$, $\hat Z_i$ and $\hat D_{nT}$
by replacing $F^0$ and $\Lambda$ by $\hat F$ and $\hat\Lambda$ in
their original definitions.
\begin{assumption}\label{bootstrap assu:Jstar}
(i) $J_{nT}^*-J_{nT}=o_P(1)$, where
$J_{nT}^*=(nT)^{-1}\sum_i\hat Z_i'\Omega_i^*\hat Z_i$.
\par\noindent (ii) $J_{nT}^{*-1/2}(nT)^{-1/2}\sum_i\hat Z_i'\varepsilon_i^*
\xrightarrow{d^*}N(0,I_{d_\beta})$ in probability.
\end{assumption}
Define $B_i=T^{-1}(X_i-\hat V_i)'\hat F\hat G^{-1}$
and $C_{ij}=B_i\hat\lambda_j$.

\begin{assumption}\label{bootstrap assu:quadratic}
The following weighted fourth-moment condition holds:
\begin{equation}\label{eq:quadratic-bias-check}
\frac{1}{n^2T^2}\Bigg\{
\sum_i\|C_{ii}\|^2
\operatorname{Var}^\ast(\|\varepsilon_i^\ast\|^2)+\sum_{i<j}\|C_{ij}+C_{ji}\|^2
\operatorname{tr}(\Omega_i^\ast\Omega_j^\ast)
\Bigg\}=o_P(1).
\end{equation}
\end{assumption}

Assumption~\ref{bootstrap assu:quadratic} ensures that the
quadratic term in the asymptotic expansion of
$\sqrt{nT}(\hat\beta^\ast-\hat\beta)$ can be replaced by
its conditional expectation up to an $o_{P^\ast}(1)$
remainder. This allows us to characterize the cross-sectional
component of the bootstrap asymptotic bias.

\begin{proposition}\label{prop: general bootstrap}
Under Assumptions~\ref{assu:1}--\ref{assu:5},
\ref{bootstrap assu:1}--\ref{bootstrap assu:quadratic} and~\ref{bootstrap assu:sigma} below, as $n,T\to\infty$ with
$n/T\to c\in(0,\infty)$,
    \begin{eqnarray*}
      \left(\hat{D}_{nT}^{-1} J_{nT}^\ast \hat{D}_{nT}^{-1} \right)^{-1/2}  \sqrt{nT}\left(\hat{\beta}^\ast - \hat{\beta} - \frac{1}{T}C_{nT}^\ast - \frac{1}{n}\Psi_{nT}^\ast\right) \overset{d^\ast}{\to} N(0,I_{d_\beta}),
    \end{eqnarray*}
in probability, where
\begin{align*}
 C_{nT}^*&=-\hat D_{nT}^{-1}\frac1{nT}
 \sum_i X_i'M_{\hat F}\Omega^*\hat F\hat G^{-1}\hat\lambda_i,\\
 \Psi_{nT}^*&=-\hat D_{nT}^{-1}\frac1n
 \sum_i C_{ii}\left(\frac1T\sum_t\sigma_{it}^{*2}\right).
\end{align*}
\end{proposition}
Assumption~\ref{bootstrap assu:Jstar} imposes covariance consistency
and a conditional central limit theorem for the score. To match the
limiting mean in Theorem~\ref{Thm1}, we also need the following
conditions on the two bias terms.
\begin{assumption}  \label{bootstrap assu:Omegastar}
    $\frac{1}{n}\sum_{i=1}^n \left\| \frac{1}{T} X_i'M_{\hat F}(\Omega^\ast-\Omega)\hat F \right\|^2 = o_P(1)$.
\end{assumption}
\begin{assumption}  \label{bootstrap assu:sigma}
    $\frac{1}{n} \sum_{i=1}^n\left|\frac{1}{T} \sum_{t=1}^T \sigma_{it}^{\ast 2} - \frac{1}{T} \sum_{t=1}^T \sigma_{it}^2\right|^2 = o_P(1)$.
\end{assumption}
Assumption~\ref{bootstrap assu:Omegastar} controls the effect of
replacing $\Omega$ by $\Omega^\ast$ in $C_{nT}^\ast$. It requires
accuracy only in the directions entering the temporal bias. A related
principle appears in \citet[Section~3.3]{BaiLiao2017}, who bound
the effect of an estimated inverse cross-sectional covariance matrix
on a regression score. In our setting, operator-norm convergence would
suffice because
\[
 \frac1n\sum_{i=1}^n\left\|
 \frac{X_i'M_{\hat F}(\Omega^\ast-\Omega)\hat F}{T}
 \right\|_F^2
 \le
 \|\Omega^\ast-\Omega\|_{\rm op}^2
 \frac1{nT}\sum_{i=1}^n\|X_i\|_F^2,
 \qquad \hat F'\hat F/T=I_r.
\]
We do not require this stronger convergence.
 Assumption~\ref{bootstrap assu:sigma}
matches each individual's time-averaged variance in mean square
across individuals.

\begin{theorem}\label{bootstrap consistency}
Under Assumptions~\ref{assu:1}--\ref{assu:5} and
\ref{bootstrap assu:1}--\ref{bootstrap assu:sigma}, as $n,T\to\infty$ with
$n/T\to c\in(0,\infty)$,
\begin{equation}
\sup _{x \in \mathbb{R}^{d_{\beta}}}\left|P^*\left(\sqrt{n T}\left(\hat{\beta}^*-\hat{\beta}\right) \leq x\right)-P\left(\sqrt{n T}\left(\hat{\beta}-\beta\right) \leq x \right)\right|=o_P(1).
\end{equation}
\end{theorem}

\begin{remark}\label{rem:bootstrap-targets}\normalfont
The bootstrap quantiles account for the possibly nonzero limiting
mean of $\sqrt{nT}(\hat\beta-\beta)$. Thus one can construct confidence
intervals without first subtracting a bias estimate from $\hat\beta$.
For bias correction of the point estimator, \citet{KimSun2016} estimate
the leading bias using a winsorized bootstrap mean. Using the ordinary
bootstrap mean $E^\ast[\sqrt{nT}(\hat\beta^\ast-\hat\beta)]$ to estimate
the location shift would require additional control of the tails, such as
conditional uniform integrability.
\end{remark}

\section{Within-individual block wild bootstrap inference} \label{Section:block wild bootstrap}

As in \citet{GoncalvesKaffo2015}, the ability of the bootstrap to
reproduce the asymptotic bias depends on the resampling scheme.
We propose a within-individual block wild bootstrap and establish
its validity by verifying the high-level assumptions in
Section~\ref{Section: Bootstrap inference} under primitive conditions on the model and rate restrictions on the block length.

\subsection{Why a single multiplier per individual can fail}
\label{subsec:individual-multiplier}

The wild cluster bootstrap
\citep{BrownstoneValletta2001,CameronGelbachMiller2008}
sets $\varepsilon_i^\ast=\hat\varepsilon_i\eta_i$, where the scalar
multipliers are independent across individuals and of the data, with
mean zero and unit variance. This choice retains every within-individual
residual product in the conditional covariance matrix. In particular,
the covariance of the linear score in
Assumption~\ref{bootstrap assu:Jstar} satisfies
\[
 J_{nT}^\ast
 =\operatorname{Var}^\ast\!\left(
    \frac{1}{\sqrt{nT}}\sum_{i=1}^n \hat Z_i'\varepsilon_i^\ast
   \right)
 =\frac{1}{nT}\sum_{i=1}^n
   (\hat Z_i'\hat\varepsilon_i)(\hat Z_i'\hat\varepsilon_i)'
 =\hat J_{nT},
\]
where $\hat J_{nT}$ is the individual-cluster covariance estimator in
Section~\ref{subsec:block-studentization}. This identity uses the
original estimated weights $\hat Z_i$.

The same multiplier also preserves an exact restriction on the
residuals. By the loading equation \eqref{equ:LS estimator for Lambda},
$\hat F'\hat\varepsilon_i=0$ for each $i$. Hence
$\hat F'\varepsilon_i^\ast=\eta_i\hat F'\hat\varepsilon_i=0$ in
every draw. The average conditional covariance matrix satisfies
\[
 \Omega_{\rm cl}^\ast=\frac1n\sum_{i=1}^n
   \hat\varepsilon_i\hat\varepsilon_i',
 \qquad
 \Omega_{\rm cl}^\ast\hat F
 =\frac1n\sum_{i=1}^n
   \hat\varepsilon_i(\hat\varepsilon_i'\hat F)=0.
\]
Since $\Omega^\ast$ enters $C_{nT}^\ast$ through
$M_{\hat F}\Omega^\ast\hat F$, we obtain $C_{nT}^\ast=0$ exactly.
Under the conditions verified in Section~\ref{sup:individual} of the
Supplementary Appendix, Proposition~\ref{prop: general bootstrap} then gives a
limiting mean of $\Psi_0/\sqrt c$. Thus the cluster wild bootstrap
misses $\sqrt c\,C_0$ whenever $C_0\ne0$, even though $J_{nT}^\ast=\hat J_{nT}$.

To see how blocks relax this restriction, divide the time series
into two consecutive blocks. If the first contributes
$q_i=\sum_{t\in\mathcal B_1}\hat F_t\hat\varepsilon_{it}$ to
$\hat F'\hat\varepsilon_i$, the second contributes $-q_i$.
With independent mean-zero, unit-variance multipliers,
\[
 \hat F'\varepsilon_i^\ast=(\eta_{i1}-\eta_{i2})q_i,
 \qquad
 E^\ast\|\hat F'\varepsilon_i^\ast\|^2=2\|q_i\|^2.
\]
When $q_i\ne0$, the two contributions no longer cancel in every draw.
The choice of block length must also account for the serial dependence lost across block boundaries.

Table~\ref{tab:temporal-centres} of the Supplementary Appendix illustrates
the distinction. With $n=T=100$, common variance and $\theta=0.6$,
moving from DGP~1 to DGP~2 in Section~\ref{sec:simulations} shifts
the mean of $\sqrt{nT}(\hat\beta-\beta)$ by $-0.662$. With Rademacher
multipliers, the corresponding shifts are $0.008$ for the cluster
wild bootstrap and $-0.437$ for the block wild bootstrap.

\subsection{Within-individual block wild bootstrap}
\label{subsec:block-construction}

For an integer $\ell\in\{1,\ldots,T\}$, partition the $T$ periods into
$K=\lceil T/\ell\rceil$ consecutive, non-overlapping blocks of length
$\ell$, allowing a shorter final block. Write $b(t)=\lceil t/\ell\rceil$
and $\mathcal B_b=\{t:b(t)=b\}$. Generate the bootstrap errors in
\eqref{eq:residual-based-bootstrap-DGP} as
\begin{equation}
\varepsilon_{it}^{\ast}
=
\hat{\varepsilon}_{it}\eta_{i,b(t)},
\label{bootstrap DGP-psi-ij}
\end{equation}
for $i=1,\ldots,n$ and $t=1,\ldots,T$, where the external multipliers
$\{\eta_{ib}\}$ are independent across individuals and blocks,
independent of the original data, and satisfy
$E^\ast(\eta_{ib})=0$ and $\operatorname{Var}^\ast(\eta_{ib})=1$.
Thus, residuals within the same time block of a given individual
are multiplied by the same random variable, which implies
\[
E^\ast(\varepsilon_{it}^\ast)=0,
\qquad
\operatorname{Var}^\ast(\varepsilon_{it}^\ast)=\hat{\varepsilon}_{it}^{\,2},
\]
and
\begin{equation}\label{eq:bw-covariance}
\operatorname{Cov}^\ast(\varepsilon_{it}^\ast,\varepsilon_{is}^\ast)
=
\hat{\varepsilon}_{it}\hat{\varepsilon}_{is}
\mathbf{1}\{b(t)=b(s)\}.
\end{equation}
Equation~\eqref{eq:bw-covariance} retains residual products within
blocks and omits those across block boundaries. For $i\ne j$,
$\operatorname{Cov}^*(\varepsilon_{it}^*,\varepsilon_{js}^*)=0$
by independence across individuals, consistent with
Assumption~\ref{assu:3}(ii).

By \eqref{eq:bw-covariance}, the average conditional covariance is
\[
 \Omega^\ast=W_\ell\odot\Omega_{\rm cl}^\ast,\qquad
 (W_\ell)_{ts}=\I{b(t)=b(s)},
\]
where $\odot$ denotes elementwise multiplication. The case $\ell=T$
gives the cluster wild bootstrap of Section~\ref{subsec:individual-multiplier}.
For $\ell<T$, $\Omega^\ast\hat F$ need not vanish. Since the diagonal
of $\Omega^\ast$ is unchanged, the cross-sectional bias coefficient
$\Psi_{nT}^\ast$ is the same for every block length.
Section~\ref{subsec:block-length-consistency} gives conditions under
which $C_{nT}^\ast$ converges to $C_0$.

\citet{GaoPengYan2024} use a common multiplier across individuals,
which retains cross-sectional products since
\[
 \operatorname{Cov}^*(\hat\varepsilon_{it}\eta_t,
                      \hat\varepsilon_{js}\eta_s)
 =\hat\varepsilon_{it}\hat\varepsilon_{js}\,E^*(\eta_t\eta_s)
 \quad\text{for all }i,j.
\]

\subsection{Asymptotics}
\label{subsec:block-length-consistency}

\begin{assumption}\label{wild bootstrap assu:1}
    The external random variables $\{\eta_{ib}:i=1,\ldots,n,\ b=1,\ldots,K\}$ are independent across individuals and blocks, independent of the original data, with $E^\ast(\eta_{ib})=0$, $\operatorname{Var}^\ast(\eta_{ib})=1$, and $E^\ast(\eta_{ib}^4)=\mu_4<\infty$.
\end{assumption}
\begin{assumption}\label{wild bootstrap assu:2}
$\frac{1}{nT} \sum_{i=1}^n \sum_{t=1}^T \sum_{s=1}^T |\operatorname{Cov}(\varepsilon_{it}^2,\varepsilon_{is}^2)| \leq M.$
\end{assumption}
Let $\hat\beta^*_{\mathrm{bw}}(\ell)$ denote the within-individual
block wild bootstrap LS estimator obtained from \eqref{equ:betastar_hat}
and \eqref{equ:Fstar_hat} with block length $\ell$. For a deterministic
integer sequence $\ell=\ell_{nT}$, our sufficient rate condition is
\begin{equation}\label{eq:block-length-rate}
 \ell\rightarrow\infty,\qquad \ell/\sqrt{T}\rightarrow 0,
 \qquad n/T\rightarrow c\in(0,\infty).
\end{equation}
For a length selected from the original data, the first two limits are
in probability and the partition is held fixed in the bootstrap.

For a fixed lag $h$, at most $h\lfloor(T-1)/\ell\rfloor$ pairs
$(t,t+h)$ cross a block boundary. Their share vanishes as
$\ell\to\infty$. A summable bound on the autocovariances controls
the contribution
of the longer lags. For the upper rate, let $\Phi=n^{-1}\sum_i
\varepsilon_i\varepsilon_i'$ and $A_\ell=W_\ell\odot(\Phi-\Omega)$.
Only entries at lags smaller than $\ell$ survive. Cauchy--Schwarz and
Assumptions~\ref{assu:2}(i) and \ref{assu:3}(iii) give
\[
 E\!\left[T^{-1}\|A_\ell F^0\|_F^2\right]
 \le \frac{2\ell}{T}\sum_{|t-s|<\ell}
      E\!\left[|(\Phi-\Omega)_{ts}|^2\|F_s^0\|^2\right]
 =O(\ell^2/n)
\]
for deterministic $\ell$. Thus $\ell=o(\sqrt T)$ makes the sampling
error negligible when $n/T\to c$. Section~\ref{sup:bw} of the Supplementary Appendix controls the use of
estimated factors and residuals and gives bounds uniform over lengths
up to a deterministic $L=o(\sqrt T)$. This permits the use of a
data-dependent length satisfying \eqref{eq:block-length-rate}.

Let $\Omega_\ell=W_\ell\odot\Omega$. The part of the temporal-bias
condition that depends on the omitted covariance is
\begin{equation}\label{eq:block-boundary-match}
 \frac1n\sum_{i=1}^n\left\|
  \frac1T X_i'M_{\hat F}(\Omega_\ell-\Omega)\hat F
 \right\|_F^2=o_P(1).
\end{equation}
We impose the following additional conditions on the design and the
idiosyncratic errors.

\begin{assumption}\label{wild bootstrap assu:3}
There is a finite constant $C$, independent of $n,T$, such that
$\|X_{it}\|\le C$, $\|F_t^0\|\le C$, and $\|\lambda_i\|\le C$
almost surely for every $i,t$.
\end{assumption}

\begin{assumption}\label{wild bootstrap assu:4}
There is a deterministic sequence $(g_h)_{h\ge0}$, common to all
individuals and sample sizes, such that
\begin{equation}\label{eq:block-covariance-tail}
 |\Omega_i(t,s)|\le g_{|t-s|}\quad\text{for all }i,t,s,
 \qquad g_h\ge0,\quad \sum_{h=0}^\infty g_h<\infty.
\end{equation}
\end{assumption}

\begin{assumption}\label{wild bootstrap assu:5}
There is a finite constant $C$, independent of $i,n,T$, such that
\begin{equation}\label{eq:weight-linear-form-moment}
 E|a'\varepsilon_i|^8\le C\|a\|^8
 \qquad\text{for every deterministic }a\in\mathbb R^T.
\end{equation}
\end{assumption}

Assumption~\ref{wild bootstrap assu:4} strengthens the temporal covariance restrictions in Assumption~\ref{assu:3}(ii) by imposing a summable bound on the absolute autocovariances that depends only on the lag. As the block length increases, the fraction of pairs at any fixed lag that fall in different blocks tends to zero. Summability ensures the contribution from sufficiently long lags is asymptotically negligible. Together with \eqref{eq:block-length-rate} and the maintained assumptions, these properties imply \eqref{eq:block-boundary-match}.

\begin{theorem}[Within-individual block wild bootstrap]\label{wild bootstrap consistency}
Let Assumptions~\ref{assu:1}--\ref{assu:5} and
\ref{wild bootstrap assu:1}--\ref{wild bootstrap assu:5} hold.
If \eqref{eq:block-length-rate} holds, then
\[
 \sup_{x\in\mathbb R^{d_\beta}}\left|
 P^*\!\left(\sqrt{nT}\{\hat\beta^*_{\mathrm{bw}}(\ell)-\hat\beta\}\le x\right)
 - P\!\left(\sqrt{nT}(\hat\beta-\beta)\le x\right)
 \right|=o_P(1).
\]
If every $\Omega_i$ is diagonal, the conclusion holds without
requiring $\ell\to\infty$.
\end{theorem}

For example, every deterministic $\ell=\lceil T^\nu\rceil$ with
$0<\nu<1/2$ satisfies \eqref{eq:block-length-rate}. Section~\ref{subsec:block-studentization} extends this result to
studentized inference under the same conditions.

\begin{remark}[Comparison with the dependent wild bootstrap]\label{rem:fixed-loading}
\normalfont
The dependent wild bootstrap of \citet[Section~2.3]{GaoPengYan2024}
differs from our procedure in two important respects.
First, they generate bootstrap errors as 
\[
 \varepsilon_{it}^\ast=\hat\varepsilon_{it}\eta_t,
\]
where the serially dependent multipliers $\eta_t$ are common
across individuals. This construction accommodates cross-sectional
dependence, whereas our procedure exploits the cross-sectional
independence of the idiosyncratic errors.

Second, their bootstrap targets the centred limiting distribution
of a bias-corrected estimator and holds the estimated loading
space fixed when estimating the bootstrap slope. Our procedure
re-estimates both factors and loadings in each bootstrap sample
and reproduces the limiting distribution of the uncorrected
LS estimator, including its possibly nonzero mean.

Holding the estimated loading space fixed can affect the
asymptotic variance. To see this, consider a scalar regressor and
let $X=(X_1,\ldots,X_n)$. The normalized denominator of the
bootstrap estimator in \citet[Step~2, p.~2764]{GaoPengYan2024}
satisfies
\[
 \frac{1}{nT}\|XM_{\hat\Lambda}\|_F^2
 =\hat D_{nT}
 +\frac{1}{nT}\|P_{\hat F}XM_{\hat\Lambda}\|_F^2,
\]
where $P_{\hat F}=I_T-M_{\hat F}$. The second term represents
regressor variation that can be absorbed by the loadings in
joint LS estimation. When this term is asymptotically nonnegligible,
the bootstrap variance can differ from the sampling variance
even asymptotically.

Proposition~\ref{prop:gpy-variance} of the Supplementary Appendix
derives the resulting variance ratio for DGPs~1 and~2 in
Section~\ref{sec:simulations}. Even under independent
homoskedastic errors, the limiting bootstrap variance is
half the asymptotic variance of the bias-corrected estimator.
\end{remark}

\subsection{Automatic block-length selection}
\label{subsec:andrews-block-length}

We choose a common block length using the automatic bandwidth formula
for the Bartlett kernel in \citet[Section 6, equations (6.2) and
(6.4)]{Andrews1991}. Apply the diagonal AR(1) approximation to the
residual vector
$(\hat{\varepsilon}_{1t},\ldots,\hat{\varepsilon}_{nt})^\prime$.
Specifically, for each $i$, fit the auxiliary regression
\begin{equation}
\hat{\varepsilon}_{it}
=a_i+\rho_i\hat{\varepsilon}_{i,t-1}+v_{it},
\qquad t=2,\ldots,T,
\label{eq:andrews-ar1}
\end{equation}
and denote the estimates by $\hat a_i$ and $\hat\rho_i$. In the implementation, constrain the slope to
$[-1+T^{-1},\,1-T^{-1}]$ and refit the intercept after constraining the slope. Define the estimated innovation variance by $\hat{\sigma}_{v,i}^{\,2}
=\frac{1}{T-1}\sum_{t=2}^T
  (\hat{\varepsilon}_{it}-\hat a_i
           -\hat\rho_i\hat{\varepsilon}_{i,t-1})^2.$

The intercept in this auxiliary regression does not change the residuals
used in (\ref{bootstrap DGP-psi-ij}).
With equal component weights, Andrews's AR(1) plug-in parameter is
\begin{equation}
\hat{\alpha}(1)
=
\frac{
 \sum_{i=1}^n
 4\hat\rho_i^{\,2}\hat{\sigma}_{v,i}^{\,4}/
      ((1-\hat\rho_i)^6(1+\hat\rho_i)^2)}
 {
 \sum_{i=1}^n
 \hat{\sigma}_{v,i}^{\,4}/
      ((1-\hat\rho_i)^4)}.
\label{eq:andrews-alpha1}
\end{equation}
Here $\hat{\sigma}_{v,i}^{\,4}
=(\hat{\sigma}_{v,i}^{\,2})^2$ involves the innovation variance of the
auxiliary AR(1) regression. The automatic Bartlett bandwidth and the integer block length are
\begin{align}
\hat\ell
=\min\{T,\max\{1,\lceil\hat S_T\rceil\}\} \text{ with } \hat S_T
=1.1447\{\hat{\alpha}(1)T\}^{1/3},
\label{eq:andrews-block-length}
\end{align}
We keep this partition fixed in all bootstrap replications.
\citet[Section~4]{Goncalves2008} applies the Bartlett rule to the
cross-sectional average score. We fit the pilot to individual residual
series. \citet[Theorem~2.3]{GaoPengYan2024} derive an optimal Bartlett
bandwidth of order $T^{1/3}$ for a panel sum. Their optimality result
does not apply to our zero--one covariance weights in
\eqref{eq:bw-covariance}.

The two limits in \eqref{eq:block-length-rate} hold for the feasible
rule whenever
\begin{equation}\label{eq:andrews-pilot-rates}
 T\hat\alpha(1)\xrightarrow{p}\infty,
 \qquad \hat\alpha(1)/\sqrt T\xrightarrow{p}0.
\end{equation}
Thus $\hat S_T\xrightarrow{p}\infty$ and $\hat S_T/\sqrt T
=1.1447\{\hat\alpha(1)/\sqrt T\}^{1/3}=o_P(1)$.
Rounding up preserves both rates and the cap at $T$ is asymptotically
inactive. If $\hat\alpha(1)\xrightarrow{p}\alpha_0\in(0,\infty)$, then
$\hat\ell/T^{1/3}\xrightarrow{p}1.1447\alpha_0^{1/3}$. For independent
stationary Gaussian AR(1) errors with common coefficient $|\rho|<1$
and innovation variances bounded above and away from zero,
Section~\ref{sup:pilot} of the Supplementary Appendix shows that
$\hat\alpha(1)\xrightarrow{p}4\rho^2/(1-\rho^2)^2$ under the
maintained design conditions. For $\rho\ne0$, this verifies the
block-length conditions of Theorem~\ref{wild bootstrap consistency}.
For $\rho=0$, $\hat\ell=o_P(T^{1/3})$ suffices since each $\Omega_i$
is diagonal.

\subsection{Studentization and hypothesis testing}\label{subsec:block-studentization}

Consider the linear hypothesis
\begin{equation} \label{eq:hypothesis}
H_0: \mathtt{R} \beta= \theta_0 \quad \text { vs } \quad H_1: \mathtt{R} \beta \neq \theta_0,
\end{equation}
where $\mathtt{R}$ is a $d_\mathtt{R}\times d_\beta$ matrix with
$\operatorname{rank}(\mathtt{R})=d_\mathtt{R}\leq d_\beta$, and
$\theta_0$ is a $d_\mathtt{R}\times 1$ vector.

We employ the Wald statistic for testing (\ref{eq:hypothesis}):
\begin{equation} \label{equ: Wald}
\mathcal{W}_{nT}=nT(\mathtt R\hat\beta-\theta_0)^\prime[\mathtt R\hat D_{nT}^{-1}\hat J_{nT}\hat D_{nT}^{-1}\mathtt R^\prime]^{-1}(\mathtt R\hat\beta-\theta_0),
\end{equation}
where the consistency of $\hat J_{nT}$ is addressed in Proposition \ref{prop:variance-reduction} below. Exploiting the cross-sectional independence of $\varepsilon_{it}$, we use the following cluster variance estimator based on each individual:
\begin{align*}
    \hat{J}_{nT}=\frac{1}{n T} \sum_{i=1}^n\left(\sum_{t=1}^T \hat{Z}_{it} \hat{\varepsilon}_{i t}\right)\left(\sum_{s=1}^T \hat{Z}_{i s} \hat{\varepsilon}_{i s}\right)^{\prime}.
\end{align*}

Studentization does not eliminate the asymptotic bias of the LS estimator, which implies the null limiting distribution of
$\mathcal{W}_{nT}$ is generally noncentral and depends on unknown
parameters. The proposed bootstrap can consistently approximate this distribution by reproducing both the asymptotic bias and covariance matrix. We therefore use bootstrap critical values rather than conventional chi-square critical values.

The bootstrap Wald statistic is defined as
\begin{equation} \label{equ: bootstrap Wald}
\mathcal{W}^*_{nT}=nT\{\mathtt R(\hat\beta^*-\hat\beta)\}^\prime[\mathtt R\hat D_{nT}^{*-1}\hat J_{nT}^*\hat D_{nT}^{*-1}\mathtt R^\prime]^{-1}\{\mathtt R(\hat\beta^*-\hat\beta)\}.
\end{equation}
Here $\hat{D}_{nT}^{*} = \frac{1}{nT} \sum^{n}_{i=1} \hat{Z}_i^{'*}\hat{Z}^*_i$ with $
\hat{Z}^*_i = M_{\hat{F}^*} X_{i}-\frac{1}{n} \sum_{k=1}^{n} \hat{a}^*_{i k} M_{\hat{F}^*} X_{k}$, and
\[
    \hat{J}_{nT}^*=\frac{1}{n T} \sum_{i=1}^n\left(\sum_{t=1}^T \hat{Z}_{it}^* \hat{\varepsilon}_{i t}^*\right)\left(\sum_{s=1}^T \hat{Z}_{i s}^* \hat{\varepsilon}_{i s}^*\right)^{\prime},
\]
where $\hat\varepsilon_{it}^*=Y_{it}^*-X_{it}^\prime\hat\beta^*
-\hat\lambda_i^{*\prime}\hat F_t^*$ is the bootstrap LS residual.
We cluster over each individual's full time series. To study the effect
of re-estimation on the individual scores, define
\[
U_i=T^{-1/2}Z_i^\prime\varepsilon_i,\qquad
\hat U_i=T^{-1/2}\hat Z_i^\prime\hat\varepsilon_i,
\]
\[
U_i^{\ast,o}=T^{-1/2}\hat Z_i^\prime\varepsilon_i^\ast,\qquad
\hat U_i^\ast=T^{-1/2}\hat Z_i^{\ast\prime}
                                      \hat\varepsilon_i^\ast.
\]
Lemmas~\ref{lem:original-score-closure} and
\ref{lem:bootstrap-score-closure} in the Supplementary Appendix establish the two approximations
\begin{align}
 \frac1n\sum_i\|\hat U_i-U_i\|^2&=o_P(1),
 \label{eq:original-score-approximation}\\
 \frac1n\sum_i\|\hat U_i^*-U_i^{*,o}\|^2&=o_{P^*}(1)
       \quad\text{in probability}.
 \label{eq:bootstrap-score-approximation}
\end{align}
The second approximation controls the effect of re-estimating the
slope, factors and loadings on each individual's score in mean square.
An approximation for the sum of the scores alone would allow errors
of opposite signs to cancel across individuals.

For $S_{ib}=\sum_{t\in\mathcal B_b}\hat Z_{it}\hat\varepsilon_{it}$,
Lemma~\ref{lem:bootstrap-score-closure} also gives
\begin{equation}\label{eq:no-individual-score-domination}
 \max_{i\le n}\frac{1}{nT}\sum_b\|S_{ib}\|^2=o_P(1).
\end{equation}
Thus no individual accounts for a nonvanishing share of the
conditional score variance. This bound controls the fluctuation of
the covariance computed from the generated errors. Equation
\eqref{eq:bootstrap-score-approximation} then allows us to use
the refitted residuals and projected regressors.

\begin{proposition}[Consistency of the cluster variance estimators]
\label{prop:variance-reduction}
Under the conditions of Theorem~\ref{wild bootstrap consistency}
or the alternative conditions in Remark~\ref{rem:block-alternative} of the Supplementary Appendix,
\[
 \hat J_{nT}\xrightarrow{p} J,\qquad
 \hat J_{nT}^*\xrightarrow{p^\ast} J\quad\text{in probability}.
\]
\end{proposition}

The same block-length conditions suffice for studentization
(Supplementary Appendix, Section~\ref{sup:variance}).

\begin{theorem}\label{Hypothesis testing}
Suppose the conditions of Theorem~\ref{wild bootstrap consistency}
or the alternative conditions in Remark~\ref{rem:block-alternative} of the Supplementary Appendix
hold. Under $H_0$ in \eqref{eq:hypothesis},
\begin{equation}
 \sup_{x\in\mathbb R}\left|
 P^*(\mathcal W_{nT}^*\le x)-P(\mathcal W_{nT}\le x)
 \right|=o_P(1).
\end{equation}
For a single restriction, the signed statistics also satisfy
\[
 \sup_{x\in\mathbb R}\left|
 P^*(t_{nT}^*\le x)-P(t_{nT}\le x)
 \right|=o_P(1).
\]
\end{theorem}
\begin{remark}[Bootstrap Wald and equal-tailed tests]
\normalfont
For a single restriction, $d_{\mathtt R}=1$, we have
$\mathcal W_{nT}=t_{nT}^2$ and
$\mathcal W_{nT}^\ast=(t_{nT}^\ast)^2$.
The bootstrap Wald test rejects $H_0$ when $t_{nT}^2$ exceeds
the $(1-\alpha)$-quantile of the conditional distribution of
$(t_{nT}^\ast)^2$. The equal-tailed bootstrap $t$ test rejects
$H_0$ when $t_{nT}$ lies below the $\alpha/2$-quantile or above
the $(1-\alpha/2)$-quantile of the conditional distribution of
$t_{nT}^\ast$.

Although both tests are asymptotically valid under the conditions
of Theorem~\ref{Hypothesis testing}, their rejection regions
need not coincide even asymptotically. Studentization does not
eliminate the incidental parameters bias, so the limiting null
distribution of $t_{nT}$ need not be symmetric about zero.
The bootstrap Wald test uses critical values symmetric about
zero, whereas the equal-tailed bootstrap $t$ test allocates
probability $\alpha/2$ to each tail of the bootstrap distribution.
\end{remark}
\subsection{Implementation}\label{subsec:implementation}
Section~\ref{sup:alg} of the Supplementary Appendix details the following algorithm.
\begin{enumerate}[leftmargin=*,label=\arabic*.,itemsep=2pt]
\item Estimate the model by LS and compute the residuals and
individual-cluster covariance estimator. Select the length in
\eqref{eq:andrews-block-length} and hold the partition fixed.
\item Draw one independent Rademacher or standard normal multiplier
per individual and block. Generate $Y_{it}^\ast$ from
\eqref{eq:residual-based-bootstrap-DGP} and \eqref{bootstrap DGP-psi-ij}.
Re-estimate the slope, factors, loadings and clustered covariance.
\item Repeat the second step $B$ times. For a scalar contrast
$\theta=\mathtt R\beta$, let $\hat q_p^*$ be the empirical $p$-quantile
of $\mathtt R(\hat\beta^*-\hat\beta)$. The basic interval is
\[
 [\,\hat\theta-\hat q^*_{1-\alpha/2},\ \hat\theta-\hat q^*_{\alpha/2}\,].
\]
For a bootstrap $t$ interval, replace each $\hat q^*_p$ by the
corresponding quantile of $t_{nT}^*$ times the original standard
error of $\hat\theta$. For joint restrictions, compare
$\mathcal W_{nT}$ with the bootstrap distribution of $\mathcal W_{nT}^*$.
\end{enumerate}

\section{Monte Carlo simulations}\label{sec:simulations}

We test $H_0:\beta=0$ in three designs with two factors of persistence
$\rho=0.3$ and AR(1) errors of persistence $\theta$. For each
$\theta$, the LS estimator has the same asymptotic variance in all
three designs. In DGP~1 the factor projection removes the contemporaneous
interaction, and the remaining terms average out in the temporal bias.
Thus $C_{nT}=o_P(1)$ even for $\theta>0$. Adding
$\lambda_i'F_{t-1}$ to the regressor in DGP~2 gives
$C_0=-\theta(1-\rho^2)/(1-\rho\theta)$. Both have $\Psi_{nT}=o_P(1)$.
DGP~3 retains $C_0$ from DGP~2 and varies the error variance across
groups to obtain $\Psi_0=-\kappa/2$. For $\theta>0$, the biases
reinforce each other when $\kappa=1$ and have opposite signs when
$\kappa=-1$. Only DGP~3 satisfies Assumption~\ref{wild bootstrap assu:3}.
Section~\ref{sup:gaussian} of the Supplementary Appendix verifies the
alternative conditions for the Gaussian designs, including $\theta=0$.

\begin{table}[htbp]
\centering
\caption{Rejection frequencies of nominal 5\% tests (\%).}\label{tab:mc-summary}
\small
\setlength{\tabcolsep}{2.5pt}
\renewcommand{\arraystretch}{1.1}
\begin{tabular*}{\linewidth}{@{\extracolsep{\fill}}lrrrrrrrr@{}}
\toprule
& & \multicolumn{3}{c}{Benchmarks} & \multicolumn{2}{c}{Cluster wild $t$} & \multicolumn{2}{c}{Block wild $t$} \\
\cmidrule(lr){3-5}\cmidrule(lr){6-7}\cmidrule(l){8-9}
DGP & $\theta$ & LS & Bai & GPY & Rad. & Gauss. & Rad. & Gauss.\\
\midrule
1 & 0.0 & 6.84 & 6.53 & 26.30 & 4.56 & 4.79 & 4.68 & 4.63 \\
 & 0.2 & 7.23 & 8.10 & 28.60 & 4.84 & 5.13 & 4.83 & 4.98 \\
 & 0.4 & 8.05 & 9.41 & 32.40 & 5.01 & 5.25 & 5.00 & 4.96 \\
 & 0.6 & 10.08 & 12.11 & 38.20 & 6.25 & 6.86 & 5.33 & 5.43 \\
\addlinespace[4pt]
2 & 0.0 & 7.33 & 7.11 & 26.89 & 4.44 & 4.86 & 4.66 & 4.64 \\
 & 0.2 & 8.15 & 8.54 & 29.15 & 5.71 & 6.26 & 5.23 & 5.06 \\
 & 0.4 & 10.45 & 9.84 & 32.95 & 7.34 & 7.89 & 5.58 & 5.59 \\
 & 0.6 & 13.70 & 12.24 & 39.01 & 9.58 & 10.33 & 6.14 & 6.08 \\
\addlinespace[4pt]
3, $\kappa=1$ & 0.0 & 15.18 & 8.50 & 46.73 & 5.73 & 6.85 & 5.58 & 5.60 \\
 & 0.2 & 18.75 & 10.00 & 47.40 & 6.43 & 8.60 & 6.20 & 6.43 \\
 & 0.4 & 22.38 & 12.10 & 50.08 & 8.93 & 10.75 & 6.53 & 6.48 \\
 & 0.6 & 25.95 & 15.18 & 54.90 & 11.60 & 14.15 & 7.63 & 7.73 \\
\addlinespace[4pt]
3, $\kappa=-1$ & 0.0 & 16.30 & 8.90 & 45.20 & 5.08 & 5.65 & 5.55 & 5.50 \\
 & 0.2 & 11.13 & 9.75 & 45.73 & 5.68 & 5.98 & 5.25 & 5.15 \\
 & 0.4 & 9.75 & 11.23 & 46.40 & 7.50 & 7.35 & 5.55 & 5.35 \\
 & 0.6 & 12.08 & 13.93 & 50.85 & 9.80 & 9.80 & 6.43 & 6.45 \\
\midrule
\multicolumn{2}{@{}l}{Mean size} & 11.46 & 9.89 & 37.26 & 6.51 & 7.16 & 5.48 & 5.47 \\
\multicolumn{2}{@{}l}{Mean abs.\ dev.} & 6.46 & 4.89 & 32.26 & 1.77 & 2.33 & 0.79 & 0.79 \\
\bottomrule
\end{tabular*}
\par\smallskip
\begin{minipage}{\linewidth}\footnotesize\setlength{\baselineskip}{11pt}
\textit{Notes.} Each cell uses 1,000 samples and 300 bootstrap draws.
Rows average over $n,T\in\{50,100\}$ and, for DGPs~1 and~2, both variance
specifications. The final rows average sizes and absolute deviations
from 5\% (percentage points) over all 96 cells. Both sets of wild $t$ tests
use equal tails and Rademacher (Rad.) or Gaussian (Gauss.) multipliers.
\end{minipage}
\end{table}

Table~\ref{tab:mc-summary} compares LS with individual-clustered
standard errors, \citet{Bai2009}, \citet{GaoPengYan2024} (GPY)
and two wild bootstraps. Both refit the model and cluster by individual
for studentization. Only the multiplier partition changes.

At $\theta=0.4$ in DGP~1, both Rademacher tests reject in about 5\%
of samples. In DGP~2 at the same $\theta$, the cluster test rejects
in 7.34\% and the block test in 5.58\%. At $\theta=0.6$ these rates
rise to 9.58\% and 6.14\%. The block tests slightly overreject when
the biases reinforce each other. Sections~\ref{sup:mc} and~\ref{sup:sim}
of the Supplementary Appendix report all 15 tests and examine the bias and variance.

\section{Effects of unilateral divorce laws}\label{sec:divorce}

Did unilateral divorce laws raise divorce rates permanently or
mainly change the timing of divorces? \citet{Friedberg1998} finds
that the reforms contributed to the rise in US divorce rates.
Allowing the effect to vary with time since adoption,
\citet{Wolfers2006} finds an initial increase that dissipates
within about a decade. \citet{LeeSolon2011} show that the results
depend on population weighting and on whether the outcome is
measured in levels or logs.

We combine the duration indicators of \citet{Wolfers2006} with
the IFE specification of \citet{KimOka2014}.
Let $Y_{st}$ be the log divorce rate per thousand residents in
state $s$ and year $t$. We estimate
\[
 Y_{st}=\sum_{j=1}^{8}\beta_j D_{jst}+\lambda_s'f_t+\varepsilon_{st}.
\]
The first seven indicators $D_{jst}$ cover successive two-year
intervals, counting the reform year as year~1. The eighth covers
year~15 onward. All indicators are zero when no reform is in
force.\footnote{With fixed two-year duration intervals,
$(nT)^{-1}\sum_{s,t}D_{jst}^2\leq 2/T$ for $j=1,\ldots,7$.
Thus, Assumption~\ref{assu:1} does not hold as $T$ increases
with the duration intervals held fixed. This application
illustrates the proposed procedure in a finite sample.}
The factors allow changes in attitudes towards divorce or in
labour market opportunities to affect states differently.
We allow heteroskedasticity and serial dependence within states
and assume that the idiosyncratic errors are independent across
states.

The balanced panel covers 47 states and the District of Columbia
from 1956 to 1988. Of these 48 jurisdictions, 27 adopted a reform
during the sample, two had already adopted one and 19 had no reform
in force throughout. In the levels specification with quadratic
trends, the estimates of \citet{KimOka2014} stabilise at about seven
factors. We use seven as a benchmark for our log specification,
which we fit by unweighted LS without separate state effects,
year effects or trends. We also fit the model with six and eight
factors to assess sensitivity to the assumed factor count.
The Bartlett bandwidth of 3.715 gives eight four-year blocks and a
final block containing 1988. We hold the partition fixed, re-estimate
all parameters in each draw and cluster the scores over each
state's full time series.

\begin{table}[htbp]
\centering
\caption{Unilateral divorce reforms and the log divorce rate.}\label{tab:divorce-ectj}
\begin{tabular*}{\linewidth}{@{\extracolsep{\fill}}lrrrrrrr@{}}
\toprule
 & & & & \multicolumn{2}{c}{$t$ test $p$-value}
          & \multicolumn{2}{c}{Wald $p$-value} \\
\cmidrule(lr){5-6}\cmidrule(l){7-8}
Sample & $r$ & $\hat\ell$ & $\hat\beta_2$ & Rad. & Gauss. & Rad. & Gauss. \\
\midrule
Full sample & 7 & 4 & 0.0385 & 0.0664 & 0.0688 & 0.0208 & 0.0130 \\
Excluding Kentucky & 7 & 4 & 0.0346 & 0.1038 & 0.1070 & 0.0508 & 0.0439 \\
1959--1988 & 7 & 3 & 0.0394 & 0.1022 & 0.1038 & 0.0203 & 0.0150 \\
Full sample & 6 & 6 & 0.0310 & 0.0898 & 0.1060 & 0.1727 & 0.1605 \\
Full sample & 8 & 3 & 0.0326 & 0.1264 & 0.1456 & 0.0077 & 0.0051 \\
\bottomrule
\end{tabular*}
\par\smallskip
\begin{minipage}{\linewidth}\footnotesize\setlength{\baselineskip}{11pt}
\textit{Notes.} The equal-tailed bootstrap $t$ test concerns
$\beta_2=0$ (years 3--4). The bootstrap Wald test concerns
$\beta_1=\cdots=\beta_8=0$. For each factor count $r$ and sample,
we select $\hat\ell$ from the fitted residuals and use 10,000 draws
each with Rademacher and Gaussian multipliers.
\end{minipage}
\end{table}

The estimated increase peaks at 3.9\% in years 3--4
($\hat\beta_2=0.0385$). For this interval the conventional LS,
analytically bias-corrected and basic bootstrap 95\% confidence
intervals all exclude zero. The studentized intervals are
$[-0.0027,0.0853]$ with Rademacher multipliers and
$[-0.0027,0.0840]$ with Gaussian multipliers. Neither bootstrap
$t$ test rejects at 5\% for any individual duration.

The joint test gives a different conclusion.
Accounting for the covariances among all eight estimates, the
Wald statistic is 34.622, with bootstrap $p$-values of 0.0208 and
0.0130 (Table~\ref{tab:divorce-ectj}). The baseline results thus
provide evidence that at least one coefficient differs from zero.
They leave the timing and persistence of the effect uncertain.

Dropping the early years with interpolated rates leaves both joint
$p$-values close to their baseline values. Excluding Kentucky, whose
recorded 1956 divorce rate is negative, gives joint $p$-values of
0.0508 and 0.0439. 

Table~\ref{tab:divorce-ectj} also reports results for six and eight factors. We reselect the block length from the residuals for each factor
count. With six, seven and eight factors, the selected lengths are
six, four and three years, respectively. The joint $p$-values exceed
0.16 with six factors and fall below 0.01 with eight. The evidence
against the joint null therefore depends on the factor count.
The estimate for years 3--4 ranges from 0.0310 to 0.0385 log
points and both bootstrap $t$ tests give $p$-values above 0.05.
Section~\ref{sup:applications} of the Supplementary Appendix reports
the full duration profile and a second application to water and
sewerage interventions and child mortality.

\section{Conclusion} \label{Section: Conclusion}

In IFE models, estimating the factors and loadings
can shift the limiting distribution of the LS estimator. Clustering by
individual can consistently estimate the variance even when a single
wild bootstrap multiplier per individual misses the temporal bias.
The loading equation explains this difference. A single multiplier
preserves the orthogonality of the fitted residuals to the estimated
factors in every draw, forcing the temporal bias coefficient to zero.

Our within-individual block wild bootstrap assigns independent
multipliers to shorter time blocks, within which the factor-weighted
residual sums need not vanish. Re-estimating both factors and
loadings in each draw is also important, since fixing the loading
space can distort the variance in the bootstrap regression of
\citet{GaoPengYan2024}. We establish the validity of unstudentized
and studentized inference without explicit bias correction and
propose a data-driven block length.

In our simulations, the equal-tailed block wild bootstrap $t$ tests
control size better on average than conventional LS inference, the
analytical correction of \citet{Bai2009} and both competing bootstraps.
The comparison with the cluster wild bootstrap isolates the effect
of the block partition.

In the divorce application, the baseline joint test rejects even
though every pointwise studentized interval includes zero. The
joint conclusion is sensitive to the number of factors. In the
water and sewerage application, the evidence for complementarity
is sensitive to the specification. The studentized intervals for
the combined effect include zero in all six specifications.

Extending the procedure to residual cross-sectional dependence
would require resampling that reproduces dependence in both
dimensions. A second extension would allow the number of factors
to be estimated or some factors to be weak.

\section*{Acknowledgements}
We used OpenAI's ChatGPT, including Codex (GPT-6), to help revise
the manuscript, develop and check proofs, and write and check code
for the simulations and empirical analyses. We directed this work
and take responsibility for reviewing the output and verifying the results.

%% file: proofs.tex
\section{Proofs of the bootstrap results}\label{app:proofs}
The Supplementary Appendix gives the derivation of Theorem~\ref{Thm1} in
Section~\ref{sup:general} and the full proofs of Propositions~\ref{prop: general bootstrap}
and~\ref{prop:variance-reduction} in Sections~\ref{sup:prop-general}
and~\ref{sup:prop-variance}, respectively.

\Needspace{5\baselineskip}
\pdfbookmark[2]{Proof outline for Proposition~\ref{prop: general bootstrap}}{outline-bootstrap}
\begin{proof}[Proof outline for Proposition~\ref{prop: general bootstrap}]
Put $\Delta^*=\sqrt{nT}(\hat\beta^*-\hat\beta)$. Substituting the
factor equation into the slope equation replaces $X_i$ by
$X_i-\hat V_i$. Expanding the factor projection gives
\[
 \hat D_{nT}\Delta^*
 =\frac1{\sqrt{nT}}\sum_i\hat Z_i'\varepsilon_i^*
  +\sqrt{n/T}\,\hat D_{nT}C_{nT}^*
  +\sqrt{T/n}\,\xi_{nT}^*+r^*,
\]
where $\xi_{nT}^*=-(nT)^{-1}\sum_{i,j}C_{ij}\varepsilon_i^{*\prime}
\varepsilon_j^*$ and $\|r^*\|=o_{P^*}(1+\|\Delta^*\|)$.
The temporal term comes from replacing the average error outer
product in the factor equation by its conditional mean $\Omega^*$.
To bound the remainder, Assumption~\ref{bootstrap assu:sigma} and
bounded original variances give
$\max_i\operatorname{tr}(\Omega_i^*)/(T\sqrt n)=o_P(1)$.
Conditional independence and zero means
give $E^*\xi_{nT}^*=\hat D_{nT}\Psi_{nT}^*$. The left side of
\eqref{eq:quadratic-bias-check} equals
$E^*\|\xi_{nT}^*-E^*\xi_{nT}^*\|^2=o_P(1)$.
Cauchy--Schwarz and the moment bounds give
$C_{nT}^*,\Psi_{nT}^*=O_P(1)$. Since $\hat D_{nT}\to_P D_0>0$
and the score is conditionally tight, absorbing the
$o_{P^*}(1)\|\Delta^*\|$ term gives $\Delta^*=O_{P^*}(1)$.
Thus $r^*=o_{P^*}(1)$ and Assumption~\ref{bootstrap assu:Jstar}
gives the result.
\end{proof}

\Needspace{5\baselineskip}
\pdfbookmark[2]{Proof of Theorem~\ref{bootstrap consistency}}{boot-consistency}
\begin{proof}[Proof of Theorem~\ref{bootstrap consistency}]
First replace $\Omega^*$ by $\Omega$ in $C_{nT}^*$ and
$\operatorname{tr}(\Omega_i^*)/T$ by $\operatorname{tr}(\Omega_i)/T$
in $\Psi_{nT}^*$. By Cauchy--Schwarz, the two changes are $o_P(1)$
under Assumptions~\ref{bootstrap assu:Omegastar} and
\ref{bootstrap assu:sigma}, since
$n^{-1}\sum_i(\|\hat G^{-1}\hat\lambda_i\|^2+\|C_{ii}\|^2)=O_P(1)$.

Choose $H=(F^{0\prime}F^0/T)^{-1/2}O$ with $O$ orthogonal so that
$F^\circ=F^0H$ is aligned with $\hat F$. Set
$\lambda_i^\circ=H^{-1}\lambda_i$ and
$G^\circ=n^{-1}\sum_i\lambda_i^\circ\lambda_i^{\circ\prime}$.
This rotation preserves the weights in both bias terms because
\[
 F^\circ(G^\circ)^{-1}\lambda_i^\circ
 =F^0(F^{0\prime}F^0/T)^{-1}(\Lambda'\Lambda/n)^{-1}\lambda_i.
\]
The LS consistency results in \citet{Bai2009} give
\[
 T^{-1}\|\hat F-F^\circ\|_F^2+
 n^{-1}\sum_i\|\hat\lambda_i-\lambda_i^\circ\|^2+
 (nT)^{-1}\sum_i\|\hat V_i-V_i\|_F^2=o_P(1).
\]
The last term follows from convergence of the loading projections.
Since $\|\Omega\|_{\rm op}$ and $\max_i\operatorname{tr}(\Omega_i)/T$
are bounded, Cauchy--Schwarz and continuity of inversion now give
$C_{nT}^*-C_{nT}=o_P(1)$ and $\Psi_{nT}^*-\Psi_{nT}=o_P(1)$.
Proposition~\ref{prop: general bootstrap} and
Assumption~\ref{bootstrap assu:Jstar} therefore give the Gaussian
limit in Theorem~\ref{Thm1}. Continuity of its distribution function
gives uniform convergence over lower orthants.
\end{proof}

\Needspace{5\baselineskip}
\pdfbookmark[2]{Proof of Theorem~\ref{wild bootstrap consistency}}{wild-consistency}
\begin{proof}[Proof of Theorem~\ref{wild bootstrap consistency}]
Choose a deterministic $L=o(\sqrt T)$ with $P(\ell\le L)\to1$.
All bounds below hold on this event. We use the auxiliary estimates
in Section~\ref{sup:bw} of the Supplementary Appendix. Put
$\delta_i=\hat\varepsilon_i-\varepsilon_i$. The LS rates give
\[
 \sum_i(\|\delta_i\|^2+\|\hat Z_i-Z_i\|_F^2)=O_P(n+T),\qquad
 \frac1n\sum_i\big(\|\hat\lambda_i\|^4+
                 \|\hat\varepsilon_i\|^4/T^2\big)=O_P(1).
\]
The multipliers give conditionally independent error vectors across
individuals, with mean zero and covariance
$\Omega_i^*=W_\ell\odot(\hat\varepsilon_i\hat\varepsilon_i')$.
The mask contracts the Frobenius norm and
$\operatorname{Var}^*(\varepsilon_{it}^*\varepsilon_{is}^*)
\le C\hat\varepsilon_{it}^2\hat\varepsilon_{is}^2$.
The preceding moment bounds and Lemma~\ref{lemma:fourth_moment_residual}
therefore give Assumptions~\ref{bootstrap assu:1}(i)--(iii) and
\ref{bootstrap assu:2}(i). For Assumption~\ref{bootstrap assu:sigma},
the sampling error in the individual mean squares has average
mean square $O(T^{-1})$ by Assumption~\ref{wild bootstrap assu:2}.
Replacing $\varepsilon_i$ by $\hat\varepsilon_i$ adds an average
squared discrepancy of order $O_P(\sqrt n/T)$ by Cauchy--Schwarz.

Write $\Phi=n^{-1}\sum_i\varepsilon_i\varepsilon_i'$ and decompose
\[
 \Omega^*-\Omega
 =(\Omega^*-W_\ell\odot\Phi)+W_\ell\odot(\Phi-\Omega)
    +(W_\ell\odot\Omega-\Omega).
\]
For each of the first two terms $A$, Section~\ref{sup:bw} gives
$\|A\hat F\|_F^2/T=o_P(1)$. In particular, the sampling bound for
$F^0$ is $O_P(L^2/n)$ because the mask retains only lags below $L$.
For the last term, suppose first that $\ell\to_P\infty$.
Lags up to any fixed $m$ affect at most $2m\lfloor(T-1)/\ell\rfloor$
columns. Their contribution vanishes by boundedness of the factor rows. The remaining operator
norm is at most $2\sum_{h>m}g_h$, which tends to zero as $m\to\infty$.
The factor rate transfers the bound to $\hat F$. Thus
$\|(\Omega^*-\Omega)\hat F\|_F/\sqrt T=o_P(1)$, implying
Assumptions~\ref{bootstrap assu:1}(iv) and \ref{bootstrap assu:Omegastar}.

Each block lies in at most two adjacent cells of a grid of width $L$.
By the eighth-moment bound and a union bound, the probability that
any individual's squared errors sum to more than $\epsilon T$ in
any cell is at most $CnL^3/(\epsilon^4T^3)=o(1)$.
The residual decomposition in Section~\ref{sup:bw} therefore gives
$\kappa=\max_{i,b}\sum_{t\in\mathcal B_b}\hat\varepsilon_{it}^2=o_P(T)$.
Lemma~\ref{lemma:block-xi-energy} gives Assumption~\ref{bootstrap assu:quadratic}.
For the weighted moments, \eqref{eq:weight-linear-form-moment}
bounds the eighth moment of a block sum with bounded weights by
$C|\mathcal B_b|^4$, conditionally on the design.
The resulting bound \eqref{eq:block-weight-energy} in the Supplementary
Appendix and the multiplier fourth-moment inequality
$E^*\|\sum_b a_b\eta_{ib}\|^4\le C(\sum_b\|a_b\|^2)^2$
give Assumption~\ref{bootstrap assu:2}(ii)--(iii) by Cauchy--Schwarz.

Finally let $S^o_{ib}=\sum_{t\in\mathcal B_b}Z_{it}\varepsilon_{it}$.
Bounded design rows and convergence of the factor and loading Gram
matrices imply $\max_{it}\|Z_{it}\|=O_P(1)$.
For each fixed length $k\le L$, conditional on the design, each entry of
$(nT)^{-1}\sum_{i,b}S^o_{ib}S^{o\prime}_{ib}$ has variance $O_P(1/n)$
by independence across individuals and the block moment bound.
Chebyshev's inequality and a union bound over the $L$ lengths
give a uniform $o_P(1)$ deviation from the conditional means since
$L/n\to0$. At $k=\ell$ the omitted
covariances contribute at most
$O_P(1)\sum_{h\ge1}g_h\min(1,h/\ell)=o_P(1)$.
If every $\Omega_i$ is diagonal, take $g_h=0$ for $h\ge1$.
Then $W_\ell\odot\Omega-\Omega$ and the omitted score covariances
vanish for every partition.
These are the only steps requiring $\ell\to\infty$.
Thus the oracle covariance converges to $J$ by Assumption~\ref{assu:5}.
Blockwise Cauchy--Schwarz gives
\[
 \frac1{nT}\sum_{i,b}\|S_{ib}-S^o_{ib}\|^2
 \le\frac{2\kappa}{nT}\sum_i\|\hat Z_i-Z_i\|_F^2+
 \frac{2\ell\max_{it}\|Z_{it}\|^2}{nT}\sum_i\|\delta_i\|^2=o_P(1).
\]
Consequently $J_{nT}^*=(nT)^{-1}\sum_{i,b}S_{ib}S_{ib}'\xrightarrow{p} J$.
The largest squared block sum is bounded by
$\kappa\max_{i,b}\|\hat Z_{i,\mathcal B_b}\|_F^2
=\kappa O_P(\ell+n+T)=o_P(nT)$. Multiplying this bound by
$\operatorname{tr}(J_{nT}^*)/(nT)$ gives
$\sum_{i,b}\|S_{ib}\|^4/(nT)^2=o_P(1)$.
Conditional Lyapunov applied to each contrast of
$(nT)^{-1/2}\sum_{i,b}S_{ib}\eta_{ib}$ gives
Assumption~\ref{bootstrap assu:Jstar}. Theorem~\ref{bootstrap consistency}
now applies.
\end{proof}

\Needspace{5\baselineskip}
\pdfbookmark[2]{Proof outline for Proposition~\ref{prop:variance-reduction}}{outline-variance}
\begin{proof}[Proof outline for Proposition~\ref{prop:variance-reduction}]
Lemma~\ref{lemma:infeasible bootstrap JnT} gives
$n^{-1}\sum_i U_iU_i'\to_P J$. By \eqref{eq:original-score-approximation}
and Cauchy--Schwarz, $\hat J_{nT}\to_P J$. Put
$\widetilde J^*=n^{-1}\sum_i U_i^{*,o}U_i^{*,o\prime}$ and
$A_i=\sum_b\|S_{ib}\|^2$. Then $E^*\widetilde J^*=J_{nT}^*\to_P J$.
Conditional independence across individuals and the multiplier
fourth-moment bound give
\[
 E^*\|\widetilde J^*-J_{nT}^*\|_F^2
 \le\frac{C\sum_i A_i^2}{(nT)^2}
 \le C\,\frac{\max_i A_i}{nT}\operatorname{tr}(J_{nT}^*)=o_P(1)
\]
by \eqref{eq:no-individual-score-domination}. Thus
$\widetilde J^*\to_{P^*} J$. Applying Cauchy--Schwarz with
\eqref{eq:bootstrap-score-approximation} gives the same limit for
$\hat J_{nT}^*$ in probability.
\end{proof}

\Needspace{5\baselineskip}
\pdfbookmark[2]{Proof of Theorem~\ref{Hypothesis testing}}{hypothesis-testing}
\begin{proof}[Proof of Theorem \ref{Hypothesis testing}]
Lemma \ref{lemma_consistency_of_D} and its bootstrap counterpart give
$\hat D_{nT}\xrightarrow{p} D_0$ and
$\hat D_{nT}^*-\hat D_{nT}=o_{P^*}(1)$ in probability, hence
$\hat D_{nT}^*\xrightarrow{p^{*}}D_0$ in probability.
Proposition \ref{prop:variance-reduction} supplies the two covariance limits.
Under $H_0$, Theorem~\ref{wild bootstrap consistency} or
Remark~\ref{rem:block-alternative} gives the same Gaussian limit for
$\sqrt{nT}(\mathtt R\hat\beta-\theta_0)$ and, conditionally, for
$\sqrt{nT}\mathtt R(\hat\beta^*-\hat\beta)$. Its covariance
$V_R=\mathtt R D_0^{-1}J D_0^{-1}\mathtt R'$ is positive definite
by the rank condition in \eqref{eq:hypothesis} and the maintained
positive definiteness assumptions. The two corresponding estimators
of $V_R$ converge to $V_R$ by the preceding results.

Write $G_R$ for a random vector with this Gaussian law. The continuous
mapping theorem and conditional Slutsky's theorem give the common
Wald limit $G_R'V_R^{-1}G_R$. When $d_{\mathtt R}=1$, applying
Slutsky's theorem directly to the signed numerators divided by
their estimated standard deviations gives the common limit
$G_R/\sqrt{V_R}$. This argument retains the possibly nonzero mean of
the signed statistic. Both limiting distribution functions are
continuous, so the two distributional approximations are uniform in
$x$.
\end{proof}

%% file: supplement.tex
\section{Implementation of the block wild bootstrap}\label{sup:alg}
For \eqref{eq:hypothesis}, Section~\ref{subsec:implementation}
uses the same draws for intervals and tests.
\begin{enumerate}[label=\textbf{Step \arabic*.},ref=\arabic*,leftmargin=*]
\item Estimate \eqref{equ:beta_hat}--\eqref{equ:LS estimator for Lambda},
save $\hat\varepsilon_{it}$ and compute $\mathcal W_{nT}$ from \eqref{equ: Wald}.
Fix the partition selected by \eqref{eq:andrews-ar1}--\eqref{eq:andrews-block-length}.
\item\label{step:cw-multipliers}\label{step:cw-wald-multipliers}
Draw i.i.d.\ Rademacher or standard normal multipliers $\eta_{ib}$
independently of the data, one per individual and block. Set
\[
 Y_{it}^\ast=X_{it}'\hat\beta+\hat\lambda_i'\hat F_t+
               \hat\varepsilon_{it}\eta_{i,b(t)}.
\]
\item\label{step:cw-bootstrap}\label{step:cw-wald-bootstrap}
Refit \eqref{equ:betastar_hat}--\eqref{equ:Lambdastar_hat}, including
the factors and loadings. Recompute $\hat D_{nT}^*$ and $\hat J_{nT}^*$,
clustering over each individual's full series. Record
$\Delta^*=\mathtt R(\hat\beta^*-\hat\beta)$ and
$\mathcal W_{nT}^*$ from \eqref{equ: bootstrap Wald}.
\end{enumerate}
Repeat Steps~\ref*{step:cw-multipliers}--\ref*{step:cw-bootstrap} independently
$B$ times. For scalar $\theta=\mathtt R\beta$, write
$\hat\theta=\mathtt R\hat\beta$ and
$s^2=\mathtt R\hat D_{nT}^{-1}\hat J_{nT}\hat D_{nT}^{-1}\mathtt R'/(nT)$,
with $s^*$ defined analogously. Let $Q_p$ denote the empirical $p$-quantile.
The equal-tailed $(1-\alpha)$ interval is
$[\hat\theta-q_{1-\alpha/2},\,\hat\theta-q_{\alpha/2}]$, where
$q_p=Q_p(\Delta^*)$ for the basic interval and
$q_p=sQ_p(\Delta^*/s^*)$ for the studentized interval.
The Wald test rejects if
$B^{-1}\sum_{j=1}^B\I{\mathcal W_{nT}^{*(j)}>\mathcal W_{nT}}\le\alpha$.

With $B=300$ in Section~\ref{sec:simulations}, use order statistics
7 and 294 for equal tails. Stop early only if each pivot has at least
seven draws on each side (ties count on both sides) and at least 16 Wald draws
strictly exceed the observed statistic. Under exchangeability without
ties, the rejection probabilities are $14/301$ and $16/301$, respectively.

\section{Simulation designs and procedures}\label{sup:mc}

We test $H_0:\beta=0$ against a two-sided alternative at the $5\%$ level.

\subsection{Temporal bias in DGPs 1 and 2}\label{subsec:mc-designs}\label{subsec:mc-temporal-bias}

We generate the outcome and the scalar regressor as
\begin{align*}
 Y_{it}&=X_{it}\beta_0+\lambda_i'F_t+\varepsilon_{it},
       \qquad \beta_0=0,\\
 X_{it}&=1+\lambda_i'F_t+\mathbf{1}_2'\lambda_i
          +\mathbf{1}_2'F_t+\xi_{it}+\delta\lambda_i'F_{t-1},
\end{align*}
where $\mathbf{1}_k$ denotes a $k$-vector of ones. We set $\delta=0$ in
DGP~1 and $\delta=1$ in DGP~2. The lagged interaction preserves
Assumption~\ref{assu:4}.

The factors and idiosyncratic errors follow stationary AR(1) processes,
\begin{align*}
 F_t&=\rho F_{t-1}+\sqrt{1-\rho^2}\,v_t,
       \qquad \rho=0.3,\quad t=1,\ldots,T,\\
 \varepsilon_{it}&=\theta\varepsilon_{i,t-1}
       +\sqrt{1-\theta^2}\,\sigma_i u_{it},
       \qquad t=2,\ldots,T.
\end{align*}
We draw $F_0$, $v_t$, and $\lambda_i$ from $N(0,I_2)$ and $\xi_{it}$,
$u_{it}$, and $\varepsilon_{i1}/\sigma_i$ from $N(0,1)$. All draws
are mutually independent.

For $\theta\in\{0.0,0.2,0.4,0.6\}$ we set $\sigma_i^2=1$ or draw
$\sigma_i^2$ once from $U(0.5,1.5)$ independently of all other draws.

Write $F_-=(F_0,\ldots,F_{T-1})'$, $X=(X_1,\ldots,X_n)$ and
$\Xi=(\xi_{it})_{t,i}$. Section~\ref{sup:deriv} shows why the two
designs share the same projected regressor but can differ in temporal bias.

\subsection{A design with both sources of asymptotic bias}\label{subsec:mc-both}

In DGP~3 we retain the outcome equation and Gaussian AR(1) errors.
For even $n$, fixed $h_i=(-1)^{i+1}$ and $\kappa\in\{1,-1\}$, set
\begin{align*}
 \sigma_i^2&=1+\tfrac{\kappa}{2}h_i,\\
 X_{it}&=1+\mathbf 1_2'\lambda_i+\mathbf 1_2'F_t
      +(1+h_i)\lambda_i'F_t+\lambda_i'F_{t-1}+\xi_{it}.
\end{align*}
Reversing $\kappa$ interchanges the variances $1.5$ and $0.5$ across
two equal groups. Fixed membership preserves Assumption~\ref{assu:4}.

The entries of $\lambda_i$ and the $\xi_{it}$ are independent draws
from $U[-\sqrt{3},\sqrt{3}]$. Each of the two independent
factor components is a stationary Markov chain on $\{-1,1\}$ with
equiprobable initial states and probability $(1+\rho)/2$ of retaining
its sign in each period, where $\rho=0.3$. Thus
$E(F_tF_{t-h}')=\rho^{|h|}I_2$. The factors, loadings, regressor
innovations and standardized error innovations are mutually independent.
This specification satisfies the uniform boundedness restriction in
Assumption~\ref{wild bootstrap assu:3}.

The group interaction drops out of $M_F X$ but survives the loading
projection. Reversing $\kappa$ changes the sign of $\Psi_0$ and
leaves $C_0$, $D_0$ and $J$ unchanged. Section~\ref{sup:both} shows that
\begin{equation}\label{eq:mc-both}
 \Psi_0=-\frac{\kappa}{2},\qquad
 \frac{C_0}{T}+\frac{\Psi_0}{n}
 =-\frac{\theta(1-\rho^2)}{T(1-\rho\theta)}-\frac{\kappa}{2n}.
\end{equation}
For $\theta>0$ the two biases reinforce each other when $\kappa=1$
and have opposite signs when $\kappa=-1$. At $\theta=0$ we isolate
the cross-sectional bias.

\subsection{Variance of the fixed-loading bootstrap}
\label{subsec:gpy-variance}
In the dependent wild bootstrap of \citet[Section~2.3]{GaoPengYan2024}
(GPY), the multiplier $\eta_t$ is common across individuals. The
bootstrap targets the centred distribution of a bias-corrected slope.
Let $\hat\beta_1$ and $\hat\beta_2$ denote the LS slopes from the two
time halves. The time jackknife is
$\hat\beta_{\rm JK}=2\hat\beta-(\hat\beta_1+\hat\beta_2)/2$.
For the remaining analytical correction, GPY use
$\hat\Omega_{\rm GPY}=(Y-X\hat\beta)'(Y-X\hat\beta)/T$ in our
$T\times n$ notation. Since the columns of $\hat\Lambda$ span its
leading eigenspace,
$M_{\hat\Lambda}\hat\Omega_{\rm GPY}\hat\Lambda=0$.
The correction as written therefore vanishes, and the estimator
used for inference is $\hat\beta_{\rm JK}$. In DGPs~1 and~2,
$\Psi_{nT}=o_P(1)$.

Put $M_{\hat\Lambda}=I_n-\hat\Lambda(\hat\Lambda'\hat\Lambda)^{-1}\hat\Lambda'$,
$W=XM_{\hat\Lambda}$, $H=\|W\|_F^2$,
$s_t=\sum_i W_{ti}\hat\varepsilon_{it}$ and $s=(s_1,\ldots,s_T)'$.
For Gaussian multipliers $\eta$ with Bartlett covariance
$K(b)_{ts}=(1-|t-s|/b)_+$, GPY's bootstrap regression gives
\begin{equation}\label{eq:gpy-law}
 \hat\beta_{\rm GPY}^\ast-\hat\beta=\frac{s'\eta}{H},
 \qquad
 \widehat V_{\rm GPY}^\ast
 :=\operatorname{Var}^\ast\!\left\{\sqrt{nT}
    (\hat\beta_{\rm GPY}^\ast-\hat\beta)\right\}
 =\frac{nT\,s'K(b)s}{H^2}.
\end{equation}
In DGPs~1 and~2, the true loading projection gives
\[
 XM_\Lambda
  =\{(\mathbf 1_T+F\mathbf 1_2)\mathbf 1_n'+\Xi\}M_\Lambda .
\]
Joint LS can absorb a slope change $h$ on the common component
$F\mathbf 1_2$ by replacing each $\lambda_i$ with $\lambda_i-h\mathbf 1_2$.
This component therefore drops out of $Z=M_FXM_\Lambda$.
Holding the loading space fixed retains it in both $s$ and $H$.

\begin{proposition}[Variance of the fixed-loading bootstrap]
\label{prop:gpy-variance}
Consider either DGP in Section~\ref{subsec:mc-designs} under either
variance specification, conditioning on the individual variances.
Let $T$ be even, $n/T\to c\in(0,\infty)$, $b\xrightarrow{P}\infty$ and
$b=O_P(T^{1/3})$. Put $L(x)=(1+x)/(1-x)$. Then
\begin{align*}
 \sqrt{nT}(\hat\beta_{\rm JK}-\beta_0)
 &\overset{d}{\longrightarrow}N(0,V_{\rm JK}),
 & V_{\rm JK}&=\frac{1+L(\theta)}{4},\\
 \widehat V_{\rm GPY}^\ast &\xrightarrow{P} V_{\rm GPY}^\ast,
 & V_{\rm GPY}^\ast&=\frac{1+L(\theta)+2L(\rho\theta)}{16}.
\end{align*}
Consequently,
\begin{equation}\label{eq:gpy-ratio}
 \mathcal R(\theta):=\frac{V_{\rm GPY}^\ast}{V_{\rm JK}}
 =\frac14\left\{1+(1-\theta)\frac{1+\rho\theta}{1-\rho\theta}\right\}.
\end{equation}
These conclusions also hold for the data-driven bandwidth in
\eqref{eq:gpy-bandwidth} below.
\end{proposition}

To see the source of the term $2L(\rho\theta)$, let
$a_t=n^{-1/2}\sum_i\varepsilon_{it}$ and
$z_t=n^{-1/2}\sum_i\xi_{it}\varepsilon_{it}$. The leading score of
joint LS is $a_t+z_t$. The score entering the bootstrap variance is
$(1+\mathbf 1_2'F_t)a_t+z_t$ to first order. Although
$\hat F'\hat\varepsilon_i=0$, multiplying the residuals by a
time-varying $\eta_t$ breaks this orthogonality. At lag $h$, the
additional term has autocovariance
$2\bar\sigma_n^2(\rho\theta)^{|h|}$. Summing over all lags gives
$2L(\rho\theta)$ in the limit.

The lagged interaction in DGP~2 affects $C_{nT}$ but drops out of both
leading scores since $F_-\Lambda'M_\Lambda=0$. The jackknife removes
the leading temporal bias. Thus the two designs have the same variance
ratio. For $\theta=0,0.2,0.4,0.6$, the ratios are $0.500$, $0.476$,
$0.441$ and $0.394$, respectively. With exact Gaussian quantiles,
the limiting rejection probability of a two-sided $5\%$ test is
$2\Phi(-z_{0.975}\sqrt{\mathcal R(\theta)})$, where $\Phi$ denotes
the standard normal distribution function and $z_{0.975}$ its
$0.975$ quantile.

\paragraph{Relation to GPY's Theorem~2.4.}
Consider DGP~1 with $\theta=0$, $\sigma_i^2=1$ and
$b=\lceil T^{1/3}\rceil$. The conditions of GPY's Lemma~2.1 and
Assumption~2 hold, as verified in Section~\ref{app:gpy-proof}. The score variance
increases from 2 to 4 when the common factor component is retained,
while the squared normalized denominator increases from 4 to 16.
Hence the jackknife has limiting distribution $N(0,1/2)$ and the
conditional bootstrap distribution converges to $N(0,1/4)$.
This gives a counterexample to the distributional equivalence in
\citet[Theorem~2.4(ii)]{GaoPengYan2024} for the regression in Step~2
on p.~2764. The discrepancy concerns this particular regression for interactive
effects. Both the target and the bootstrap distributions are centred,
and the bandwidth is deterministic.

The regressor in \citet[Section~3.3, p.~2766]{GaoPengYan2024} has a
different relation to the factors. In their notation,
$X_{it}=|\gamma_{0i}'f_t|+v_{it}$. Symmetry of the Gaussian factors
gives $E[f_t\,|\gamma_{0i}'f_t|\mid\gamma_{0i}]=0$.
Independence over time and bounded loadings then imply
$E\|F'X\|_F^2=O(nT)$, so
$\|P_F X M_{\Gamma_0}\|_F^2/(nT)=O_P(T^{-1})$.
The difference between the two normalized denominators therefore
vanishes in their simulation design. In DGPs~1 and~2, it converges to 2.

\subsection{Simulation design and inference}\label{subsec:mc-implementation}

For each $n,T\in\{50,100\}$ we generate 1,000 panels with common
draws across tests, values of $\theta$ and variance specifications.
DGPs~1 and~2 share draws, while DGP~3 uses a separate set. We fit
two factors, starting at a zero slope for full and half panels and
at the full-sample estimates for both wild bootstraps that refit the model.

The conventional LS test uses the individual-clustered standard error
from Section~\ref{subsec:block-studentization}. The analytical test
uses the bias-corrected estimator
$\hat\beta-\hat\Psi_{nT}/n-\hat C_{nT}/T$ of
\citet[Section~7]{Bai2009}. Following his Remarks~6 and~8, we use
Bartlett weights $K_h=(1-|h|/\widehat S_T)_+$ for the temporal bias
correction and the within-individual HAC covariance of the scores.
We select $\widehat S_T$ by the rule of \citet{Andrews1991} in
\eqref{eq:andrews-block-length} and retain only lag zero if $\widehat S_T=0$.
Both tests use standard normal critical values.

\paragraph{Dependent wild bootstrap.}
For the GPY column we implement \eqref{eq:gpy-law} with the Bartlett
bandwidth of \citet[Section~3.1]{GaoPengYan2024} and a lower bound
of 10. Put $u_t=n^{-1/2}\sum_i\hat\varepsilon_{it}$,
$u=(u_1,\ldots,u_T)'$ and
$\hat\gamma_h=T^{-1}\sum_{t=1}^{T-h}u_tu_{t+h}$. We set
\begin{equation}\label{eq:gpy-bandwidth}
 Q_T=\lfloor T^{2/9}\rfloor,\qquad
 b=\max\left\{10,\left[
 \frac{T(2\sum_{h=1}^{Q_T}h\hat\gamma_h)^2}
 {(2/3)\{u'K(T^{1/3})u/T\}^2}
 \right]^{1/3}\right\}.
\end{equation}
We compare $\hat\beta_{\rm JK}-\beta_0$ with the 7th and 294th order
statistics of 300 draws from $N(0,s'K(b)s/H^2)$. We also use $B=399$
as in \citet{GaoPengYan2024} and, separately, exact Gaussian quantiles.

\paragraph{Cluster and block wild bootstraps.}
Both procedures use Section~\ref{sup:alg} with unrestricted residuals.
The cluster wild bootstrap (CWB) sets $\ell=T$, outside the rate
conditions of Theorem~\ref{wild bootstrap consistency}.
Section~\ref{sup:individual} derives its limiting distribution.
The block wild bootstrap (BWB) uses $\hat\ell$. For each multiplier law we
compare basic, equal-tailed $t$ and Wald tests on the same panels.

DGPs~1 and~2 meet the fourth-moment condition in GPY's Lemma~2.1.
Only DGP~3 meets Assumption~\ref{wild bootstrap assu:3}.
Sections~\ref{sup:both} and~\ref{sup:gaussian} verify bootstrap validity
for all three designs, including $\theta=0$.

\subsection{Rejection frequencies and bias}
Table~\ref{tab:mc-summary} summarises the benchmarks and wild $t$ tests.
Tables~\ref{tab:mc-dgp1}--\ref{tab:mc-dgp3} give all 15 tests and mean
block lengths for all 96 cells.

\paragraph{Temporal bias.}
For $(n,T)=(100,50)$ with common variance, mean paired differences
in LS estimates (DGP~2 minus DGP~1)
are $-0.00383$, $-0.00820$, and $-0.01344$ at $\theta=0.2$, $0.4$,
and $0.6$, respectively. The corresponding values of $C_0/T$ in
DGP~2 are $-0.00387$, $-0.00827$, and $-0.01332$. At $\theta=0.6$,
the mean difference is $-0.01343$ with individual-specific variances.
The paired Monte Carlo standard errors at $\theta=0.6$ are $0.00010$
and $0.00011$ under the two variance specifications, respectively.

Table~\ref{tab:temporal-centres} compares the corresponding shifts in
the scaled LS and bootstrap means at $n=T=100$ with common variance.
We use the same shocks across designs and all 300 draws for each
panel, multiplier law and partition.

\begin{table}[htbp]
\centering
\caption{Change in the mean of the scaled slope error, DGP~2 minus DGP~1.}
\label{tab:temporal-centres}
\small
\setlength{\tabcolsep}{3pt}
\begin{tabular*}{\linewidth}{@{\extracolsep{\fill}}rrrrrrr@{}}
\toprule
& & & \multicolumn{2}{c}{Cluster wild} & \multicolumn{2}{c}{Block wild}\\
\cmidrule(lr){4-5}\cmidrule(l){6-7}
$\theta$ & $C_0$ in DGP~2 & LS & Rad. & Gauss. & Rad. & Gauss.\\
\midrule
0.0 & $0.000$ & $0.001$ & $0.003$ & $0.009$ & $0.006$ & $0.006$ \\
0.2 & $-0.194$ & $-0.191$ & $0.003$ & $0.010$ & $-0.109$ & $-0.108$ \\
0.4 & $-0.414$ & $-0.408$ & $0.005$ & $0.011$ & $-0.259$ & $-0.258$ \\
0.6 & $-0.666$ & $-0.662$ & $0.008$ & $0.015$ & $-0.437$ & $-0.436$ \\
\bottomrule
\end{tabular*}
\par\smallskip
\begin{minipage}{\linewidth}\footnotesize\setlength{\baselineskip}{11pt}
\textit{Notes.} Entries average 1,000 paired differences. At $\theta=0.6$ the paired Monte
Carlo standard error is 0.0042 for LS, 0.0002 for either cluster wild mean
and about 0.0021 for either block wild mean.
\end{minipage}
\end{table}

At $\theta=0.6$, the LS shift is close to $-0.666$. The cluster wild
means barely change, while the block wild means capture about two
thirds of the shift. The identity $C_{nT}^\ast=0$ in
Section~\ref{subsec:individual-multiplier} concerns the temporal
bias coefficient. The finite-sample bootstrap mean can still differ
from zero. We use quantiles for inference.

\paragraph{Why the fixed-loading test overrejects.}
Across the 64 cells in DGPs~1 and~2, the GPY rejection frequency ranges from
$21.9\%$ to $45.5\%$ and averages $31.7\%$. In DGP~2 with $(n,T)=(100,50)$,
$\theta=0.6$ and a common variance, the time jackknife reduces the
absolute bias from $0.01165$ to $0.00027$. The test still rejects
in $42.8\%$ of samples. The mean conditional bootstrap standard
deviation is $0.00791$, compared with a Monte Carlo standard
deviation of $0.02027$ for the jackknife slope. Even in DGP~1 with
$(n,T)=(100,100)$, $\theta=0$ and a common variance, these two
standard deviations are $0.00467$ and $0.00759$.

In DGP~3, the GPY comparison also involves a location shift.
The time jackknife removes $C_0/T$ but retains $\Psi_0/n$,
and the analytical correction in Section~\ref{subsec:gpy-variance}
vanishes algebraically. The scaled jackknife therefore has limiting
mean $-\kappa/(2\sqrt c)$, while the bootstrap regression in
\eqref{eq:gpy-law} remains centred. The variance ratio in
Proposition~\ref{prop:gpy-variance} is specific to DGPs~1 and~2.

\section{Bias calculations and detailed simulation results}\label{sup:sim}
\subsection{Temporal and cross-sectional bias in DGPs 1 and 2}
\label{sup:deriv}
Apply \citet[Theorem~3, eq.~(19), p.~1247]{Bai2009} to
Section~\ref{subsec:mc-designs}. In the notation of Theorem~\ref{Thm1},
conditional on the individual variances,
\[
 \Omega_i=\sigma_i^2 R_\theta,\qquad
 \Omega=\bar\sigma_n^2 R_\theta,\qquad
 (R_\theta)_{ts}=\theta^{|t-s|},\qquad
 \bar\sigma_n^2=\frac{1}{n}\sum_{i=1}^n\sigma_i^2\longrightarrow 1.
\]
Along expanding panels from the same stationary processes, we take
$n=n(T)$ with $n/T\to c\in(0,\infty)$. All $o(1)$ terms below
converge to zero almost surely.

Let $F=(F_1,\ldots,F_T)'$ and $M_\Lambda=I_n-\Lambda(\Lambda'\Lambda)^{-1}\Lambda'$.
Since $F_-\Lambda'M_\Lambda=0$, both designs give
$Z=M_FXM_\Lambda=M_F(\mathbf 1_T\mathbf 1_n'+\Xi)M_\Lambda$.
\begingroup\interfootnotelinepenalty=10000
In particular, $D_{nT}=\|Z\|_F^2/(nT)\to 2$. The projected constant
and the projected innovation each contribute one to this limit.\footnote{The
sample means of the factors and loadings tend to zero, so the projected
constant has squared norm $nT\{1+o(1)\}$. Conditional on $F$ and
$\Lambda$, $\|M_F\Xi M_\Lambda\|_F^2$ is chi-squared with
$(T-2)(n-2)$ degrees of freedom. Its normalized variance and that of
the normalized cross product are $O((nT)^{-1})$, summable along
$n=n(T)$. Chebyshev's inequality and the Borel--Cantelli lemma give
the stated limit.}
The score variance $J$ is the same in both DGPs because they share
$Z$ and the error covariance matrices. The temporal bias formula
projects $X$ only in the time dimension, so the lagged interaction
can still affect $C_{nT}$.\par\endgroup

\begingroup
\clubpenalty=10000
Put $Q=F'F/T$, $G=\Lambda'\Lambda/n$, $A=M_F\Omega FQ^{-1}$, and
$b_i=1+\mathbf{1}_2'\lambda_i$. Both $Q$ and $G$ converge to $I_2$.
Since $F'A=0$, substituting $X_i$ into $C_{nT}$ gives the exact
decomposition
\begin{align*}
 -D_{nT}C_{nT}
 &=\frac{\mathbf{1}_T'A}{T}\,G^{-1}
        \left(\frac{1}{n}\sum_{i=1}^n b_i\lambda_i\right)
    +\frac{1}{nT}\sum_{i=1}^n \xi_i' A G^{-1}\lambda_i
    +\frac{\delta}{T}\operatorname{tr}(F_-' A).
\end{align*}
The last term follows from $n^{-1}\sum_i\lambda_i\lambda_i'=G$.\par
\endgroup

\paragraph{DGP 1.}
When $\theta=0$, $M_F\Omega F=\bar\sigma_n^2 M_F F=0$, so $C_{nT}=0$
exactly in both designs \citep[p.~1247]{Bai2009}. For $\theta\ne0$,
$M_F\Omega F$ can be nonzero. In DGP~1, $M_F$ removes $F\lambda_i$
and $F\mathbf 1_2$ from $X_i$. The time-invariant component satisfies
\[
 \frac{\mathbf{1}_T'A}{T}
 =\left(\frac{\mathbf{1}_T'\Omega F}{T}
 -\frac{\mathbf{1}_T'F}{T}\,Q^{-1}\frac{F'\Omega F}{T}\right)Q^{-1}
 =o(1).
\]
The mean-zero stationary AR(1) factors are ergodic, so their sample
means at each fixed lag converge to zero. For any lag cutoff $H$,
Cauchy--Schwarz bounds the contribution of longer lags by a constant
times $\sum_{|h|>H}|\theta|^{|h|}$ for large $T$. This bound vanishes
as $H\to\infty$.
Thus $T^{-1}\mathbf{1}_T'\Omega F\to0$ and $T^{-1}F'\Omega F$
remains bounded. Also, $n^{-1}\sum_i b_i\lambda_i\to\mathbf{1}_2$.

Conditional on $F$, $\Lambda$, and the variances, the innovation
term has mean zero and variance
$\operatorname{tr}(A'AG^{-1})/(nT^2)=O((nT)^{-1})$ almost surely.
The bound is summable in $T$. Applying Chebyshev's inequality
conditionally and then the Borel--Cantelli lemma gives convergence
of this term to zero. Thus $C_{nT}=o(1)$ in DGP~1 even with serial
correlation, although $C_{nT}$ can be nonzero in finite samples.

\paragraph{DGP 2.}
The first two terms remain negligible. The lagged interaction
contributes through $T^{-1}F_-' A$. For either factor component $f$
and its lag $f_-$, $f_-'f/T\to\rho$. Cross products between the two
independent factor components tend to zero at each fixed lag.
Expanding $M_F$ and using $Q\to I_2$, we obtain
\[
 \frac{f_-'M_F\Omega f}{T}
 =\frac{f_-'\Omega f}{T}-\rho\,\frac{f'\Omega f}{T}+o(1).
\]
At lag $h=t-s$, $E(f_{t-1}f_s)=\rho^{|h-1|}$ and
$E(f_tf_s)=\rho^{|h|}$. The ergodic theorem and absolute summability give
\begin{align*}
 \lim_{T\to\infty}\frac{f_-'M_F\Omega f}{T}
 &=\sum_{h\in\mathbb Z}\theta^{|h|}
       \left(\rho^{|h-1|}-\rho\,\rho^{|h|}\right)\\
 &=(1-\rho^2)\sum_{h=1}^\infty\theta^h\rho^{h-1}
   =\frac{\theta(1-\rho^2)}{1-\rho\theta}.
\end{align*}
Terms with $h\le0$ cancel. Both diagonal limits enter the trace
since $Q^{-1}\to I_2$. Dividing by $D_{nT}\to2$ gives
$C_{nT}=C_0+o(1)$ with $C_0=-\theta(1-\rho^2)/(1-\rho\theta)$.
At $\theta=0.2,0.4,0.6$, the respective coefficients are
$-0.194,-0.414,-0.666$. The resulting shift in the limiting
distribution of $\sqrt{nT}(\hat\beta-\beta_0)$ is $\sqrt c\,C_0$.

In both designs the cross-sectional term $\Psi_{nT}$ vanishes exactly
under common variance because $XM_\Lambda\Lambda=0$. With individual
variances, the same identity allows us to replace $\sigma_i^2$ by
$\sigma_i^2-1$ in $\Psi_{nT}$. These centred weights are independent
of the design and of one another. The conditional variance of this
weighted average given $(X,F,\Lambda)$ is $O_P(n^{-1})$ by the finite
fourth moments and the Gram matrix limits. Hence $\Psi_{nT}=o_P(1)$.

\subsection{Bias coefficients and regularity conditions in DGP 3}
\label{sup:both}
Let $H_n=\operatorname{diag}(h_1,\ldots,h_n)$, $S=I_n+\kappa H_n/2$ and
$B_n=\Lambda'H_n\Lambda/n$. Relative to DGP~2, the extra term in $X$
is $F\Lambda'H_n$, which $M_F$ removes from $Z$ and $C_{nT}$.
For the uniform innovations, $\|\Xi\|_F^2/(nT)\to_P1$ and
$\|P_F\Xi\|_F^2+\|\Xi P_\Lambda\|_F^2\le4\|\Xi\|_{\rm op}^2=O_P(T)$.
The cross product in Section~\ref{sup:deriv} has the same variance
bound. Since the factor autocovariances are unchanged and $\bar\sigma_n^2=1$,
\[
 D_0=2,\qquad J=1+L(\theta),\qquad
 C_0=-\frac{\theta(1-\rho^2)}{1-\rho\theta}.
\]
For the cross-sectional bias, the loading projection leaves
$F\Lambda'H_nM_\Lambda$. In the formula for $\Psi_{nT}$ in
Theorem~\ref{Thm1}, the factor Gram matrix cancels. Using
$M_\Lambda\Lambda=0$ and $H_n^2=I_n$, we have
\[
 \frac{\Lambda'H_nM_\Lambda S\Lambda}{n}
 =\frac{\kappa}{2}\big(G-B_nG^{-1}B_n\big)
 \xrightarrow{P}\frac{\kappa}{2}I_2 .
\]
Here $G\xrightarrow{P} I_2$ and $B_n\xrightarrow{P}0$ by the law of large numbers
in each group. The terms proportional to $\Lambda'$ vanish after
the loading projection. The remaining common component and regressor
innovation contribute $o_P(1)$ since
$\Lambda'SM_\Lambda\mathbf 1_n=O_P(\sqrt n)$ and
$\Lambda'SM_\Lambda\Xi'F=O_P(\sqrt{nT})$. Consequently,
\[
 \Psi_{nT}=-D_{nT}^{-1}
 \operatorname{tr}\!\left(G^{-1}
 \frac{\Lambda'H_nM_\Lambda S\Lambda}{n}\right)+o_P(1).
\]
With two factors and $D_0=2$, this gives $\Psi_0=-\kappa/2$
and hence \eqref{eq:mc-both}.

Since $\operatorname{rank}(X-\Xi)\le5$, the identification bound
in Section~\ref{sup:gpy-conditions} applies with nine in place of seven.
The independent, centred, bounded entries give
$\|\Xi\|_{\rm op}=O_P(\sqrt T)$. Both Gram matrices converge to $I_2$.
The factor columns are collinear over $m$ consecutive periods with
probability $\{(1+\rho^2)/2\}^{m-1}\to0$ for the full and half samples.
The conditional Gaussian score argument in Section~\ref{sup:gpy-jackknife}
uses only the first four moments of the regressor innovations.
The Gaussian
errors satisfy
$\operatorname{Cov}(\varepsilon_{it}^2,\varepsilon_{is}^2)
 =2\sigma_i^4\theta^{2|t-s|}$ and
$E|a'\varepsilon_i|^8=105(a'\Omega_i a)^4$.
Together with $|\Omega_i(t,s)|\le1.5(0.6)^{|t-s|}$, these verify
Assumptions~\ref{wild bootstrap assu:2},
\ref{wild bootstrap assu:4} and~\ref{wild bootstrap assu:5}.
By Section~\ref{sup:pilot}, $\hat\ell$ has order $T^{1/3}$ for
$\theta>0$. For $\theta=0$, $\hat\ell=o_P(T^{1/3})$ and the diagonal
case of Theorem~\ref{wild bootstrap consistency} applies.

\subsection{Bias, standard errors and rejection frequencies}
\label{sup:freq}
Each of the 96 cells in Tables~\ref{tab:mc-dgp1}--\ref{tab:mc-dgp3}
uses 1,000 replications, giving a Monte Carlo standard error of
$0.0069$ at size $0.05$. Section~\ref{subsec:mc-implementation} defines the tests.

\paragraph{Bias correction and standard errors.}
In DGP~1, the LS test can overreject even though $C_{nT}=o(1)$.
For $(n,T)=(100,50)$, $\theta=0.6$, and a common variance, the
mean clustered standard error is $0.01522$, whereas the Monte Carlo
standard deviation of the LS estimator is $0.01871$. The LS and
analytically corrected tests reject in $12.3\%$ and $13.7\%$ of
samples, respectively. In DGP~2, the analytical correction reduces
the absolute bias from $0.01165$ to $0.00506$ and the rejection
frequency from $17.9\%$ to $14.0\%$. The mean HAC standard error
of $0.01335$ still falls short of the standard deviation of the
corrected estimator, $0.01734$.

\paragraph{Partition and studentization.}
From DGP~1 to DGP~2, the mean absolute size distortion of the
Rademacher $t$ test rises from 0.59 to 2.06 percentage points for CWB
and from 0.47 to 0.70 for BWB. At $\theta=0.6$ in DGP~2, the
CWB--BWB rejection gaps are 3.44 and 4.25 points for Rademacher
and Gaussian multipliers. The paired Monte Carlo standard errors
are 0.34 and 0.36 points. We average over both variance specifications
within each replication before combining the four independent panel sizes.

At $(n,T)=(100,50)$, $\theta=0.6$ and common variance, studentizing
the Rademacher BWB test reduces rejection from $10.6\%$ to $5.6\%$
in DGP~1 and from $12.3\%$ to $7.1\%$ in DGP~2.
Across the 64 cells, mean absolute deviations from $5\%$ for
the basic, equal-tailed $t$ and Wald BWB tests are, respectively,
2.92, 0.58 and 1.34 percentage points with Rademacher multipliers
and 2.77, 0.54 and 1.40 with Gaussian multipliers. The deviations
for LS, Bai and GPY are 3.98, 4.23 and 26.69 points.

\paragraph{Cross-sectional bias in DGP~3.}
By \eqref{eq:mc-both}, switching from $\kappa=-1$ to $\kappa=1$
changes the leading bias by $-1/n$. At $n=T=100$ and $\theta=0.6$,
the predicted biases for $\kappa=1$ and $-1$ are $-0.01166$
and $-0.00166$. The simulated LS means are $-0.01121$ and
$-0.00105$, with paired difference $-0.01015$ (Monte Carlo
standard error $0.00021$). At $\theta=0$ the difference is
$-0.01002$ ($0.00013$). Averaging $\hat\beta^\ast-\hat\beta$ over
all 300 BWB draws at $\theta=0.6$ gives paired differences of
$-0.00886$ and $-0.00890$ for Rademacher and Gaussian multipliers.
Both capture most of the change but understate its magnitude.

Across the 24 cells with both bias terms nonzero
(Table~\ref{tab:mc-dgp3}), both equal-tailed BWB $t$ tests reject
in $6.26\%$ of samples, compared with $16.67\%$ for LS, $12.03\%$
for Bai and $49.23\%$ for GPY. Overrejection is most evident
when the biases reinforce each other. At $n=T=50$, $\theta=0.6$
and $\kappa=1$, the two BWB $t$ tests reject in $8.7\%$ and $8.9\%$
of samples.

\begin{table}[p]
\centering
\caption{DGP~1. Rejection frequencies without a lagged factor interaction (\%).}
\label{tab:mc-dgp1}
\footnotesize
\setlength{\tabcolsep}{1.05pt}
\renewcommand{\arraystretch}{1.2}
\begin{tabular*}{\linewidth}{@{\extracolsep{\fill}}lrrrrrrrrrrrrrrrrr@{}}
\toprule
& & & \multicolumn{3}{c}{Benchmarks} & \multicolumn{6}{c}{Cluster wild} & \multicolumn{6}{c}{Block wild} \\
\cmidrule(lr){4-6}\cmidrule(lr){7-12}\cmidrule(l){13-18}
& & & & & & \multicolumn{3}{c}{Rademacher} & \multicolumn{3}{c}{Gaussian} & \multicolumn{3}{c}{Rademacher} & \multicolumn{3}{c}{Gaussian} \\
\cmidrule(lr){7-9}\cmidrule(lr){10-12}\cmidrule(lr){13-15}\cmidrule(l){16-18}
$(n,T)$ & $\theta$ & $\bar\ell$ & LS & Bai & GPY & B & $t$ & W & B & $t$ & W & B & $t$ & W & B & $t$ & W \\
\midrule
\multicolumn{18}{@{}l}{\textbf{Panel A. Common error variance}}\\[2pt]
(50,50) & 0.0 & 2.32 & 7.1 & 6.5 & 30.5 & 6.2 & 4.8 & 4.7 & 5.4 & 4.8 & 5.3 & 5.8 & 5.1 & 5.5 & 5.4 & 4.7 & 5.0 \\
 & 0.2 & 3.62 & 8.0 & 8.4 & 33.4 & 6.8 & 5.0 & 5.3 & 6.4 & 5.5 & 5.9 & 7.6 & 5.1 & 5.8 & 7.7 & 5.3 & 6.0 \\
 & 0.4 & 5.32 & 9.0 & 11.1 & 37.9 & 7.1 & 4.6 & 5.6 & 7.1 & 5.3 & 5.6 & 8.9 & 5.4 & 6.0 & 8.6 & 5.3 & 5.4 \\
 & 0.6 & 8.01 & 11.5 & 14.2 & 44.0 & 9.2 & 6.6 & 6.9 & 8.4 & 7.2 & 7.0 & 11.9 & 5.4 & 6.9 & 11.5 & 5.2 & 6.6 \\
\addlinespace[3pt]
(100,50) & 0.0 & 2.32 & 5.0 & 5.5 & 29.1 & 4.1 & 3.5 & 4.3 & 3.8 & 3.6 & 4.2 & 4.8 & 3.5 & 4.1 & 4.6 & 3.9 & 4.1 \\
 & 0.2 & 3.68 & 6.2 & 7.4 & 32.3 & 5.0 & 4.0 & 5.0 & 4.8 & 3.9 & 5.4 & 5.7 & 3.7 & 4.9 & 5.9 & 4.1 & 5.0 \\
 & 0.4 & 5.33 & 7.5 & 9.3 & 35.8 & 5.8 & 4.9 & 5.8 & 5.6 & 5.1 & 6.2 & 8.4 & 4.6 & 5.2 & 8.1 & 4.9 & 6.3 \\
 & 0.6 & 8.14 & 12.3 & 13.7 & 42.3 & 9.1 & 7.6 & 8.4 & 9.4 & 8.4 & 9.5 & 10.6 & 5.6 & 8.3 & 11.5 & 6.1 & 8.8 \\
\addlinespace[3pt]
(50,100) & 0.0 & 2.17 & 7.2 & 6.5 & 23.6 & 6.8 & 4.8 & 6.1 & 5.8 & 5.1 & 6.3 & 6.4 & 4.7 & 5.6 & 5.6 & 5.1 & 5.8 \\
 & 0.2 & 4.01 & 7.8 & 7.8 & 24.6 & 6.5 & 5.2 & 6.4 & 5.8 & 5.6 & 6.0 & 7.4 & 5.7 & 5.8 & 7.0 & 4.9 & 5.9 \\
 & 0.4 & 6.09 & 8.0 & 8.5 & 29.4 & 7.6 & 5.3 & 6.0 & 5.8 & 5.4 & 6.2 & 7.3 & 4.8 & 6.0 & 7.2 & 5.0 & 6.0 \\
 & 0.6 & 9.30 & 8.8 & 10.4 & 34.6 & 7.8 & 5.6 & 6.0 & 7.0 & 6.1 & 6.2 & 9.1 & 4.8 & 6.0 & 8.2 & 5.0 & 6.3 \\
\addlinespace[3pt]
(100,100) & 0.0 & 2.19 & 7.2 & 6.8 & 21.9 & 6.2 & 5.2 & 6.3 & 6.0 & 5.3 & 5.5 & 5.6 & 5.4 & 6.3 & 5.6 & 5.1 & 5.9 \\
 & 0.2 & 4.01 & 7.0 & 8.4 & 23.9 & 6.3 & 5.0 & 5.7 & 5.6 & 5.2 & 5.8 & 6.6 & 4.6 & 6.3 & 7.4 & 5.7 & 6.3 \\
 & 0.4 & 6.05 & 7.1 & 8.4 & 26.2 & 6.2 & 5.1 & 6.1 & 5.7 & 4.8 & 5.7 & 7.5 & 5.1 & 5.4 & 6.9 & 5.2 & 5.9 \\
 & 0.6 & 9.33 & 7.6 & 9.2 & 31.7 & 6.5 & 5.6 & 5.8 & 6.4 & 5.9 & 6.1 & 8.1 & 5.5 & 6.0 & 7.8 & 5.5 & 6.2 \\
\addlinespace[5pt]
\multicolumn{18}{@{}l}{\textbf{Panel B. Individual-specific error variances}}\\[2pt]
(50,50) & 0.0 & 2.33 & 7.4 & 6.8 & 30.2 & 6.2 & 4.6 & 4.9 & 5.3 & 5.3 & 5.0 & 6.0 & 4.9 & 5.3 & 5.6 & 4.7 & 5.4 \\
 & 0.2 & 3.61 & 8.1 & 8.1 & 32.4 & 6.9 & 5.3 & 5.7 & 6.0 & 5.4 & 5.4 & 7.4 & 5.4 & 6.1 & 7.5 & 5.4 & 5.3 \\
 & 0.4 & 5.35 & 9.2 & 10.3 & 37.6 & 7.8 & 4.8 & 5.5 & 6.7 & 5.4 & 5.5 & 8.2 & 5.2 & 5.8 & 8.1 & 5.4 & 6.0 \\
 & 0.6 & 7.98 & 11.6 & 14.6 & 43.7 & 9.3 & 6.1 & 7.1 & 8.2 & 6.7 & 6.9 & 12.2 & 5.4 & 6.5 & 11.1 & 5.6 & 6.8 \\
\addlinespace[3pt]
(100,50) & 0.0 & 2.31 & 5.8 & 5.8 & 28.6 & 4.6 & 3.4 & 5.0 & 4.3 & 3.8 & 4.5 & 5.3 & 3.2 & 4.8 & 4.9 & 3.5 & 4.4 \\
 & 0.2 & 3.68 & 6.5 & 7.8 & 32.4 & 5.1 & 4.1 & 4.7 & 4.3 & 4.6 & 5.1 & 5.9 & 4.0 & 4.4 & 6.5 & 4.3 & 5.1 \\
 & 0.4 & 5.33 & 8.1 & 9.6 & 36.7 & 5.9 & 4.8 & 5.8 & 5.7 & 5.4 & 6.0 & 7.7 & 4.1 & 5.5 & 7.8 & 4.2 & 5.6 \\
 & 0.6 & 8.11 & 12.0 & 13.9 & 42.2 & 8.7 & 6.9 & 7.6 & 8.8 & 8.2 & 9.1 & 10.8 & 5.3 & 7.4 & 10.2 & 6.1 & 7.9 \\
\addlinespace[3pt]
(50,100) & 0.0 & 2.19 & 7.3 & 6.6 & 23.9 & 6.3 & 4.9 & 5.1 & 5.4 & 5.2 & 5.6 & 5.9 & 5.1 & 5.3 & 5.6 & 4.9 & 5.6 \\
 & 0.2 & 4.00 & 7.6 & 8.6 & 24.5 & 6.5 & 5.1 & 5.7 & 5.3 & 5.6 & 5.9 & 7.2 & 4.9 & 6.0 & 7.3 & 4.7 & 5.8 \\
 & 0.4 & 6.10 & 8.2 & 9.4 & 28.3 & 7.3 & 5.1 & 5.9 & 5.3 & 5.3 & 5.9 & 7.8 & 5.7 & 6.1 & 7.8 & 4.7 & 5.8 \\
 & 0.6 & 9.27 & 8.7 & 11.0 & 35.4 & 7.8 & 5.4 & 6.7 & 6.4 & 6.4 & 6.8 & 9.3 & 5.1 & 6.2 & 9.3 & 4.8 & 6.4 \\
\addlinespace[3pt]
(100,100) & 0.0 & 2.18 & 7.7 & 7.7 & 22.6 & 6.3 & 5.3 & 6.0 & 5.8 & 5.2 & 5.7 & 6.3 & 5.5 & 6.2 & 5.8 & 5.1 & 5.5 \\
 & 0.2 & 4.01 & 6.6 & 8.3 & 25.3 & 6.0 & 5.0 & 5.6 & 5.1 & 5.2 & 5.8 & 6.9 & 5.2 & 6.0 & 6.9 & 5.4 & 5.8 \\
 & 0.4 & 6.07 & 7.3 & 8.7 & 27.3 & 6.4 & 5.5 & 6.2 & 5.6 & 5.3 & 6.0 & 7.9 & 5.1 & 6.3 & 7.8 & 5.0 & 5.7 \\
 & 0.6 & 9.33 & 8.1 & 9.9 & 31.7 & 6.9 & 6.2 & 6.3 & 6.3 & 6.0 & 6.3 & 9.1 & 5.5 & 6.1 & 8.4 & 5.1 & 6.5 \\
\bottomrule
\end{tabular*}
\par\smallskip
\begin{minipage}{\linewidth}\footnotesize\setlength{\baselineskip}{11pt}
\textit{Notes.} Each cell uses 1,000 replications and 300 bootstrap draws for two-sided
5\% tests. B and $t$ denote equal-tailed basic and studentized tests. W denotes the
Wald test. The cluster wild bootstrap uses one multiplier per individual.
The third column reports the mean selected block length for the block wild bootstrap.
LS clusters by individual. Bai uses analytical bias correction and Bartlett HAC.
GPY uses the dependent wild bootstrap of \citet{GaoPengYan2024}.
\end{minipage}
\end{table}

\begin{table}[p]
\centering
\caption{DGP~2. Rejection frequencies with a lagged factor interaction (\%).}
\label{tab:mc-dgp2}
\footnotesize
\setlength{\tabcolsep}{1.05pt}
\renewcommand{\arraystretch}{1.2}
\begin{tabular*}{\linewidth}{@{\extracolsep{\fill}}lrrrrrrrrrrrrrrrrr@{}}
\toprule
& & & \multicolumn{3}{c}{Benchmarks} & \multicolumn{6}{c}{Cluster wild} & \multicolumn{6}{c}{Block wild} \\
\cmidrule(lr){4-6}\cmidrule(lr){7-12}\cmidrule(l){13-18}
& & & & & & \multicolumn{3}{c}{Rademacher} & \multicolumn{3}{c}{Gaussian} & \multicolumn{3}{c}{Rademacher} & \multicolumn{3}{c}{Gaussian} \\
\cmidrule(lr){7-9}\cmidrule(lr){10-12}\cmidrule(lr){13-15}\cmidrule(l){16-18}
$(n,T)$ & $\theta$ & $\bar\ell$ & LS & Bai & GPY & B & $t$ & W & B & $t$ & W & B & $t$ & W & B & $t$ & W \\
\midrule
\multicolumn{18}{@{}l}{\textbf{Panel A. Common error variance}}\\[2pt]
(50,50) & 0.0 & 2.32 & 7.7 & 7.5 & 30.2 & 5.9 & 4.6 & 4.9 & 6.0 & 5.5 & 5.4 & 6.8 & 4.7 & 5.4 & 6.4 & 4.8 & 5.3 \\
 & 0.2 & 3.62 & 9.4 & 9.0 & 33.7 & 7.4 & 5.5 & 5.9 & 6.8 & 6.1 & 6.1 & 8.1 & 5.8 & 6.4 & 7.8 & 5.8 & 6.5 \\
 & 0.4 & 5.32 & 11.3 & 10.3 & 38.9 & 10.2 & 7.2 & 6.9 & 9.0 & 7.8 & 6.9 & 9.2 & 6.0 & 7.4 & 9.1 & 5.8 & 7.4 \\
 & 0.6 & 8.01 & 14.0 & 14.7 & 45.5 & 12.1 & 8.7 & 8.4 & 11.8 & 10.3 & 8.2 & 13.9 & 6.7 & 9.0 & 11.6 & 5.9 & 8.8 \\
\addlinespace[3pt]
(100,50) & 0.0 & 2.32 & 5.7 & 6.4 & 29.5 & 4.6 & 3.7 & 4.5 & 4.3 & 3.8 & 4.8 & 5.2 & 3.3 & 4.4 & 5.5 & 3.5 & 4.5 \\
 & 0.2 & 3.68 & 7.2 & 8.6 & 33.2 & 5.8 & 5.0 & 5.2 & 4.9 & 5.4 & 4.9 & 6.4 & 4.4 & 5.3 & 5.3 & 4.3 & 4.9 \\
 & 0.4 & 5.33 & 12.0 & 10.7 & 36.6 & 9.2 & 8.0 & 7.9 & 8.5 & 8.4 & 8.6 & 7.5 & 5.0 & 7.4 & 9.1 & 5.8 & 7.7 \\
 & 0.6 & 8.14 & 17.9 & 14.0 & 42.8 & 14.3 & 13.2 & 11.8 & 13.9 & 13.6 & 12.7 & 12.3 & 7.1 & 9.5 & 11.8 & 7.3 & 9.4 \\
\addlinespace[3pt]
(50,100) & 0.0 & 2.17 & 8.2 & 6.8 & 24.1 & 7.2 & 5.1 & 6.3 & 5.7 & 5.2 & 5.2 & 6.6 & 5.0 & 5.5 & 6.1 & 5.0 & 5.6 \\
 & 0.2 & 4.01 & 8.0 & 8.3 & 25.5 & 7.3 & 5.2 & 6.0 & 6.9 & 6.3 & 6.1 & 7.3 & 5.3 & 6.0 & 7.2 & 5.0 & 6.1 \\
 & 0.4 & 6.09 & 8.9 & 9.4 & 29.5 & 7.6 & 6.0 & 6.4 & 7.4 & 6.8 & 6.3 & 8.1 & 5.4 & 6.4 & 8.3 & 5.0 & 6.4 \\
 & 0.6 & 9.30 & 10.7 & 10.5 & 35.3 & 9.8 & 7.6 & 7.1 & 8.7 & 7.9 & 7.3 & 9.0 & 5.0 & 6.3 & 9.3 & 5.2 & 7.3 \\
\addlinespace[3pt]
(100,100) & 0.0 & 2.19 & 7.6 & 7.6 & 22.8 & 5.4 & 4.8 & 5.9 & 5.4 & 4.9 & 5.7 & 6.0 & 5.2 & 6.0 & 6.1 & 5.3 & 5.7 \\
 & 0.2 & 4.01 & 7.4 & 8.0 & 24.8 & 6.8 & 6.5 & 6.6 & 6.4 & 6.6 & 6.8 & 7.3 & 4.9 & 6.6 & 7.6 & 5.5 & 6.4 \\
 & 0.4 & 6.05 & 9.3 & 8.4 & 27.3 & 8.5 & 7.6 & 7.3 & 8.4 & 8.4 & 8.0 & 7.5 & 5.1 & 7.3 & 7.4 & 5.3 & 7.4 \\
 & 0.6 & 9.33 & 11.7 & 9.1 & 32.7 & 10.1 & 9.3 & 9.5 & 10.9 & 10.0 & 10.2 & 8.6 & 6.0 & 7.3 & 8.1 & 5.6 & 7.8 \\
\addlinespace[5pt]
\multicolumn{18}{@{}l}{\textbf{Panel B. Individual-specific error variances}}\\[2pt]
(50,50) & 0.0 & 2.33 & 8.1 & 7.4 & 29.6 & 6.0 & 4.7 & 5.4 & 5.6 & 5.3 & 4.9 & 6.2 & 5.0 & 5.7 & 6.6 & 5.2 & 5.5 \\
 & 0.2 & 3.61 & 9.5 & 9.0 & 33.4 & 7.4 & 6.0 & 6.2 & 6.8 & 7.2 & 6.1 & 7.8 & 6.2 & 6.6 & 7.9 & 5.5 & 6.5 \\
 & 0.4 & 5.35 & 12.1 & 10.8 & 37.9 & 10.5 & 8.2 & 7.2 & 9.7 & 8.1 & 7.3 & 9.7 & 6.5 & 7.8 & 9.7 & 6.5 & 7.4 \\
 & 0.6 & 7.98 & 15.1 & 14.1 & 45.0 & 12.1 & 8.8 & 8.6 & 11.4 & 10.4 & 8.5 & 12.6 & 6.8 & 9.0 & 12.2 & 6.4 & 8.7 \\
\addlinespace[3pt]
(100,50) & 0.0 & 2.31 & 6.0 & 6.4 & 30.0 & 4.5 & 3.0 & 4.3 & 4.3 & 3.7 & 3.9 & 5.6 & 3.7 & 4.8 & 4.4 & 3.7 & 4.8 \\
 & 0.2 & 3.67 & 7.2 & 8.0 & 32.6 & 5.9 & 5.6 & 5.2 & 5.2 & 5.1 & 5.0 & 6.7 & 4.2 & 4.8 & 6.0 & 4.1 & 4.6 \\
 & 0.4 & 5.33 & 11.1 & 10.3 & 36.8 & 8.8 & 8.3 & 8.0 & 8.6 & 8.3 & 7.5 & 8.3 & 5.5 & 7.4 & 8.5 & 5.3 & 7.4 \\
 & 0.6 & 8.11 & 17.5 & 13.8 & 42.9 & 14.9 & 13.0 & 12.1 & 13.3 & 13.0 & 12.5 & 11.8 & 6.4 & 8.9 & 12.2 & 6.9 & 10.1 \\
\addlinespace[3pt]
(50,100) & 0.0 & 2.19 & 8.1 & 7.2 & 25.2 & 6.8 & 4.5 & 5.8 & 5.2 & 5.2 & 5.9 & 6.6 & 5.1 & 5.4 & 6.1 & 4.5 & 5.6 \\
 & 0.2 & 4.00 & 8.2 & 9.0 & 25.2 & 7.0 & 5.6 & 5.6 & 6.4 & 6.5 & 5.9 & 7.7 & 5.6 & 5.5 & 7.5 & 4.8 & 5.5 \\
 & 0.4 & 6.09 & 9.1 & 9.7 & 28.5 & 7.5 & 6.1 & 6.7 & 6.9 & 7.1 & 6.0 & 8.4 & 5.4 & 6.5 & 8.1 & 5.5 & 6.4 \\
 & 0.6 & 9.27 & 11.2 & 11.2 & 35.4 & 9.8 & 6.8 & 7.2 & 9.1 & 7.7 & 7.4 & 9.8 & 5.5 & 6.1 & 9.8 & 5.5 & 6.9 \\
\addlinespace[3pt]
(100,100) & 0.0 & 2.18 & 7.2 & 7.6 & 23.7 & 5.9 & 5.1 & 5.6 & 5.5 & 5.3 & 5.3 & 6.1 & 5.3 & 6.1 & 6.4 & 5.1 & 5.8 \\
 & 0.2 & 4.01 & 8.3 & 8.4 & 24.8 & 6.8 & 6.3 & 6.4 & 6.6 & 6.9 & 7.0 & 7.3 & 5.4 & 6.6 & 7.0 & 5.5 & 6.6 \\
 & 0.4 & 6.07 & 9.8 & 9.1 & 28.1 & 8.0 & 7.3 & 7.6 & 8.5 & 8.2 & 8.3 & 7.6 & 5.7 & 6.6 & 7.1 & 5.5 & 7.9 \\
 & 0.6 & 9.33 & 11.5 & 10.5 & 32.5 & 9.6 & 9.2 & 9.0 & 9.9 & 9.7 & 9.9 & 9.1 & 5.6 & 7.8 & 9.0 & 5.8 & 8.0 \\
\bottomrule
\end{tabular*}
\par\smallskip
\begin{minipage}{\linewidth}\footnotesize\setlength{\baselineskip}{11pt}
\textit{Notes.} Each cell uses 1,000 replications and 300 bootstrap draws for two-sided
5\% tests. B and $t$ denote equal-tailed basic and studentized tests. W denotes the
Wald test. The cluster wild bootstrap uses one multiplier per individual.
The third column reports the mean selected block length for the block wild bootstrap.
LS clusters by individual. Bai uses analytical bias correction and Bartlett HAC.
GPY uses the dependent wild bootstrap of \citet{GaoPengYan2024}.
\end{minipage}
\end{table}

\begin{table}[p]
\centering
\caption{DGP~3. Rejection frequencies with cross-sectional bias (\%).}
\label{tab:mc-dgp3}
\footnotesize
\setlength{\tabcolsep}{1.05pt}
\renewcommand{\arraystretch}{1.2}
\begin{tabular*}{\linewidth}{@{\extracolsep{\fill}}lrrrrrrrrrrrrrrrrr@{}}
\toprule
& & & \multicolumn{3}{c}{Benchmarks} & \multicolumn{6}{c}{Cluster wild} & \multicolumn{6}{c}{Block wild} \\
\cmidrule(lr){4-6}\cmidrule(lr){7-12}\cmidrule(l){13-18}
& & & & & & \multicolumn{3}{c}{Rademacher} & \multicolumn{3}{c}{Gaussian} & \multicolumn{3}{c}{Rademacher} & \multicolumn{3}{c}{Gaussian} \\
\cmidrule(lr){7-9}\cmidrule(lr){10-12}\cmidrule(lr){13-15}\cmidrule(l){16-18}
$(n,T)$ & $\theta$ & $\bar\ell$ & LS & Bai & GPY & B & $t$ & W & B & $t$ & W & B & $t$ & W & B & $t$ & W \\
\midrule
\multicolumn{18}{@{}l}{\textbf{Panel A. $\kappa=1$, $\Psi_0=-0.5$}}\\[2pt]
(50,50) & 0.0 & 2.30 & 14.0 & 9.2 & 50.0 & 6.9 & 5.5 & 6.5 & 5.6 & 6.1 & 7.9 & 7.9 & 5.1 & 7.1 & 7.7 & 5.7 & 7.5 \\
 & 0.2 & 3.56 & 17.7 & 10.3 & 50.0 & 8.0 & 5.3 & 8.9 & 6.7 & 7.9 & 10.3 & 8.9 & 5.8 & 8.3 & 8.4 & 5.9 & 8.8 \\
 & 0.4 & 5.30 & 22.0 & 13.2 & 53.3 & 11.5 & 8.2 & 12.9 & 9.2 & 10.2 & 14.6 & 10.9 & 6.8 & 9.6 & 11.1 & 6.5 & 9.8 \\
 & 0.6 & 7.92 & 25.9 & 17.8 & 58.3 & 16.7 & 11.6 & 16.5 & 15.7 & 14.5 & 17.1 & 16.6 & 8.7 & 12.3 & 16.4 & 8.9 & 12.7 \\
\addlinespace[3pt]
(100,50) & 0.0 & 2.32 & 10.8 & 7.8 & 42.9 & 4.9 & 4.5 & 6.2 & 4.3 & 5.4 & 7.1 & 7.3 & 4.8 & 6.2 & 5.4 & 4.3 & 6.5 \\
 & 0.2 & 3.62 & 15.0 & 9.8 & 45.1 & 7.3 & 6.4 & 9.7 & 6.1 & 7.2 & 10.2 & 7.9 & 6.2 & 8.4 & 7.3 & 6.0 & 8.2 \\
 & 0.4 & 5.30 & 21.4 & 12.3 & 49.7 & 11.7 & 10.0 & 15.1 & 10.6 & 11.6 & 15.6 & 10.6 & 5.9 & 9.7 & 10.4 & 6.0 & 10.6 \\
 & 0.6 & 8.01 & 29.0 & 17.0 & 56.7 & 17.9 & 15.0 & 20.2 & 16.7 & 17.0 & 21.4 & 15.4 & 8.2 & 11.5 & 14.8 & 8.6 & 13.3 \\
\addlinespace[3pt]
(50,100) & 0.0 & 2.23 & 22.1 & 9.2 & 53.1 & 8.0 & 6.8 & 8.3 & 5.4 & 9.4 & 13.5 & 7.6 & 6.5 & 9.6 & 7.4 & 6.5 & 9.7 \\
 & 0.2 & 3.99 & 25.2 & 11.0 & 52.9 & 9.4 & 7.0 & 10.2 & 7.1 & 10.9 & 15.4 & 9.2 & 6.9 & 10.0 & 9.5 & 7.3 & 10.2 \\
 & 0.4 & 6.10 & 26.8 & 12.8 & 53.8 & 11.0 & 8.5 & 12.8 & 9.2 & 11.4 & 17.3 & 11.4 & 7.3 & 10.4 & 11.3 & 8.0 & 10.2 \\
 & 0.6 & 9.26 & 27.7 & 13.8 & 56.1 & 14.7 & 9.7 & 15.5 & 12.1 & 13.5 & 18.4 & 12.9 & 7.1 & 10.4 & 13.0 & 6.7 & 11.4 \\
\addlinespace[3pt]
(100,100) & 0.0 & 2.20 & 13.8 & 7.8 & 40.9 & 6.7 & 6.1 & 7.9 & 5.3 & 6.5 & 8.3 & 6.3 & 5.9 & 8.8 & 7.3 & 5.9 & 8.9 \\
 & 0.2 & 4.01 & 17.1 & 8.9 & 41.6 & 8.1 & 7.0 & 10.1 & 6.1 & 8.4 & 11.6 & 7.5 & 5.9 & 8.4 & 7.9 & 6.5 & 9.2 \\
 & 0.4 & 6.09 & 19.3 & 10.1 & 43.5 & 10.6 & 9.0 & 13.2 & 8.3 & 9.8 & 13.7 & 8.5 & 6.1 & 8.6 & 8.3 & 5.4 & 8.1 \\
 & 0.6 & 9.32 & 21.2 & 12.1 & 48.5 & 12.6 & 10.1 & 14.9 & 11.0 & 11.6 & 15.8 & 11.0 & 6.5 & 9.1 & 10.8 & 6.7 & 9.2 \\
\addlinespace[5pt]
\multicolumn{18}{@{}l}{\textbf{Panel B. $\kappa=-1$, $\Psi_0=0.5$}}\\[2pt]
(50,50) & 0.0 & 2.33 & 17.3 & 10.3 & 48.2 & 9.7 & 5.0 & 7.5 & 3.7 & 5.7 & 7.8 & 10.2 & 5.6 & 8.6 & 9.8 & 5.4 & 8.4 \\
 & 0.2 & 3.58 & 12.4 & 9.9 & 49.7 & 7.8 & 5.6 & 4.5 & 5.9 & 5.1 & 5.0 & 9.4 & 4.4 & 6.0 & 8.6 & 4.0 & 6.6 \\
 & 0.4 & 5.30 & 9.5 & 11.3 & 52.5 & 10.0 & 7.3 & 3.7 & 7.9 & 6.4 & 3.9 & 10.6 & 5.2 & 5.8 & 9.5 & 5.7 & 5.6 \\
 & 0.6 & 7.88 & 12.5 & 15.6 & 56.0 & 13.5 & 9.1 & 4.0 & 11.4 & 9.0 & 4.1 & 13.3 & 7.0 & 7.0 & 12.8 & 7.0 & 7.2 \\
\addlinespace[3pt]
(100,50) & 0.0 & 2.31 & 10.7 & 6.5 & 41.5 & 5.3 & 4.2 & 4.7 & 4.3 & 4.2 & 4.6 & 5.7 & 4.5 & 4.7 & 6.1 & 4.2 & 4.8 \\
 & 0.2 & 3.61 & 6.9 & 8.2 & 43.2 & 6.2 & 5.2 & 3.4 & 5.7 & 5.4 & 3.1 & 6.6 & 4.3 & 4.2 & 6.2 & 4.9 & 4.3 \\
 & 0.4 & 5.30 & 8.3 & 10.6 & 45.4 & 9.1 & 8.6 & 4.1 & 9.1 & 8.3 & 3.9 & 8.2 & 5.2 & 5.8 & 8.8 & 4.5 & 5.8 \\
 & 0.6 & 8.03 & 14.3 & 14.6 & 51.2 & 15.3 & 13.6 & 6.4 & 15.9 & 14.3 & 6.9 & 12.4 & 7.2 & 8.7 & 11.6 & 7.1 & 9.1 \\
\addlinespace[3pt]
(50,100) & 0.0 & 2.21 & 22.1 & 9.8 & 48.3 & 9.2 & 5.2 & 6.7 & 3.7 & 6.5 & 8.6 & 9.2 & 5.2 & 6.5 & 8.7 & 5.4 & 6.4 \\
 & 0.2 & 3.98 & 15.1 & 10.5 & 46.9 & 7.7 & 5.2 & 4.5 & 4.5 & 5.6 & 5.9 & 10.3 & 5.2 & 6.3 & 9.7 & 5.6 & 5.5 \\
 & 0.4 & 6.09 & 12.2 & 11.2 & 44.7 & 9.2 & 6.2 & 3.7 & 5.7 & 6.0 & 4.5 & 10.6 & 6.0 & 5.7 & 9.5 & 5.4 & 5.4 \\
 & 0.6 & 9.26 & 10.6 & 11.8 & 48.3 & 10.2 & 6.6 & 3.7 & 7.6 & 6.2 & 4.2 & 10.8 & 5.3 & 6.0 & 11.1 & 5.6 & 6.2 \\
\addlinespace[3pt]
(100,100) & 0.0 & 2.20 & 15.1 & 9.0 & 42.8 & 7.5 & 5.9 & 6.5 & 6.2 & 6.2 & 6.6 & 8.0 & 6.9 & 6.2 & 8.4 & 7.0 & 6.4 \\
 & 0.2 & 4.01 & 10.1 & 10.4 & 43.1 & 8.7 & 6.7 & 4.6 & 7.7 & 7.8 & 5.3 & 8.6 & 7.1 & 5.7 & 9.1 & 6.1 & 6.4 \\
 & 0.4 & 6.08 & 9.0 & 11.8 & 43.0 & 9.8 & 7.9 & 4.0 & 8.8 & 8.7 & 3.9 & 10.1 & 5.8 & 6.2 & 8.9 & 5.8 & 6.4 \\
 & 0.6 & 9.31 & 10.9 & 13.7 & 47.9 & 11.3 & 9.9 & 4.5 & 10.7 & 9.7 & 4.7 & 12.0 & 6.2 & 8.2 & 11.7 & 6.1 & 7.3 \\
\bottomrule
\end{tabular*}
\par\smallskip
\begin{minipage}{\linewidth}\footnotesize\setlength{\baselineskip}{11pt}
\textit{Notes.} Each cell uses 1,000 replications and 300 bootstrap draws for two-sided
5\% tests. B and $t$ denote equal-tailed basic and studentized tests. W denotes the
Wald test. The cluster wild bootstrap uses one multiplier per individual.
The third column reports the mean selected block length for the block wild bootstrap.
The panels share draws and reverse the assignment of the two error variances.
For $\theta>0$ the two biases reinforce each other in Panel A and have opposite signs in Panel B.
\end{minipage}
\end{table}

\subsection{Variance and rejection diagnostics for the fixed-loading bootstrap}
\label{subsec:gpy-diagnostic}
For DGPs~1 and~2, let $\bar V^*$ be the mean of $\widehat V_{\rm GPY}^*$
and $\widehat V_{\rm JK}$ the Monte Carlo variance of
$\sqrt{nT}(\hat\beta_{\rm JK}-\beta_0)$. Relative to \eqref{eq:gpy-ratio},
the finite-sample ratio satisfies
$\bar V^*/\widehat V_{\rm JK}=\mathcal R(\theta)
(\bar V^*/V_{\rm GPY}^*)/(\widehat V_{\rm JK}/V_{\rm JK})$.
For DGP~2 at $\theta=0.6$, the bootstrap variance averages $73.4\%$
of its own limit across panel sizes and variance specifications.
The jackknife variance averages $141.0\%$ of its asymptotic value.
The mean of the eight within-design variance ratios is
only $0.213$, compared with the limit of $0.394$.
At $\theta=0$ the corresponding mean ratios are $0.356$ and
$0.344$ in DGPs~1 and~2.

Bartlett weighting helps explain the additional shortfall at positive
$\theta$. For the leading bootstrap score
$q_t=(1+\mathbf 1_2'F_t)a_t+z_t$ and a fixed width $b$, we have
\[
 E\!\left[\frac{q'K(b)q}{T}\right]
 =\bar\sigma_n^2\left\{4+2\sum_{h=1}^{T-1}
  \left(1-\frac hT\right)\left(1-\frac hb\right)_+
  (1+2\rho^h)\theta^h\right\}.
\]
At positive $\theta$ the weights attenuate positive autocovariances.
At $\theta=0$ this effect disappears, while the limiting variance
ratio remains $1/2$.

Using 399 draws or exact conditional quantiles gives average GPY
rejection frequencies of $32.6\%$ and $32.9\%$, respectively.
The bandwidth lower bound binds in 63,996 of 64,000 samples.
With a lower bound of one and exact quantiles, the average is $30.1\%$.
These results concern the published regression formula in our two
designs with cross-sectionally independent errors.

\paragraph{The role of the projection.}
We conduct two additional experiments to isolate the source of the
variance discrepancy in Proposition~\ref{prop:gpy-variance}. First,
we keep the data and the jackknife estimate fixed and replace $W$ by
$\hat Z=M_{\hat F}XM_{\hat\Lambda}$ in both $s$ and $H$ in
\eqref{eq:gpy-law}. Second, we keep the GPY procedure fixed and omit
only $\mathbf 1_2'F_t$ from $X_{it}$. We re-estimate the model on
each modified panel using the same underlying draws. The lagged
interaction remains in DGP~2. In each experiment the limiting
variance ratio is one, as shown in the proof of
Proposition~\ref{prop:gpy-variance}.

\begin{table}[H]
\centering
\caption{Variance and size of the fixed-loading bootstrap.}
\label{tab:gpy-diagnostic}
\small
\setlength{\tabcolsep}{3pt}
\renewcommand{\arraystretch}{1.07}
\begin{tabular*}{\linewidth}{@{\extracolsep{\fill}}lrr rrr rrr@{}}
\toprule
& & &\multicolumn{3}{c}{Variance ratio}
 &\multicolumn{3}{c}{Rejection frequency (\%)}\\
\cmidrule(lr){4-6}\cmidrule(l){7-9}
$n=T$ & DGP & $\theta$ & GPY & Both & Omit & GPY & Both & Omit\\
\midrule
100 & 1 & 0.0 & 0.394 & 0.780 & 0.765 & 23.60 & 10.50 & 11.00\\
 & 1 & 0.6 & 0.275 & 0.654 & 0.670 & 32.60 & 13.30 & 12.80\\
 & 2 & 0.0 & 0.388 & 0.764 & 0.746 & 23.50 & 10.70 & 10.80\\
 & 2 & 0.6 & 0.271 & 0.641 & 0.672 & 33.70 & 13.80 & 13.50\\
\addlinespace
800 & 1 & 0.0 & 0.508 & 1.017 & 1.015 & 16.52 & 5.10 & 5.08\\
 & 1 & 0.6 & 0.364 & 0.899 & 0.901 & 24.12 & 6.76 & 6.66\\
 & 2 & 0.0 & 0.506 & 1.014 & 1.010 & 16.60 & 4.98 & 5.16\\
 & 2 & 0.6 & 0.364 & 0.897 & 0.901 & 24.24 & 6.62 & 6.68\\
\bottomrule
\end{tabular*}
\par\smallskip
\begin{minipage}{\linewidth}\footnotesize\setlength{\baselineskip}{11pt}
\textit{Notes.} GPY uses \eqref{eq:gpy-law}. The columns headed \emph{Both}
use both estimated projections. The \emph{Omit} columns apply GPY
after removing $\mathbf 1_2'F_t$ from the regressor.
Each ratio divides the mean conditional bootstrap variance by the
Monte Carlo variance of the corresponding jackknife slope.
We set $\sigma_i^2=1$ and use 1,000 replications for $n=T=100$ and
5,000 for $n=T=800$. All tests use exact conditional Gaussian quantiles
at the two-sided $5\%$ level and the bandwidth in \eqref{eq:gpy-bandwidth}.
\end{minipage}
\end{table}

At $n=T=800$ and $\theta=0$, the GPY rejection frequencies in
Table~\ref{tab:gpy-diagnostic} are $16.52\%$ and $16.60\%$, close
to the predicted $16.58\%$. Both changes bring rejection frequencies
close to $5\%$. Using the deterministic bandwidth
$b=\lceil T^{1/3}\rceil$ in the original designs gives variance
ratios of $0.508$ and $0.506$. At $\theta=0.6$ the GPY variance ratios
are $0.364$ in both designs, compared with the limit of $0.394$.
Some overrejection remains in both additional experiments under
serial correlation. These comparisons isolate the effect of the
projection in the two designs considered here.

\section{Empirical applications}\label{sup:applications}
\subsection{Effects of divorce law reforms}\label{sup:divorce}

Following \citet{Wolfers2006}, we let the response to unilateral divorce
laws vary with time since adoption
\citep{allen-1992,Friedberg1998,Gray1998,Peters1986,Peters1992}.
We use unweighted LS for log divorce rates \citep[see][]{LeeSolon2011}.
With the duration indicators of the main paper,
\begin{equation}\label{equ: 26}
 Y_{st}=\sum_{j=1}^8\beta_jD_{jst}+u_{st}.
\end{equation}
For adoption year $T_s$, $D_{2st}=\I{2\le t-T_s\le3}$. The additive model is
\begin{equation}\label{equ: 27}
 u_{st}=\alpha_s+\delta_t+\theta_s t+\phi_s t^2+\varepsilon_{st}.
\end{equation}
The interactive specification is
\begin{equation}\label{equ: 28}
 u_{st}=\lambda_s' f_t+\varepsilon_{st},
\end{equation}
which nests \eqref{equ: 27} when
$\lambda_s=(\alpha_s,1,\theta_s,\phi_s)'$ and $f_t=(1,\delta_t,t,t^2)'$.

We maintain strong factors and independent idiosyncratic errors
across states. For residual cross-sectional dependence, see
\citet{BaiLiao2017} and \citet{GongKim2024a}. For a single reform
indicator under weak factors, see \citet[Table~5]{armstrong2026}.

Of 1,584 observations in 1956--1988, 459 precede adoption and 627
are in the 19 jurisdictions without a reform. Alaska and Oklahoma
enter with reforms in force. The seven-factor benchmark draws on
the stability of the estimates in the levels model with quadratic
trends in \citet{KimOka2014}. We fit \eqref{equ: 26} and \eqref{equ: 28}
in logs without separate state effects, year effects or trends.%
\footnote{For comparison, removing additive state and year effects
and fitting ten factors reproduces all eight principal components
estimates in the first panel of \citet[Table~4]{BaiLiao2017} to three
decimal places. For years 3--4, this specification gives $0.0419$.}
Kentucky's recorded 1956 rate is $-0.1$ and its recorded log rate is
$-6.907755$. We use the recorded log series, then exclude Kentucky
as a sensitivity check. The 1959--1988 sample omits the years with
interpolated rates \citep{KimOka2014}. Both applications use
10,000 draws per multiplier law with the factor count held fixed.

\begin{table}[!htbp]
\centering
\caption{Unilateral divorce reforms and the log divorce rate.}\label{tab:divorce}
\small
\setlength{\tabcolsep}{2.5pt}
\renewcommand{\arraystretch}{1.1}
\begin{tabular*}{\linewidth}{@{\extracolsep{\fill}}lrrcrrc@{}}
\toprule
\multicolumn{7}{@{}l}{\textbf{Panel A. Estimates and pointwise 95\% normal confidence intervals}} \\[2pt]
 & \multicolumn{3}{c}{LS} & \multicolumn{3}{c}{Bai bias correction} \\
\cmidrule(lr){2-4}\cmidrule(l){5-7}
Years & Estimate & Cluster SE & 95\% CI & Estimate & HAC SE & 95\% CI \\
\midrule
1--2 & $0.0172$ & $0.0136$ & $[-0.0094,\,0.0438]$ & $0.0200$ & $0.0130$ & $[-0.0055,\,0.0456]$ \\
3--4 & $0.0385$ & $0.0188$ & $[\phantom{-}0.0017,\,0.0753]$ & $0.0430$ & $0.0158$ & $[\phantom{-}0.0119,\,0.0740]$ \\
5--6 & $0.0244$ & $0.0234$ & $[-0.0214,\,0.0703]$ & $0.0314$ & $0.0202$ & $[-0.0081,\,0.0710]$ \\
7--8 & $0.0326$ & $0.0293$ & $[-0.0247,\,0.0899]$ & $0.0419$ & $0.0250$ & $[-0.0070,\,0.0909]$ \\
9--10 & $0.0019$ & $0.0316$ & $[-0.0601,\,0.0639]$ & $0.0132$ & $0.0275$ & $[-0.0406,\,0.0670]$ \\
11--12 & $-0.0114$ & $0.0326$ & $[-0.0753,\,0.0525]$ & $0.0002$ & $0.0301$ & $[-0.0587,\,0.0591]$ \\
13--14 & $-0.0315$ & $0.0375$ & $[-0.1050,\,0.0421]$ & $-0.0205$ & $0.0318$ & $[-0.0829,\,0.0419]$ \\
15 or more & $-0.0097$ & $0.0403$ & $[-0.0887,\,0.0693]$ & $0.0012$ & $0.0344$ & $[-0.0663,\,0.0686]$ \\
\bottomrule
\end{tabular*}
\par\medskip
\begin{tabular*}{\linewidth}{@{\extracolsep{\fill}}lcccc@{}}
\toprule
\multicolumn{5}{@{}l}{\textbf{Panel B. Pointwise 95\% block wild bootstrap confidence intervals}} \\[2pt]
 & \multicolumn{2}{c}{Rademacher} & \multicolumn{2}{c}{Gaussian} \\
\cmidrule(lr){2-3}\cmidrule(l){4-5}
Years & Basic & Bootstrap $t$ & Basic & Bootstrap $t$ \\
\midrule
1--2 & $[-0.0062,\,0.0437]$ & $[-0.0102,\,0.0499]$ & $[-0.0068,\,0.0454]$ & $[-0.0103,\,0.0497]$ \\
3--4 & $[\phantom{-}0.0077,\,0.0720]$ & $[-0.0027,\,0.0853]$ & $[\phantom{-}0.0079,\,0.0727]$ & $[-0.0027,\,0.0840]$ \\
5--6 & $[-0.0136,\,0.0698]$ & $[-0.0267,\,0.0863]$ & $[-0.0136,\,0.0693]$ & $[-0.0266,\,0.0849]$ \\
7--8 & $[-0.0140,\,0.0893]$ & $[-0.0330,\,0.1118]$ & $[-0.0137,\,0.0900]$ & $[-0.0309,\,0.1101]$ \\
9--10 & $[-0.0483,\,0.0631]$ & $[-0.0671,\,0.0891]$ & $[-0.0492,\,0.0633]$ & $[-0.0695,\,0.0872]$ \\
11--12 & $[-0.0682,\,0.0544]$ & $[-0.0848,\,0.0781]$ & $[-0.0696,\,0.0553]$ & $[-0.0868,\,0.0761]$ \\
13--14 & $[-0.0924,\,0.0363]$ & $[-0.1176,\,0.0699]$ & $[-0.0943,\,0.0365]$ & $[-0.1213,\,0.0678]$ \\
15 or more & $[-0.0765,\,0.0629]$ & $[-0.1034,\,0.0976]$ & $[-0.0793,\,0.0638]$ & $[-0.1077,\,0.0965]$ \\
\bottomrule
\end{tabular*}
\par\medskip
\begin{tabular*}{\linewidth}{@{\extracolsep{\fill}}lrrrrrrrr@{}}
\toprule
\multicolumn{9}{@{}l}{\textbf{Panel C. Tests for years 3--4 and for all eight durations jointly}} \\[2pt]
 &  &  &  & \multicolumn{2}{c}{$t$ test $p$-value} &  & \multicolumn{2}{c}{Wald $p$-value} \\
\cmidrule(lr){5-6}\cmidrule(l){8-9}
Sample & $r$ & $\hat\ell$ & $\hat\beta_2$ & Rad. & Gauss. & $\mathcal W_{nT}$ & Rad. & Gauss. \\
\midrule
Full sample & 7 & 4 & $0.0385$ & $0.0664$ & $0.0688$ & $34.622$ & $0.0208$ & $0.0130$ \\
Excluding Kentucky & 7 & 4 & $0.0346$ & $0.1038$ & $0.1070$ & $28.802$ & $0.0508$ & $0.0439$ \\
1959--1988 & 7 & 3 & $0.0394$ & $0.1022$ & $0.1038$ & $34.860$ & $0.0203$ & $0.0150$ \\
Full sample & 6 & 6 & $0.0310$ & $0.0898$ & $0.1060$ & $18.543$ & $0.1727$ & $0.1605$ \\
Full sample & 8 & 3 & $0.0326$ & $0.1264$ & $0.1456$ & $42.231$ & $0.0077$ & $0.0051$ \\
\bottomrule
\end{tabular*}
\par\medskip
\begin{minipage}{\linewidth}\footnotesize\setlength{\baselineskip}{11pt}
\textit{Notes.} The reform year counts as year 1. Panels A and B use the full 1956--1988 panel
and seven factors. LS standard errors cluster by state. The analytical correction uses the
Bartlett kernel. Panel C reports equal-tailed bootstrap $t$ tests of $\beta_2=0$ and bootstrap
Wald tests of $\beta_1=\cdots=\beta_8=0$. Each specification uses 10,000 draws per multiplier
distribution and a block length $\hat\ell$ selected from its own residuals.
\end{minipage}
\end{table}

All baseline pointwise bootstrap $t$ intervals in
Table~\ref{tab:divorce} include zero. For $r=6,7,8$, the selected
lengths are $\hat\ell=6,4,3$, respectively (Panel~C). At 5\%, the joint
test rejects with seven and eight factors. The effect for years 3--4
alone is insignificant at 5\% in all three specifications.

\subsection{Effects of water and sewerage interventions}\label{sec:water}

We revisit the evidence of \citet{alsan-2019} on complementarity
between water and sewerage in the decline of urban child mortality
\citep{CondranCheney1982,PrestonHaines1991,CainRotella2001,FerrieTroesken2008,
CondranMurphy2008,BeachEtAl2016}.

For 59 municipalities in 1880--1920 ($T=41$), $Y_{st}$ is log
mortality per 1,000 children aged zero to four. Of 2,419 observations,
1,707 have neither safe water ($W$) nor sewerage ($S$), 91 have water
alone, 294 sewerage alone and 327 both. Only five municipalities
supply the water-only observations.%
\footnote{Weston reports zero deaths in 1904 and 1917. We use the
recorded log rates, averages of adjacent log rates in those years,
and also exclude Weston in a sensitivity check.}
For municipality $s$ in year $t$, the full model is
\begin{equation}\label{equ:29}
Y_{st}=\beta_0+\beta_1W_{st}+\beta_2S_{st}
       +\beta_3 W_{st}S_{st}+X_{st}'\gamma+u_{st},
\end{equation}
where $X_{st}$ includes log population density, the percentages of
foreign-born and male residents, and the percentage of females
employed in manufacturing. An additive specification with
municipality and year effects and municipality-specific trends has
\begin{equation}\label{equ:30}
u_{st}=\alpha_s+\delta_t+\theta_s t+\varepsilon_{st}.
\end{equation}
Our baseline IFE specification retains the linear trends and allows
three common factors to have municipality-specific loadings,
\begin{equation}\label{equ:30-ife}
u_{st}=\lambda_s'F_t+\theta_s t+\varepsilon_{st}.
\end{equation}
We set $t=1$ in 1880 and include a common intercept without separate
municipality or year effects. Our theory gives no separate limit for
the extensions with trends or additive effects.

\paragraph{Estimation and inference.}
In Table~\ref{tab:water}, unweighted LS models (1) and (2) include
one intervention each, model (3) imposes $\beta_3=0$, model (4)
imposes $\beta_1=\beta_2=0$ and model (5) estimates \eqref{equ:29}
unrestricted. Persistent service provision makes serial dependence
a concern \citep{Bertrand2004}. Bartlett bandwidths of $3.16$--$3.25$
yield ten four-year blocks and a final block for 1920. We re-estimate
the trends in each draw and cluster scores by municipality.

\begin{table}[p]
\centering
\caption{Water, sewerage and log mortality among children under five.}\label{tab:water}
\small
\setlength{\tabcolsep}{2.1pt}
\renewcommand{\arraystretch}{1.1}
\begin{tabular*}{\linewidth}{@{\extracolsep{\fill}}lrrcrrc@{}}
\toprule
\multicolumn{7}{@{}l}{\textbf{Panel A. Estimates and pointwise 95\% normal confidence intervals}} \\[2pt]
 & \multicolumn{3}{c}{LS} & \multicolumn{3}{c}{Bai bias correction} \\
\cmidrule(lr){2-4}\cmidrule(l){5-7}
Model & Estimate & Cluster SE & 95\% CI & Estimate & HAC SE & 95\% CI \\
\midrule
(1)\ Water & $-0.0240$ & $0.0789$ & $[-0.1787,\,0.1308]$ & $-0.0280$ & $0.0559$ & $[-0.1376,\,0.0815]$ \\
(2)\ Sewerage & $0.0004$ & $0.0458$ & $[-0.0893,\,0.0901]$ & $0.0005$ & $0.0385$ & $[-0.0748,\,0.0759]$ \\
(3)\ Water & $-0.0243$ & $0.0780$ & $[-0.1772,\,0.1286]$ & $-0.0284$ & $0.0564$ & $[-0.1389,\,0.0820]$ \\
(3)\ Sewerage & $0.0025$ & $0.0445$ & $[-0.0846,\,0.0897]$ & $0.0031$ & $0.0389$ & $[-0.0731,\,0.0793]$ \\
(4)\ $W S$ & $-0.1184$ & $0.0927$ & $[-0.3001,\,0.0633]$ & $-0.1229$ & $0.0582$ & $[-0.2370,\,-0.0089]$ \\
(5)\ Water & $0.1328$ & $0.0629$ & $[\phantom{-}0.0096,\,0.2560]$ & $0.1305$ & $0.0791$ & $[-0.0246,\,0.2856]$ \\
(5)\ Sewerage & $0.0283$ & $0.0447$ & $[-0.0594,\,0.1160]$ & $0.0291$ & $0.0412$ & $[-0.0517,\,0.1100]$ \\
(5)\ $W S$ & $-0.2420$ & $0.0956$ & $[-0.4294,\,-0.0547]$ & $-0.2448$ & $0.0921$ & $[-0.4254,\,-0.0642]$ \\
\bottomrule
\end{tabular*}
\par\medskip
\begin{tabular*}{\linewidth}{@{\extracolsep{\fill}}lcccc@{}}
\toprule
\multicolumn{5}{@{}l}{\textbf{Panel B. Pointwise 95\% block wild bootstrap confidence intervals}} \\[2pt]
 & \multicolumn{2}{c}{Rademacher} & \multicolumn{2}{c}{Gaussian} \\
\cmidrule(lr){2-3}\cmidrule(l){4-5}
Model & Basic & Bootstrap $t$ & Basic & Bootstrap $t$ \\
\midrule
(1)\ Water & $[-0.1418,\,0.0853]$ & $[-0.2030,\,0.1570]$ & $[-0.1394,\,0.0860]$ & $[-0.2044,\,0.1560]$ \\
(2)\ Sewerage & $[-0.0817,\,0.0863]$ & $[-0.0998,\,0.1073]$ & $[-0.0766,\,0.0896]$ & $[-0.0937,\,0.1107]$ \\
(3)\ Water & $[-0.1429,\,0.0856]$ & $[-0.2053,\,0.1518]$ & $[-0.1416,\,0.0867]$ & $[-0.1986,\,0.1484]$ \\
(3)\ Sewerage & $[-0.0782,\,0.0887]$ & $[-0.0926,\,0.1040]$ & $[-0.0766,\,0.0927]$ & $[-0.0895,\,0.1080]$ \\
(4)\ $W S$ & $[-0.2408,\,-0.0027]$ & $[-0.3409,\,0.0993]$ & $[-0.2386,\,-0.0005]$ & $[-0.3307,\,0.1014]$ \\
(5)\ Water & $[-0.0311,\,0.2976]$ & $[-0.0478,\,0.3229]$ & $[-0.0326,\,0.2958]$ & $[-0.0427,\,0.3065]$ \\
(5)\ Sewerage & $[-0.0560,\,0.1215]$ & $[-0.0660,\,0.1349]$ & $[-0.0551,\,0.1217]$ & $[-0.0636,\,0.1343]$ \\
(5)\ $W S$ & $[-0.4362,\,-0.0591]$ & $[-0.5008,\,0.0041]$ & $[-0.4327,\,-0.0496]$ & $[-0.4829,\,-0.0030]$ \\
\bottomrule
\end{tabular*}
\par\medskip
\begin{tabular*}{\linewidth}{@{\extracolsep{\fill}}lrcrcr@{}}
\toprule
\multicolumn{6}{@{}l}{\textbf{Panel C. Contrasts in model (5) and pointwise bootstrap $t$ inference}} \\[2pt]
 &  & \multicolumn{2}{c}{Rademacher} & \multicolumn{2}{c}{Gaussian} \\
\cmidrule(lr){3-4}\cmidrule(l){5-6}
Comparison & Estimate & 95\% CI & $p$-value & 95\% CI & $p$-value \\
\midrule
Add water to sewerage & $-0.1092$ & $[-0.3362,\,0.1057]$ & $0.3016$ & $[-0.3349,\,0.1081]$ & $0.3200$ \\
Add sewerage to water & $-0.2138$ & $[-0.4633,\,0.0387]$ & $0.0908$ & $[-0.4489,\,0.0376]$ & $0.0902$ \\
Both versus neither & $-0.0809$ & $[-0.3188,\,0.1590]$ & $0.5038$ & $[-0.3143,\,0.1680]$ & $0.5388$ \\
\bottomrule
\end{tabular*}
\par\medskip
\begin{minipage}{\linewidth}\footnotesize\setlength{\baselineskip}{11pt}
\textit{Notes.} Each model includes four demographic controls, three interactive factors and municipality-specific trends.
$W S$ is the product of the water and sewerage indicators. Model (4) restricts both main effects
to zero. LS standard errors cluster by municipality. The analytical correction uses the Bartlett
kernel. Each model uses four-year blocks and 10,000 draws per multiplier distribution.
Panel C tests each contrast against zero using the full covariance matrix of the estimates.
\end{minipage}
\end{table}

\paragraph{Complementarity and the combined change.}
All bootstrap intervals in models (1)--(3) include zero. In model
(4), only the basic bootstrap intervals exclude zero for the product
coefficient ($-0.1184$). In model (5) the water effect changes from
$0.1328$ without sewerage to $-0.1092$ with it. The interaction
($-0.2420$) has studentized $p$-values $0.0518$ and $0.0462$, so
the decision is sensitive to multiplier choice and Monte Carlo
variation. The change from neither service to both is
$\hat\beta_1+\hat\beta_2+\hat\beta_3=-0.0809$ ($-7.8\%$).
Both studentized intervals include zero. The joint test of
$\beta_1=\beta_2=\beta_3=0$ gives $\mathcal W_{nT}=8.203$ with $p$-values
$0.1768$ and $0.1650$.

\clearpage
\section{Sensitivity of the empirical results}\label{sup:empirical}
\subsection{Divorce law reforms}
\begin{figure}[H]
\centering
\caption{Estimates by time since reform and number of factors.}\label{fig:divorce-rank}
\setlength{\unitlength}{1pt}
\footnotesize
\definecolor{divsix}{RGB}{25,125,121}
\definecolor{divseven}{RGB}{23,52,96}
\definecolor{diveight}{RGB}{177,81,23}
\newcommand{\divsixmark}{\rlap{\color{white}\circle*{4.5}}\color{divsix}\linethickness{0.85pt}\circle{4.5}}
\newcommand{\divsevenmark}{\color{divseven}\circle*{5.5}}
\newcommand{\diveightmark}{\color{diveight}\makebox(0,0){\rule{4.3pt}{4.3pt}}}
\newcommand{\divci}[6]{%
  \put(#1,#2){\color{#5}\linethickness{#6pt}\line(0,1){\dimexpr#3pt-#2pt\relax}}%
  \put(#1,#2){\color{#5}\makebox(0,0){\rule{5.0pt}{#6pt}}}%
  \put(#1,#3){\color{#5}\makebox(0,0){\rule{5.0pt}{#6pt}}}%
  \put(#1,#4){\csname #5mark\endcsname}}
\resizebox{\linewidth}{!}{%
\small
\begin{picture}(426,246)
\put(0,235){\makebox(0,0)[l]{Log points}}
\put(233,235){\divsixmark}
\put(241,235){\makebox(0,0)[l]{$r=6$}}
\put(302,235){\divsevenmark}
\put(310,235){\makebox(0,0)[l]{$r=7$}}
\put(371,235){\diveightmark}
\put(379,235){\makebox(0,0)[l]{$r=8$}}
\put(26,32.0){\makebox(0,0)[r]{$-0.15$}}
\put(33,32.0){\color{black!17}\rule{391pt}{0.35pt}}
\put(26,63.0){\makebox(0,0)[r]{$-0.10$}}
\put(33,63.0){\color{black!17}\rule{391pt}{0.35pt}}
\put(26,94.0){\makebox(0,0)[r]{$-0.05$}}
\put(33,94.0){\color{black!17}\rule{391pt}{0.35pt}}
\put(26,125.0){\makebox(0,0)[r]{$0.00$}}
\put(33,125.0){\color{black!60}\rule{391pt}{0.65pt}}
\put(26,156.0){\makebox(0,0)[r]{$0.05$}}
\put(33,156.0){\color{black!17}\rule{391pt}{0.35pt}}
\put(26,187.0){\makebox(0,0)[r]{$0.10$}}
\put(33,187.0){\color{black!17}\rule{391pt}{0.35pt}}
\put(26,218.0){\makebox(0,0)[r]{$0.15$}}
\put(33,218.0){\color{black!17}\rule{391pt}{0.35pt}}
\put(57,19){\makebox(0,0){1--2}}
\put(106,19){\makebox(0,0){3--4}}
\put(155,19){\makebox(0,0){5--6}}
\put(204,19){\makebox(0,0){7--8}}
\put(253,19){\makebox(0,0){9--10}}
\put(302,19){\makebox(0,0){11--12}}
\put(351,19){\makebox(0,0){13--14}}
\put(400,19){\makebox(0,0){15+}}
\put(228,3){\makebox(0,0){Years since reform}}
\divci{48}{114.1678}{153.7414}{132.6869}{divsix}{0.8}
\divci{97}{121.4445}{173.7801}{144.2179}{divsix}{0.8}
\divci{146}{109.2682}{176.3920}{137.3209}{divsix}{0.8}
\divci{195}{110.2679}{187.6953}{142.0721}{divsix}{0.8}
\divci{244}{97.3834}{181.1848}{131.2165}{divsix}{0.8}
\divci{293}{93.4805}{180.8943}{128.4609}{divsix}{0.8}
\divci{342}{81.4575}{181.4025}{121.5362}{divsix}{0.8}
\divci{391}{85.4202}{203.2615}{132.9239}{divsix}{0.8}
\divci{57}{118.6602}{155.9327}{135.6813}{divseven}{1.1}
\divci{106}{123.3445}{177.9165}{148.8679}{divseven}{1.1}
\divci{155}{108.4755}{178.5321}{140.1510}{divseven}{1.1}
\divci{204}{104.5481}{194.3077}{145.2203}{divseven}{1.1}
\divci{253}{83.3845}{180.2724}{126.1842}{divseven}{1.1}
\divci{302}{72.4451}{173.4239}{117.9274}{divseven}{1.1}
\divci{351}{52.0648}{168.3538}{105.5006}{divseven}{1.1}
\divci{400}{60.8705}{185.4818}{118.9764}{divseven}{1.1}
\divci{66}{114.2116}{153.0842}{132.0561}{diveight}{0.8}
\divci{115}{118.8832}{175.5616}{145.2007}{diveight}{0.8}
\divci{164}{100.9835}{173.9248}{135.3956}{diveight}{0.8}
\divci{213}{89.4171}{184.7209}{133.6406}{diveight}{0.8}
\divci{262}{66.6522}{173.3921}{116.0631}{diveight}{0.8}
\divci{311}{58.7951}{168.2549}{110.0501}{diveight}{0.8}
\divci{360}{44.4012}{167.3587}{101.5395}{diveight}{0.8}
\divci{409}{57.5324}{185.7945}{116.8390}{diveight}{0.8}
\end{picture}%
}
\par\medskip
\begin{minipage}{\linewidth}\footnotesize
\textit{Notes.} Markers show LS estimates for the full sample. Vertical bars give pointwise
95\% bootstrap $t$ intervals with Rademacher multipliers. The reform year is year~1.
\end{minipage}
\end{figure}
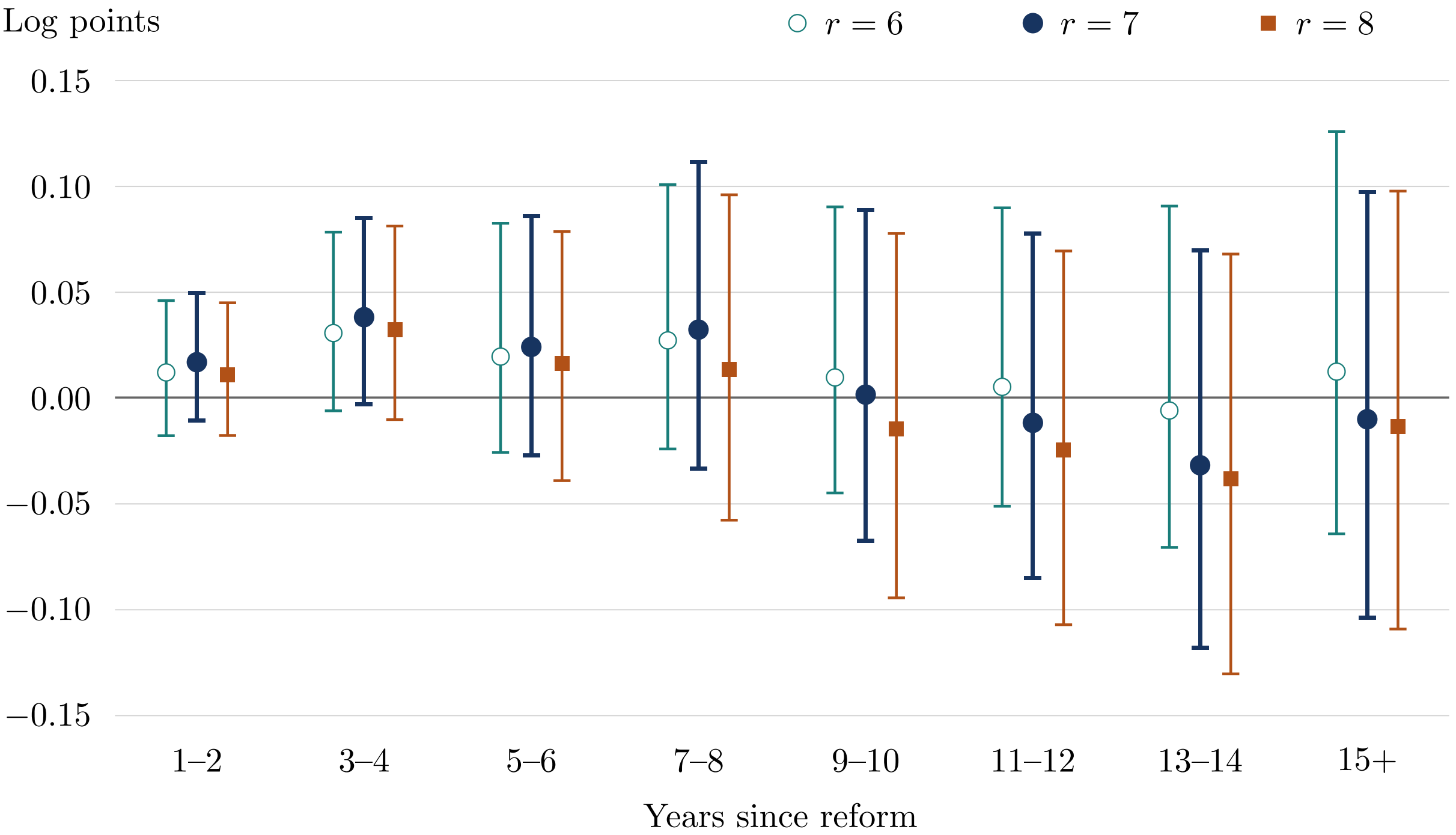

In Figure~\ref{fig:divorce-rank}, the first four estimates are positive
and peak in years 3--4 for all three factor counts. For years 9--10
the estimate moves from $0.0100$ with six factors to $-0.0144$
with eight. The wide intervals leave the long-run effect uncertain.

\subsection{Water and sewerage interventions}
\begin{figure}[H]
\centering
\caption{Water and sewerage estimates across specifications.}\label{fig:water-spec}
\setlength{\unitlength}{1pt}
\footnotesize
\definecolor{waterint}{RGB}{23,52,96}
\definecolor{waterboth}{RGB}{25,125,121}
\resizebox{\linewidth}{!}{%
\small
\begin{picture}(426,200)
\put(0.000,156.000){\makebox(0,0)[l]{Baseline ($r=3$)}}
\put(0.000,132.000){\makebox(0,0)[l]{Two factors}}
\put(0.000,108.000){\makebox(0,0)[l]{Four factors}}
\put(0.000,84.000){\makebox(0,0)[l]{Excluding Weston}}
\put(0.000,60.000){\makebox(0,0)[l]{Two-way effects}}
\put(0.000,36.000){\makebox(0,0)[l]{Two-way effects + trends}}
\put(188.000,186.000){\makebox(0,0){\textbf{Interaction $\beta_3$}}}
\put(130.400,16.000){\makebox(0,0){$-0.50$}}
\put(130.400,25.000){\color{black!16}\linethickness{0.5pt}\line(0,1){144}}
\put(166.400,16.000){\makebox(0,0){$-0.25$}}
\put(166.400,25.000){\color{black!16}\linethickness{0.5pt}\line(0,1){144}}
\put(202.400,16.000){\makebox(0,0){$0$}}
\put(202.400,25.000){\color{black!60}\linethickness{0.5pt}\line(0,1){144}}
\put(238.400,16.000){\makebox(0,0){$0.25$}}
\put(238.400,25.000){\color{black!16}\linethickness{0.5pt}\line(0,1){144}}
\put(130.281,156.000){\color{waterint}\linethickness{1.0pt}\line(1,0){72.704}}
\put(130.281,153.250){\color{waterint}\linethickness{0.8pt}\line(0,1){5.5}}
\put(202.985,153.250){\color{waterint}\linethickness{0.8pt}\line(0,1){5.5}}
\put(167.545,156.000){\color{waterint}\circle*{5.0}}
\put(132.314,132.000){\color{waterint}\linethickness{1.0pt}\line(1,0){69.956}}
\put(132.314,129.250){\color{waterint}\linethickness{0.8pt}\line(0,1){5.5}}
\put(202.270,129.250){\color{waterint}\linethickness{0.8pt}\line(0,1){5.5}}
\put(167.129,132.000){\color{waterint}\circle*{5.0}}
\put(144.015,108.000){\color{waterint}\linethickness{1.0pt}\line(1,0){72.936}}
\put(144.015,105.250){\color{waterint}\linethickness{0.8pt}\line(0,1){5.5}}
\put(216.951,105.250){\color{waterint}\linethickness{0.8pt}\line(0,1){5.5}}
\put(180.777,108.000){\color{waterint}\circle*{5.0}}
\put(150.986,84.000){\color{waterint}\linethickness{1.0pt}\line(1,0){61.259}}
\put(150.986,81.250){\color{waterint}\linethickness{0.8pt}\line(0,1){5.5}}
\put(212.244,81.250){\color{waterint}\linethickness{0.8pt}\line(0,1){5.5}}
\put(180.450,84.000){\color{waterint}\circle*{5.0}}
\put(133.792,60.000){\color{waterint}\linethickness{1.0pt}\line(1,0){60.398}}
\put(133.792,57.250){\color{waterint}\linethickness{0.8pt}\line(0,1){5.5}}
\put(194.190,57.250){\color{waterint}\linethickness{0.8pt}\line(0,1){5.5}}
\put(164.788,60.000){\color{waterint}\circle*{5.0}}
\put(145.956,36.000){\color{waterint}\linethickness{1.0pt}\line(1,0){79.473}}
\put(145.956,33.250){\color{waterint}\linethickness{0.8pt}\line(0,1){5.5}}
\put(225.429,33.250){\color{waterint}\linethickness{0.8pt}\line(0,1){5.5}}
\put(184.938,36.000){\color{waterint}\circle*{5.0}}
\put(350.000,186.000){\makebox(0,0){\textbf{Both versus neither}}}
\put(292.400,16.000){\makebox(0,0){$-0.50$}}
\put(292.400,25.000){\color{black!16}\linethickness{0.5pt}\line(0,1){144}}
\put(328.400,16.000){\makebox(0,0){$-0.25$}}
\put(328.400,25.000){\color{black!16}\linethickness{0.5pt}\line(0,1){144}}
\put(364.400,16.000){\makebox(0,0){$0$}}
\put(364.400,25.000){\color{black!60}\linethickness{0.5pt}\line(0,1){144}}
\put(400.400,16.000){\makebox(0,0){$0.25$}}
\put(400.400,25.000){\color{black!16}\linethickness{0.5pt}\line(0,1){144}}
\put(318.498,156.000){\color{waterboth}\linethickness{1.0pt}\line(1,0){68.793}}
\put(318.498,153.250){\color{waterboth}\linethickness{0.8pt}\line(0,1){5.5}}
\put(387.291,153.250){\color{waterboth}\linethickness{0.8pt}\line(0,1){5.5}}
\put(352.744,156.000){\color{waterboth}\circle*{5.0}}
\put(319.196,132.000){\color{waterboth}\linethickness{1.0pt}\line(1,0){64.984}}
\put(319.196,129.250){\color{waterboth}\linethickness{0.8pt}\line(0,1){5.5}}
\put(384.180,129.250){\color{waterboth}\linethickness{0.8pt}\line(0,1){5.5}}
\put(352.135,132.000){\color{waterboth}\circle*{5.0}}
\put(348.870,108.000){\color{waterboth}\linethickness{1.0pt}\line(1,0){44.934}}
\put(348.870,105.250){\color{waterboth}\linethickness{0.8pt}\line(0,1){5.5}}
\put(393.804,105.250){\color{waterboth}\linethickness{0.8pt}\line(0,1){5.5}}
\put(370.930,108.000){\color{waterboth}\circle*{5.0}}
\put(341.645,84.000){\color{waterboth}\linethickness{1.0pt}\line(1,0){45.488}}
\put(341.645,81.250){\color{waterboth}\linethickness{0.8pt}\line(0,1){5.5}}
\put(387.133,81.250){\color{waterboth}\linethickness{0.8pt}\line(0,1){5.5}}
\put(364.419,84.000){\color{waterboth}\circle*{5.0}}
\put(321.229,60.000){\color{waterboth}\linethickness{1.0pt}\line(1,0){47.599}}
\put(321.229,57.250){\color{waterboth}\linethickness{0.8pt}\line(0,1){5.5}}
\put(368.827,57.250){\color{waterboth}\linethickness{0.8pt}\line(0,1){5.5}}
\put(344.739,60.000){\color{waterboth}\circle*{5.0}}
\put(351.224,36.000){\color{waterboth}\linethickness{1.0pt}\line(1,0){45.260}}
\put(351.224,33.250){\color{waterboth}\linethickness{0.8pt}\line(0,1){5.5}}
\put(396.484,33.250){\color{waterboth}\linethickness{0.8pt}\line(0,1){5.5}}
\put(372.569,36.000){\color{waterboth}\circle*{5.0}}
\end{picture}%
}
\par\smallskip
\begin{minipage}{\linewidth}\footnotesize
\textit{Notes.} Dots show LS estimates in log points. Bars show pointwise 95\% bootstrap $t$
intervals with Rademacher multipliers. The first four rows include municipality-specific
trends. The last two include municipality and year effects, first without and then with
municipality-specific trends. All rows use model (5) and three factors unless indicated.
\end{minipage}
\end{figure}
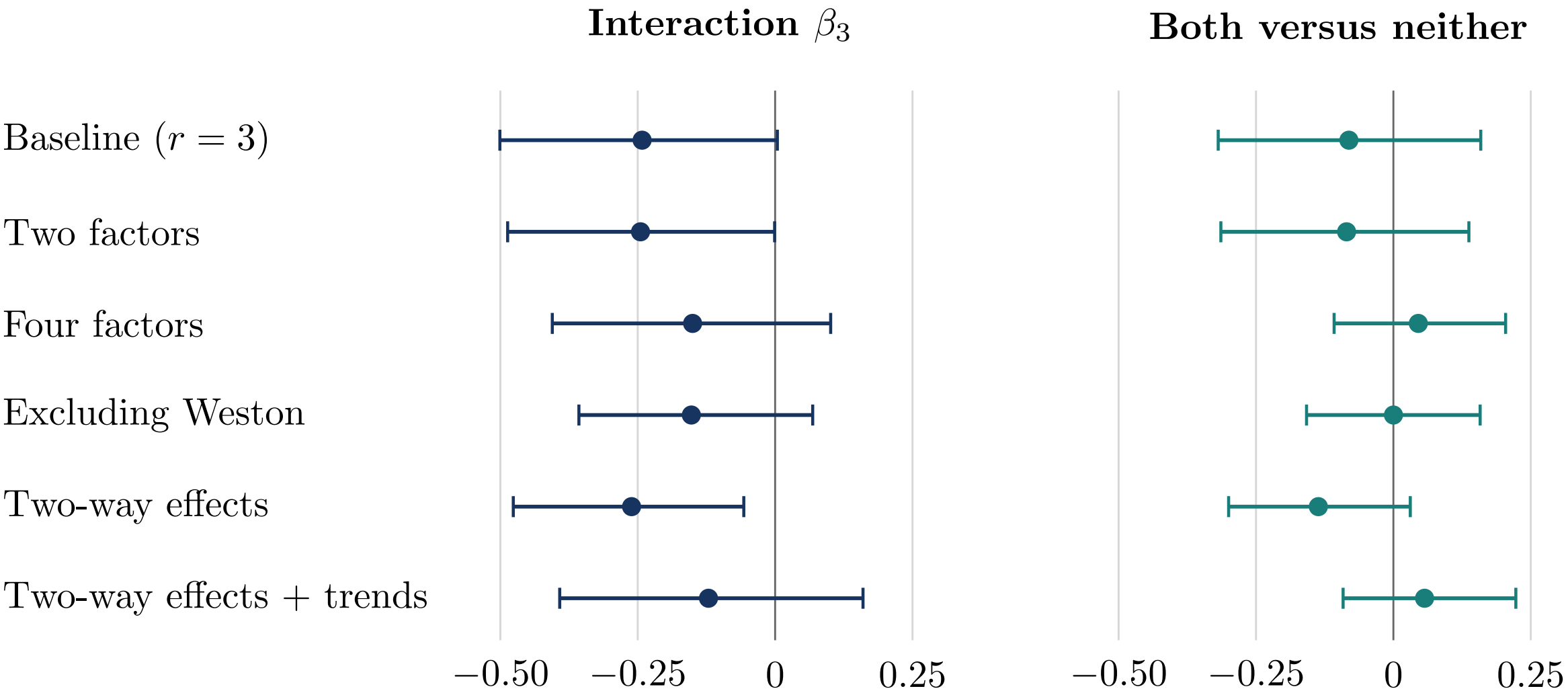

In Figure~\ref{fig:water-spec}, the interaction $\hat\beta_3$ in
model (5) ranges from $-0.2449$ to $-0.1502$ with trends and two
to four factors. Excluding Weston gives $-0.1524$ with three factors
($p=0.1528,0.1626$). Replacing trends with municipality and year
effects gives $-0.2612$ ($p=0.0174,0.0136$). Adding trends back
gives $-0.1213$ and raises both $p$-values above $0.30$.

The combined change $\hat\beta_1+\hat\beta_2+\hat\beta_3$ rises
from $-0.1365$ to $0.0567$ when trends are added to the two-way
effects. Excluding Weston changes the baseline estimate from
$-0.0809$ to $0.0001$. Both studentized intervals for the combined
change include zero in all six specifications.

\section{Least squares and the residual bootstrap}\label{sup:general}
\setlength{\jot}{2pt} 

\pdfbookmark[2]{Proof of Theorem~\ref{Thm1}}{proof-thm-ls}
\begin{proof}[Proof of Theorem~\ref{Thm1}]
Assumptions \ref{assu:1}--\ref{assu:5} specialize Assumptions A--E
of \citet{Bai2009} to cross-sectionally independent idiosyncratic
error vectors. In particular, cross-sectional independence sets
$\sigma_{ik,tt}=E(\varepsilon_{it}\varepsilon_{kt})=0$ for
$i\ne k$. Thus the bias coefficient $B$ in Bai's equation (18)
reduces to $\Psi_{nT}$, and his coefficient $C$ in equation (19)
is $C_{nT}$. Since $n/T\to c\in(0,\infty)$, both
$T/n^2\to0$ and $n/T^2\to0$. Proposition A.3 of that paper,
pp.~1274--1275, therefore gives
\[
 \sqrt{nT}(\hat\beta-\beta)
 =D_{nT}^{-1}\frac1{\sqrt{nT}}\sum_iZ_i'\varepsilon_i
  +\sqrt{n/T}\,C_{nT}+\sqrt{T/n}\,\Psi_{nT}+o_P(1).
\]
The score central limit theorem and the probability limits stated
in the theorem yield the claimed distribution by Slutsky's theorem.
\end{proof}

\subsection{Preliminary bounds and bootstrap consistency}
\begin{lemma} \label{lemma1}
    Let Assumptions \ref{assu:1}--\ref{assu:5} hold. Suppose the residual-based bootstrap errors $\{\varepsilon_{it}^\ast\}$ satisfy Assumptions \ref{bootstrap assu:1} and \ref{bootstrap assu:2}. Then,
\begin{eqnarray}
&&\sup_{\{F:\ F'F/T = I\}}\left\|\frac{1}{n T} \sum_{i=1}^n X_i^{\prime} M_F \varepsilon^*_i\right\|=o_{P^\ast}(1), \label{eqn: Cond1_for_Proposition1}\\
&& \sup_{\{F:\ F'F/T = I\}}\left\|\frac{1}{n T} \sum_{i=1}^n \hat{\lambda}_i^{\prime} \hat{F}^{\prime} M_F \varepsilon^*_i\right\|=o_{P^\ast}(1),  \label{eqn: Cond2_for_Proposition1}\\
&& \sup_{\{F:\ F'F/T = I\}}\left\|\frac{1}{n T} \sum_{i=1}^n \varepsilon_i^{*\prime} P_F \varepsilon^*_i\right\|=o_{P^\ast}(1),\label{eqn: Cond3_for_Proposition1}
\end{eqnarray}
in probability.
\end{lemma}
\begin{proof}
Following the proof of Lemma A.1 in
\citet[pp.~2--3 of the supplement]{Bai2009}, we bound the suprema
directly, allowing $F$ to depend on the bootstrap sample.
All conditional orders below hold in probability.
Put $\mathcal E^\ast=(\varepsilon_1^\ast,\ldots,\varepsilon_n^\ast)$
and $A^\ast=\mathcal E^\ast\mathcal E^{\ast\prime}/n
=\Omega^\ast+R^\ast/\sqrt n$. By Assumption~\ref{bootstrap assu:1}(ii)--(iii),
\[
 E^\ast\|A^\ast\|_F^2
 =\|\Omega^\ast\|_F^2+n^{-1}E^\ast\|R^\ast\|_F^2
 =O_P(T+T^2/n),
\]
where $\|\cdot\|_F$ denotes the Frobenius norm. Conditional Markov's
inequality and $\|A^\ast\|_{\rm op}\le\|A^\ast\|_F$ give
\[
 \sup_F\frac1n\sum_i\|F'\varepsilon_i^\ast/T\|^2
 =\sup_F\frac{\operatorname{tr}(P_FA^\ast)}T
 \le\frac{r\|A^\ast\|_{\rm op}}T
 =O_{P^\ast}(T^{-1/2}+n^{-1/2}),
\]
proving \eqref{eqn: Cond3_for_Proposition1}. For
\eqref{eqn: Cond1_for_Proposition1}, use $M_F=I_T-P_F$.
Conditional independence and zero means imply
\[
 E^\ast\left\|\frac1{nT}\sum_i X_i'\varepsilon_i^\ast\right\|^2
 =\frac1{n^2T^2}\sum_i\operatorname{tr}(X_i'\Omega_i^\ast X_i)
 =O_P(n^{-1}).
\]
By Cauchy--Schwarz and the trace bound,
\[
 \sup_F\left\|\frac1{nT}\sum_iX_i'P_F\varepsilon_i^\ast\right\|
 \le\left(\frac1{nT}\sum_i\|X_i\|_F^2
     \sup_F\frac{\operatorname{tr}(P_FA^\ast)}T\right)^{1/2}
 =O_{P^\ast}(T^{-1/4}+n^{-1/4}).
\]
Finally, Assumption~\ref{bootstrap assu:2}(i) yields
\eqref{eqn: Cond2_for_Proposition1} since
\[
 \sup_F\left|\frac1{nT}\sum_i
             \hat\lambda_i'\hat F'M_F\varepsilon_i^\ast\right|
 \le\frac{\|\hat F\|_F\,
                   \|\mathcal E^\ast\hat\Lambda\|_F}{nT}
 =O_{P^\ast}(n^{-1/2}).
\]
\end{proof}

\begin{lemma} \label{lemma2}
Let Assumptions \ref{assu:1}--\ref{assu:5} hold, and suppose the
bootstrap errors satisfy Assumptions \ref{bootstrap assu:1} and
\ref{bootstrap assu:2}. Define
\[
 H^\ast=(\hat\Lambda'\hat\Lambda/n)
          (\hat F'\hat F^\ast/T)\Gamma_{nT}^{\ast-1}.
\]
Then the rotation bound, with coefficient estimation retained, is
\[
 \text{(a)}\qquad H^\ast H^{\ast\prime}-I_r
 =O_{P^\ast}(\|\hat\beta^\ast-\hat\beta\|)
  +O_{P^\ast}\{\min(n,T)^{-1}\}
\]
in probability. On the event that $H^\ast$ is invertible, define its
orthogonal polar factor
$O^\ast=(H^\ast H^{\ast\prime})^{-1/2}H^\ast$. Then
\[
 \text{(b)}\qquad O^\ast O^{\ast\prime}=I_r,\qquad
 H^\ast-O^\ast
 =O_{P^\ast}(\|\hat\beta^\ast-\hat\beta\|)
  +O_{P^\ast}\{\min(n,T)^{-1}\}.
\]
\end{lemma}
As in \citet[Lemma A.7(i), p.~1273]{Bai2009} and its supplementary
proof (pp.~10--11), part (a) retains the coefficient error until
its rate is established. The polar alignment in (b) avoids the
distinct-eigenvalue restriction used for sign alignment in
\citet[Assumption 1(c), p.~157, and Lemma B.1, pp.~169--170]{GoncalvesPerron2014}.
We prove the lemma after Proposition~\ref{Prop A.2.}.

\begin{proposition} \label{proposition: Consistency}
Let Assumptions \ref{assu:1}--\ref{assu:5} hold. Suppose that the residual-based bootstrap errors $\{\varepsilon_{it}^\ast\}$ satisfy Assumptions \ref{bootstrap assu:1} and \ref{bootstrap assu:2}. Then, as $n,T \to \infty$,
\[
\hat{\beta}^\ast-\hat{\beta}=o_{P^\ast}(1),
\]
in probability.
\end{proposition}

\begin{proof}
After profiling out the loadings, centre the objective at
$(\hat\beta,\hat F)$ so that $Q_{nT}^\ast(\hat\beta,\hat F)=0$.
Writing $b=\beta-\hat\beta$ and $v_i=\hat F\hat\lambda_i-X_i b$, we have
\begin{align*}
 Q_{nT}^\ast(\beta,F)
 &=\frac1{nT}\sum_i\{\|M_F(v_i+\varepsilon_i^\ast)\|^2
                         -\|M_{\hat F}\varepsilon_i^\ast\|^2\},\\
 \tilde Q_{nT}^\ast(\beta,F)
 &=\frac1{nT}\sum_i\|M_Fv_i\|^2.
\end{align*}
The difference is $(nT)^{-1}\sum_i\{2v_i'M_F\varepsilon_i^\ast+
\varepsilon_i^{\ast\prime}(P_{\hat F}-P_F)\varepsilon_i^\ast\}$.
Lemma~\ref{lemma1} therefore gives, uniformly in $F$,
\[
 |Q_{nT}^\ast(\beta,F)-\tilde Q_{nT}^\ast(\beta,F)|
 \le u_{nT}^\ast\|b\|+v_{nT}^\ast,\qquad
 u_{nT}^\ast,v_{nT}^\ast=o_{P^\ast}(1).
\]
This holds for all $b$, including unbounded sequences.

Completing the square as in \citet{Bai2009} gives
$\tilde Q_{nT}^\ast(\beta,F)\ge b'\hat D_{nT}(F)b$.
Indeed, $v_i=\hat F\hat\lambda_i-\hat V_i b-(X_i-\hat V_i)b$,
where the first two terms together equal a common matrix times $\hat\lambda_i$ and
$\sum_i(X_i-\hat V_i)b\hat\lambda_i'=0$.
Here $\hat D_{nT}(F)$ replaces $\Lambda$ by $\hat\Lambda$ in $D_{nT}(F)$.
By loading consistency, $\|P_{\hat\Lambda}-P_\Lambda\|_{\rm op}=o_P(1)$, so
\[
 \sup_F\|\hat D_{nT}(F)-D_{nT}(F)\|_{\rm op}
 \le C\frac1{nT}\sum_i\|X_i\|_F^2
                     \|P_{\hat\Lambda}-P_\Lambda\|_{\rm op}
 =o_P(1).
\]
By Assumption~\ref{assu:1} and Weyl's inequality,
$\inf_{F'F/T=I_r}\lambda_{\min}\{\hat D_{nT}(F)\}\ge d/2$
with probability tending to one.
Since $Q_{nT}^\ast(\hat\beta^\ast,\hat F^\ast)\le0$, at the minimizer
$\delta^\ast=\hat\beta^\ast-\hat\beta$ satisfies
\[
 \frac d2\|\delta^\ast\|^2
 \le\tilde Q_{nT}^\ast(\hat\beta^\ast,\hat F^\ast)
 \le u_{nT}^\ast\|\delta^\ast\|+v_{nT}^\ast.
\]
Hence $\delta^\ast=o_{P^\ast}(1)$ and
$\tilde Q_{nT}^\ast(\hat\beta^\ast,\hat F^\ast)=o_{P^\ast}(1)$.
Since $(nT)^{-1}\sum_i\|X_i\|_F^2=O_P(1)$, the triangle inequality gives
\[
 \operatorname{tr}\!\left\{
 \frac{\hat F'M_{\hat F^\ast}\hat F}{T}
 \frac{\hat\Lambda'\hat\Lambda}{n}\right\}
 =\frac1{nT}\sum_i\|M_{\hat F^\ast}\hat F\hat\lambda_i\|^2=o_{P^\ast}(1).
\]
The smallest eigenvalue of $\hat\Lambda'\hat\Lambda/n$ is bounded
away from zero in probability. Hence
\[
 \|P_{\hat F^\ast}-P_{\hat F}\|_F^2
 =2\operatorname{tr}(\hat F'M_{\hat F^\ast}\hat F/T)
 =o_{P^\ast}(1).
\]
The singular values of $\hat F'\hat F^\ast/T$ converge to one,
giving invertibility with conditional probability tending to one,
as in \citet[Proposition 1(ii)]{Bai2009}.
\end{proof}

\begin{proposition}\label{Prop A.2.}
Let Assumptions \ref{assu:1}--\ref{assu:5} hold. Suppose the residual-based bootstrap errors $\{\varepsilon_{it}^\ast\}$ satisfy Assumptions \ref{bootstrap assu:1} and \ref{bootstrap assu:2}.
Let $H^\ast = \left( \hat{\Lambda}^{\prime} \hat{\Lambda} /n \right)\left( \hat{F}^\prime \hat{F}^\ast/T \right) \Gamma_{nT}^{\ast -1}$. Then $H^\ast$ is invertible and
\[
\frac{1}{\sqrt{T}} \left\Vert \hat{F}^\ast - \hat{F}H^\ast \right \Vert = O_{P^\ast} \left( \left\Vert \hat{\beta}^\ast - \hat{\beta} \right\Vert \right) + O_{P^\ast}\left( \frac{1}{\min(\sqrt{n},\sqrt{T})} \right),
\]
in probability.
\end{proposition}

\begin{proof}
Write $b_i=X_i(\hat\beta-\hat\beta^\ast)$,
$f_i=\hat F\hat\lambda_i$, $e_i=\varepsilon_i^\ast$ and
$d^\ast=\|\hat\beta^\ast-\hat\beta\|$. For $y_i=b_i+f_i+e_i=Y_i^\ast-X_i\hat\beta^\ast$,
put $S^\ast=(nT)^{-1}\sum_i y_i y_i'$. Expanding
$S^\ast\hat F^\ast=\hat F^\ast\Gamma_{nT}^\ast$ as in the proof of
Proposition A.1 of \citet{Bai2009} gives
\[
 \hat F^\ast\Gamma_{nT}^\ast
 -\hat F(\hat\Lambda'\hat\Lambda/n)(\hat F'\hat F^\ast/T)
 =\sum_{j=1}^8 I_j^\ast.
\]
Here $I_j^\ast=K_j^\ast\hat F^\ast$ with
\[
 (K_1^\ast,\ldots,K_8^\ast)
 =\frac1{nT}\sum_i
 (b_i b_i',b_i f_i',b_i e_i',f_i b_i',
 e_i b_i',f_i e_i',e_i f_i',e_i e_i').
\]
We bound the $K_j^\ast$ before inverting $\Gamma_{nT}^\ast$.
Normalization and loading consistency imply
$\sum_i\|f_i\|^2=T\|\hat\Lambda\|_F^2=O_P(nT)$.
Conditional Markov's inequality and Assumption~\ref{bootstrap assu:1}(i)
give $\sum_i\|e_i\|^2=O_{P^\ast}(nT)$.
Using $\|b_i\|\le d^\ast\|X_i\|_F$ and Cauchy--Schwarz yields
\begin{align*}
 \|K_1^\ast\|_F
 &\le(d^\ast)^2\frac1{nT}\sum_i\|X_i\|_F^2=O_{P^\ast}((d^\ast)^2),\\
 \max_{2\le j\le5}\|K_j^\ast\|_F
 &\le\frac{d^\ast}{nT}\left(\sum_i\|X_i\|_F^2\right)^{1/2}
       \left(\sum_i(\|f_i\|^2+\|e_i\|^2)\right)^{1/2}
 =O_{P^\ast}(d^\ast).
\end{align*}
For the remaining terms, we follow
\citet[Lemma 3.1, p.~160, and proof, pp.~169--170]{GoncalvesPerron2014}.
Put $\mathcal C^\ast=\mathcal E^\ast\mathcal E^{\ast\prime}-n\Omega^\ast
=\sqrt n R^\ast$. By Assumptions~\ref{bootstrap assu:1}(ii)--(iii)
and~\ref{bootstrap assu:2}(i),
\[
 \|\Omega^\ast\|_F=O_P(\sqrt T),\qquad
 \|\mathcal C^\ast\|_F=O_{P^\ast}(\sqrt n\,T),\qquad
 \|\mathcal E^\ast\hat\Lambda\|_F=O_{P^\ast}(\sqrt{nT}).
\]
Thus
\begin{align*}
 \|K_6^\ast\|_F+\|K_7^\ast\|_F
 &\le 2\frac{\|\mathcal E^\ast\hat\Lambda\|_F}{n\sqrt T}
 =O_{P^\ast}(n^{-1/2}),\\
 \|K_8^\ast\|_F
 &\le\frac{\|\Omega^\ast\|_F}{T}
 +\frac{\|\mathcal C^\ast\|_F}{nT}
 =O_{P^\ast}(T^{-1/2}+n^{-1/2}).
\end{align*}
Since $d^\ast=o_{P^\ast}(1)$ by Proposition~\ref{proposition: Consistency},
\[
 \left\|S^\ast-\frac{\hat F}{\sqrt T}
 (\hat\Lambda'\hat\Lambda/n)\frac{\hat F'}{\sqrt T}\right\|_{\rm op}
 \le\sum_{j=1}^8\|K_j^\ast\|_F=o_{P^\ast}(1).
\]
The $r$ signal eigenvalues are bounded away from zero, so
$\|\Gamma_{nT}^{\ast-1}\|_{\rm op}=O_{P^\ast}(1)$.
Together with the overlap bound in the preceding proof, this gives
invertibility of $H^\ast$ with conditional probability tending to one.
Finally, $\hat F^\ast-\hat F H^\ast=(\sum_j I_j^\ast)\Gamma_{nT}^{\ast-1}$
and $\|\hat F^\ast\|_{\rm op}=\sqrt T$ imply
\[
 \frac{\|\hat F^\ast-\hat F H^\ast\|_F}{\sqrt T}
 \le\|\Gamma_{nT}^{\ast-1}\|_{\rm op}
   \sum_{j=1}^8\frac{\|I_j^\ast\|_F}{\sqrt T}
 \le\|\Gamma_{nT}^{\ast-1}\|_{\rm op}\sum_{j=1}^8\|K_j^\ast\|_F,
\]
which proves the stated rate.
\end{proof}

\begin{proof}[Proof of Lemma \ref{lemma2}]
Let $\Delta^\ast=\hat F^\ast-\hat F H^\ast$,
$d^\ast=\|\hat\beta^\ast-\hat\beta\|$, and
$a_{nT}=n^{-1/2}+T^{-1/2}$. The factor-rate result just established
gives $\|\Delta^\ast\|_F/\sqrt T
=O_{P^\ast}(d^\ast+a_{nT})$.
The definition of $H^\ast$ and the eigenvalue bound imply
$\|H^\ast\|_{\rm op}=O_{P^\ast}(1)$.
The loading-weighted covariance bound in
Assumption~\ref{bootstrap assu:2}(ii) and the last bound in
\ref{bootstrap assu:2}(iii) give, respectively,
\[
 \|\hat F'\mathcal E^\ast\hat\Lambda\|_F=O_{P^\ast}(\sqrt{nT}),
 \qquad
 \|\hat F'\mathcal C^\ast\hat F\|_F=O_{P^\ast}(\sqrt n\,T).
\]

Premultiply the exact factor identity by $\hat F^\prime/T$.
The terms $I_1^\ast,\ldots,I_5^\ast$ contribute
$O_{P^\ast}(d^\ast+(d^\ast)^2)$.
For $I_6^\ast$, substitute
$\hat F^\ast=\hat F H^\ast+\Delta^\ast$ to obtain
\[
\frac{\|\hat F^\prime I_6^\ast\|_F}{T}
\le
O_{P^\ast}((nT)^{-1/2})
+O_{P^\ast}\{(d^\ast+a_{nT})/\sqrt n\}.
\]
The $I_7^\ast$ contribution is
$O_{P^\ast}((nT)^{-1/2})$.
For $I_8^\ast$, split $\mathcal E^\ast \mathcal E^{\ast\prime}$
into $n\Omega^\ast+\mathcal C^\ast$ and split
$\hat F^\ast$ in the same way. Assumption
\ref{bootstrap assu:1}(iv) and the displayed bounds give
\begin{align*}
\frac{\|\hat F^\prime I_8^\ast\|_F}{T}
\le{}&
O_P(T^{-1})
+O_{P^\ast}\{(d^\ast+a_{nT})/\sqrt T\}\\
&+O_{P^\ast}((\sqrt n\,T)^{-1})
+O_{P^\ast}\{(d^\ast+a_{nT})/\sqrt n\}.
\end{align*}
Consequently, coefficient consistency implies
\[
\left\|\frac{\hat F^\prime\Delta^\ast}{T}\right\|_F
=O_{P^\ast}(d^\ast)
 +O_{P^\ast}\{\min(n,T)^{-1}\}.
\]
Finally, normalization gives the exact identity
\[
I_r=H^{\ast\prime}H^\ast
 +H^{\ast\prime}\hat F^\prime\Delta^\ast/T
 +\Delta^{\ast\prime}\hat F H^\ast/T
 +\Delta^{\ast\prime}\Delta^\ast/T.
\]
The factor rate controls its last term, proving the stated rate
for $H^{\ast\prime}H^\ast-I_r$ and hence, by singular-value
equivalence, for $H^\ast H^{\ast\prime}-I_r$.
The claimed polar-factor rate follows by smoothness of the inverse
square root near $I_r$.
This proof does not require distinct factor eigenvalues.
\end{proof}

\subsection{Expansion of the bootstrap estimator}\label{sup:prop-general}
\begin{lemma}  \label{lemma3}
Let Assumptions~\ref{assu:1}--\ref{assu:5} hold and suppose
the residual-based bootstrap errors satisfy
Assumptions~\ref{bootstrap assu:1} and~\ref{bootstrap assu:2}.
As $n,T\to\infty$ with $n/T\to c\in(0,\infty)$, we have
\begin{eqnarray*}
    &&\frac{1}{\sqrt{nT}}\sum_{i=1}^n \left( X_i  - \hat{V}_i\right)^\prime  M_{\hat{F}^\ast}\varepsilon_i^\ast \\
    &=& \frac{1}{\sqrt{nT}}\sum_{i=1}^n \left( X_i  -  \hat{V}_i \right)^\prime  M_{\hat{F}} \varepsilon_i^\ast  + \sqrt{\frac{T}{n}} \xi_{nT}^\ast+ r_{Z,nT}^\ast,
\end{eqnarray*}
where $r_{Z,nT}^\ast=o_{P^\ast}(1+\sqrt{nT}\|\hat\beta^\ast-\hat\beta\|)$
in probability. In the application to Proposition~\ref{prop: general bootstrap}
below, $r_{Z,nT}^\ast=o_{P^\ast}(1)$ once the slope rate is established. Here
\[
    \xi_{nT}^\ast = -\frac{1}{n}\sum_{i=1}^n\sum_{j=1}^n \frac{(X_i-\hat{V}_i)^\prime \hat{F}}{T} \left(\frac{\hat{\Lambda}^\prime\hat{\Lambda}}{n} \right)^{-1} \hat{\lambda}_j \left( \frac{1}{T}\sum_{t=1}^T \varepsilon_{it}^\ast\varepsilon_{jt}^\ast \right).
\]
\end{lemma}

Following \citet[Lemma~A.8 and Corollary~A.1, pp.~1274--1275]{Bai2009}
and the supplementary proof (pp.~11--14), we retain slope-dependent
remainders until we have the slope rate. Put $\delta^\ast=\hat\beta^\ast-\hat\beta$,
$q=\|\delta^\ast\|$ and $N=\min(n,T)$. For instance, the bound
$O_{P^\ast}(\sqrt n\,q+\sqrt n/N)$ for $m_4^\ast$ is
$o_{P^\ast}(1+\sqrt{nT}\,q)$ since $T^{-1/2}+\sqrt n/N\to0$.
All conditional orders below hold in probability.

\begin{proof}[Proof of Lemma~\ref{lemma3}]
Put $A_i=X_i-\hat V_i$, $\widetilde B_i=A_i'\hat F/T$,
$G^\ast=(\hat F'\hat F^\ast/T)^{-1}\hat G^{-1}$,
$D_F^\ast=\hat F^\ast-\hat F H^\ast$ and
$K^\ast=H^\ast H^{\ast\prime}-I_r$. Proposition~\ref{Prop A.2.}
and Lemma~\ref{lemma2} give
\[
 d_F^\ast=\|D_F^\ast\|_F/\sqrt T=O_{P^\ast}(q+N^{-1/2}),
 \qquad \|K^\ast\|=O_{P^\ast}(q+N^{-1}).
\]
Expanding $M_{\hat F}-M_{\hat F^\ast}$ gives
\begin{align*}
 &\frac1{\sqrt{nT}}\sum_i A_i'(M_{\hat F}-M_{\hat F^\ast})\varepsilon_i^\ast\\
 &\quad=\frac1{T\sqrt{nT}}\sum_i A_i'
 \big\{D_F^\ast H^{\ast\prime}\hat F'+D_F^\ast D_F^{\ast\prime}
 +\hat F H^\ast D_F^{\ast\prime}+\hat F K^\ast\hat F'\big\}\varepsilon_i^\ast\\
 &\quad=m_1^\ast+m_2^\ast+m_3^\ast+m_4^\ast.
\end{align*}
For the bounds, put $x_i=\|X_i\|_F/\sqrt T$. The loading equation
\eqref{equ:LS estimator for Lambda} and the original fourth moments
give $n^{-1}\sum_i(x_i^4+\|\hat\lambda_i\|^4)=O_P(1)$. Since
\[
 \frac{\|A_i\|_F}{\sqrt T}
 \le x_i+\|\hat G^{-1}\|_{\rm op}\|\hat\lambda_i\|
               \frac1n\sum_j x_j\|\hat\lambda_j\|,
\]
we have $n^{-1}\sum_i\|A_i\|_F^4/T^2=O_P(1)$. Conditional independence gives
\[
 \frac{\sum_i E^\ast\|\varepsilon_i^\ast\|^4}{nT^2}
 =\frac{E^\ast\|R^\ast\|_F^2}{T^2}
  +\frac{\sum_i\|\Omega_i^\ast\|_F^2}{nT^2}
 \le\frac{E^\ast\|R^\ast\|_F^2}{T^2}
  +\frac n{T^2}\|\Omega^\ast\|_F^2=O_P(1).
\]
The inequality uses $\operatorname{tr}(\Omega_i^\ast\Omega_j^\ast)\ge0$
and the last bound follows from Assumption~\ref{bootstrap assu:1}(ii)--(iii)
and $n/T=O(1)$.
Write $U_i^\ast=\hat F'\varepsilon_i^\ast/\sqrt T$.
Assumption~\ref{bootstrap assu:2}(ii) gives
$n^{-1}\sum_i E^\ast\|U_i^\ast\|^2
=\operatorname{tr}(\hat F'\Omega^\ast\hat F/T)=O_P(1)$.
For any column $a_i$ of $A_i$, conditional independence yields
\begin{align*}
 E^\ast\left\|\frac{\sum_i a_i U_i^{\ast\prime}}{\sqrt{nT}}\right\|_F^2
 &\le \max_i\frac{\|a_i\|^2}{T}\frac1n\sum_i E^\ast\|U_i^\ast\|^2
 =O_P(\sqrt n),\\
 E^\ast\left\|\frac{\sum_i a_i\varepsilon_i^{\ast\prime}}{T\sqrt n}\right\|_F^2
 &=\frac1{nT^2}\sum_i\|a_i\|^2 E^\ast\|\varepsilon_i^\ast\|^2=O_P(1),
\end{align*}
the latter by Cauchy--Schwarz. Contracting these two matrices with
$D_F^\ast H^{\ast\prime}$ and $D_F^\ast D_F^{\ast\prime}$ gives
\[
 \|m_1^\ast\|=O_{P^\ast}(n^{1/4}d_F^\ast),\qquad
 \|m_2^\ast\|=O_{P^\ast}(\sqrt T\,d_F^{\ast2}).
\]
Similarly,
\[
 \|m_4^\ast\|\le\sqrt n\,\|K^\ast\|
 \left(\frac1n\sum_i\|\widetilde B_i\|_F^2\right)^{1/2}
 \left(\frac1n\sum_i\|U_i^\ast\|^2\right)^{1/2}
 =O_{P^\ast}\big(\sqrt n(q+N^{-1})\big).
\]

To examine $m_3^\ast$, let $b_i'$ denote the corresponding row of
$\widetilde B_i$ and $W^\ast=n^{-1/2}\sum_i\varepsilon_i^\ast b_i'$.
The same moment calculations with $b_i=\hat F'a_i/T$ give
$\|W^\ast\|_F=O_{P^\ast}(\sqrt T)$ and
$\|\hat F'W^\ast/\sqrt T\|_F=O_{P^\ast}(n^{1/4})$.
Writing $\langle U,V\rangle=\operatorname{tr}(U'V)$, we have
componentwise
\begin{align*}
 m_3^\ast
 &=T^{-1/2}\langle W^\ast,
   (\hat F^\ast H^{\ast-1}-\hat F)(I_r+K^\ast)\rangle
 =m_{31}^\ast+m_{32}^\ast,\\
 m_{31}^\ast
 &=T^{-1/2}\sum_{k=1}^8\langle W^\ast,I_k^\ast G^\ast\rangle
 =m_{311}^\ast+\cdots+m_{318}^\ast .
\end{align*}
It follows that $m_{32}^\ast=O_{P^\ast}(\sqrt T\,d_F^\ast\|K^\ast\|)$.
For $k=1,\ldots,5$, Cauchy--Schwarz bounds
$|m_{31k}^\ast|$ by
$T^{-1/2}\|W^\ast\|_F\|I_k^\ast\|_F\|G^\ast\|$.
The bounds in Proposition~\ref{Prop A.2.} therefore give
$O_{P^\ast}(\sqrt T\,q^2)$ for $k=1$ and
$O_{P^\ast}(\sqrt T\,q)$ for $k=2,\ldots,5$.
All are $o_{P^\ast}(1+\sqrt{nT}\,q)$.

Substitute $\hat F^\ast=D_F^\ast+\hat F H^\ast$ in
$I_6^\ast=\hat F\hat\Lambda'\mathcal E^{\ast\prime}\hat F^\ast/(nT)$.
By Assumption~\ref{bootstrap assu:2}(i)--(ii), both
$\|\mathcal E^\ast\hat\Lambda\|_F$ and
$\|\hat F'\mathcal E^\ast\hat\Lambda\|_F$ are $O_{P^\ast}(\sqrt{nT})$.
Using the bound on $\hat F'W^\ast/\sqrt T$ gives
\[
 m_{3161}^\ast=O_{P^\ast}(n^{1/4}d_F^\ast/\sqrt n),\qquad
 m_{3162}^\ast=O_{P^\ast}(n^{1/4}/\sqrt{nT}).
\]
For $I_7^\ast$, $(\hat F'\hat F^\ast/T)G^\ast=\hat G^{-1}$, so
\[
 m_{317}^\ast=\sqrt{T/n}\,\frac1{nT}\sum_{i,j}
 \widetilde B_i\hat G^{-1}\hat\lambda_j
 \varepsilon_j^{\ast\prime}\varepsilon_i^\ast
 =-\sqrt{T/n}\,\xi_{nT}^\ast .
\]
In each component $\xi_{nT}^\ast=-T^{-1}
\langle W^\ast,\mathcal E^\ast\hat\Lambda\hat G^{-1}/\sqrt n\rangle
=O_{P^\ast}(1)$.

Finally, for $m_{318}^\ast$ write
$S_j^\ast=(nT)^{-1/2}\sum_i\widetilde B_i
\varepsilon_j^{\ast\prime}\varepsilon_i^\ast$.
Substitution of $\hat F^\ast=D_F^\ast+\hat F H^\ast$ gives
\[
 m_{318}^\ast=
 \frac1{nT}\sum_j S_j^\ast G^{\ast\prime}D_F^{\ast\prime}\varepsilon_j^\ast
 +\frac1{n\sqrt T}\sum_j S_j^\ast G^{\ast\prime}H^{\ast\prime}U_j^\ast
 =m_{3181}^\ast+m_{3182}^\ast.
\]
When we expand $\|S_j^\ast\|_F^2$, cross terms with distinct
summation indices vanish by conditional independence and zero means.
For $i\ne j$, $E^\ast(\varepsilon_j^{\ast\prime}\varepsilon_i^\ast)^2
=\operatorname{tr}(\Omega_j^\ast\Omega_i^\ast)$. Consequently,
\begin{align*}
 E^\ast\!\left(\frac1n\sum_j\|S_j^\ast\|_F^2\right)
 &\le\frac{\max_i\|\widetilde B_i\|_F^2}{n^2T}
 \left\{n^2\|\Omega^\ast\|_F^2+\sum_j E^\ast\|\varepsilon_j^\ast\|^4\right\}\\
 &=O_P\!\left(n^{1/2}(1+T/n)\right).
\end{align*}
Here $\max_i\|\widetilde B_i\|_F=O_P(n^{1/4})$.
Cauchy--Schwarz and Assumption~\ref{bootstrap assu:1}(i) give
\begin{align*}
 \|m_{3181}^\ast\|&\le \|G^\ast\| d_F^\ast
 \left(\frac1n\sum_j\|S_j^\ast\|_F^2\right)^{1/2}
 \left(\frac1{nT}\sum_j\|\varepsilon_j^\ast\|^2\right)^{1/2}
 =O_{P^\ast}(n^{1/4}q+n^{-1/4}),\\
 \|m_{3182}^\ast\|&\le \frac{\|G^\ast\|\|H^\ast\|}{\sqrt T}
 \left(\frac1n\sum_j\|S_j^\ast\|_F^2\right)^{1/2}
 \left(\frac1n\sum_j\|U_j^\ast\|^2\right)^{1/2}
 =O_{P^\ast}(n^{-1/4}).
\end{align*}
Thus the sum of all terms other than $m_{317}^\ast$ is
$o_{P^\ast}(1+\sqrt{nT}\,q)$. Reversing the sign of the projection
difference gives the stated expansion.
\end{proof}

\Needspace{5\baselineskip}
\pdfbookmark[3]{Proof of Proposition~\ref{prop: general bootstrap}}{proof-prop-general}
\begin{proof}[Proof of Proposition~\ref{prop: general bootstrap}]
Retain the notation above and write $\Delta^\ast=\sqrt{nT}\,\delta^\ast$.
Substituting the bootstrap model in \eqref{equ:betastar_hat} gives
\[
 \left(\frac1{nT}\sum_i X_i'M_{\hat F^\ast}X_i\right)\delta^\ast
 =\frac1{nT}\sum_iX_i'M_{\hat F^\ast}\hat F\hat\lambda_i
 +\frac1{nT}\sum_i X_i'M_{\hat F^\ast}\varepsilon_i^\ast .
\]
Since $M_{\hat F^\ast}\hat F=M_{\hat F^\ast}(\hat F-\hat F^\ast H^{\ast-1})$,
\eqref{equ:Fstar_hat} and Proposition~\ref{Prop A.2.} imply
\[
 \frac1{nT}\sum_i X_i'M_{\hat F^\ast}\hat F\hat\lambda_i
 =-\frac1{nT}\sum_i X_i'M_{\hat F^\ast}
 \left(\sum_{k=1}^8 I_k^\ast\right)G^\ast\hat\lambda_i
 =\sum_{k=1}^8 J_k^\ast .
\]
To bound the terms in this sum, let
\[
 L=\frac1n\sum_i\frac{\|X_i\|_F}{\sqrt T}\|\hat\lambda_i\|
 \le \left(\frac1{nT}\sum_i\|X_i\|_F^2\right)^{1/2}
 \left(\frac1n\sum_i\|\hat\lambda_i\|^2\right)^{1/2}=O_P(1).
\]
Then $\|J_k^\ast\|\le L\|G^\ast\|\,\|I_k^\ast\|_F/\sqrt T$.
The bound on $I_1^\ast$ gives $J_1^\ast=O_{P^\ast}(q^2)=o_{P^\ast}(q)$.
For $J_2^\ast$ and $J_7^\ast$, use
$(\hat F'\hat F^\ast/T)G^\ast=\hat G^{-1}$ to obtain
\[
 J_2^\ast=\frac1{n^2T}\sum_{i,j}\hat a_{ij} X_i'M_{\hat F^\ast}X_j\delta^\ast,
 \qquad
 J_7^\ast=-\frac1{n^2T}\sum_{i,j}\hat a_{ij} X_i'M_{\hat F^\ast}\varepsilon_j^\ast .
\]

For $J_3^\ast$ we use $A^\ast=\mathcal E^\ast\mathcal E^{\ast\prime}/n$
from Lemma~\ref{lemma1}. The bound
\[
 \frac1{nT}\sum_j\|\varepsilon_j^{\ast\prime}\hat F^\ast\|^2
 =\operatorname{tr}(P_{\hat F^\ast}A^\ast)
 \le r\|A^\ast\|_{\rm op}=O_{P^\ast}(\sqrt T+T/\sqrt n)
\]
holds without conditioning on $\hat F^\ast$. Cauchy--Schwarz yields
\[
 \frac{\|I_3^\ast\|_F}{\sqrt T}\le
 \frac q{\sqrt T}
 \left(\frac1{nT}\sum_j\|X_j\|_F^2\right)^{1/2}
 \left(\frac1{nT}\sum_j\|\varepsilon_j^{\ast\prime}\hat F^\ast\|^2\right)^{1/2}
 =O_{P^\ast}\big(q(T^{-1/4}+n^{-1/4})\big).
\]
Thus $J_3^\ast=o_{P^\ast}(q)$. For $J_4^\ast$, the projection of
$\hat F$ gives $\|J_4^\ast\|\le L^2\|G^\ast\|\|H^{\ast-1}\|q d_F^\ast
=o_{P^\ast}(q)$. For $J_5^\ast$, each matrix
$\sum_j\varepsilon_j^\ast X_{j,\cdot k}'$ formed from regressor
column $k$ has Frobenius norm $O_{P^\ast}(T\sqrt n)$ by the same
second-moment bound as for $m_2^\ast$. Thus
$\|I_5^\ast\|_F/\sqrt T=O_{P^\ast}(q/\sqrt n)$
and $J_5^\ast=o_{P^\ast}(q)$.

For $J_6^\ast$, split
\[
 \frac1{nT}\sum_j\hat\lambda_j\varepsilon_j^{\ast\prime}\hat F^\ast
 =\frac1{nT}\hat\Lambda'\mathcal E^{\ast\prime}\hat F H^\ast
 +\frac1{nT}\hat\Lambda'\mathcal E^{\ast\prime} D_F^\ast
 =c_1^\ast+c_2^\ast.
\]
By Assumption~\ref{bootstrap assu:2}(i)--(ii),
\begin{align*}
 \frac1{nT}E^\ast\|\hat\Lambda'\mathcal E^{\ast\prime}\hat F\|_F^2
 &=\frac1T\sum_{t,s}\psi_{ts}^\ast\hat F_t'\hat F_s=O_P(1),\\
 \frac1{nT}E^\ast\|\hat\Lambda'\mathcal E^{\ast\prime}\|_F^2
 &=\frac1{nT}\sum_{j,t} E^\ast\varepsilon_{jt}^{\ast2}
   \|\hat\lambda_j\|^2=O_P(1).
\end{align*}
Thus $c_1^\ast=O_{P^\ast}((nT)^{-1/2})$ and
$c_2^\ast=O_{P^\ast}(d_F^\ast/\sqrt n)$.
Using $M_{\hat F^\ast}\hat F=-M_{\hat F^\ast}D_F^\ast H^{\ast-1}$ gives
\[
 \|J_6^\ast\|\le L d_F^\ast\|H^{\ast-1}\|\|G^\ast\|\|c_1^\ast+c_2^\ast\|
 =o_{P^\ast}(q)+o_{P^\ast}((nT)^{-1/2}).
\]

For $J_8^\ast$, sum over $j$ first and separate the conditional mean
from its fluctuation,
\[
 J_8^\ast=-\frac1{nT^2}\sum_i X_i'M_{\hat F^\ast}
 \left(\Omega^\ast+\frac{R^\ast}{\sqrt n}\right)
 \hat F^\ast G^\ast\hat\lambda_i=J_{81}^\ast+J_{82}^\ast.
\]
Splitting $M_{\hat F^\ast}=M_{\hat F}+(M_{\hat F^\ast}-M_{\hat F})$
in $J_{81}^\ast$ defines $J_{811}^\ast$ and $J_{812}^\ast$.

For $J_{811}^\ast$, the identity
$\hat F^\ast G^\ast-\hat F\hat G^{-1}=M_{\hat F}D_F^\ast G^\ast$
gives
\[
 \left\|J_{811}^\ast-\frac{\hat D_{nT}C_{nT}^\ast}{T}\right\|
 \le \frac{L\|G^\ast\|}{T\sqrt T}\|\Omega^\ast M_{\hat F}D_F^\ast\|_F .
\]
Expand $D_F^\ast=(\sum_{k=1}^8 I_k^\ast)\Gamma_{nT}^{\ast-1}$.
The first five terms contribute $O_{P^\ast}(Tq)$ to the norm
on the right since $\|\Omega^\ast\|_{\rm op}=O_P(\sqrt T)$,
and $M_{\hat F} I_6^\ast=0$. For $I_8^\ast=A^\ast\hat F^\ast/T$,
$\|A^\ast\|_{\rm op}=O_{P^\ast}(\sqrt T)$ and
$\operatorname{tr}(\hat F'A^\ast\hat F)/T=O_{P^\ast}(1)$
by Assumption~\ref{bootstrap assu:2}(ii).
Consequently
\[
 \|I_8^\ast\|_F
 \le T^{-1}\big\{\|H^\ast\|
 [\|A^\ast\|_{\rm op}\operatorname{tr}(\hat F'A^\ast\hat F)]^{1/2}
 +\|A^\ast\|_{\rm op}\|D_F^\ast\|_F\big\}
 =O_{P^\ast}(T^{-1/4}+d_F^\ast).
\]
For $I_7^\ast=n^{-1}\mathcal E^\ast\hat\Lambda
(\hat F'\hat F^\ast/T)$ put
$u_i=\operatorname{tr}(\Omega^\ast M_{\hat F}\Omega_i^\ast M_{\hat F}\Omega^\ast)$.
Write $v_i^*=\operatorname{tr}(\Omega_i^*)/T$ and
$v_i=\operatorname{tr}(\Omega_i)/T$. Assumption~\ref{bootstrap assu:sigma}
and bounded original variances give
\[
 \frac{\max_i v_i^*}{\sqrt n}
 \le\frac{\max_i v_i}{\sqrt n}
 +\left\{\frac1n\sum_i(v_i^*-v_i)^2\right\}^{1/2}=o_P(1).
\]
Since $u_i\le\|\Omega^*\|_{\rm op}^2\,T v_i^*$,
$\max_i u_i=o_P(T^2\sqrt n)$, whereas
$\sum_i u_i\le n\|\Omega^\ast\|_{\rm op}\|\Omega^\ast\|_F^2
=O_P(nT^{3/2})$. Independence and Cauchy--Schwarz yield
\[
 E^\ast\left\|\Omega^\ast M_{\hat F}
                   \mathcal E^\ast\hat\Lambda/n\right\|_F^2
 =\frac1{n^2}\sum_i\|\hat\lambda_i\|^2u_i
 \le \frac{(\sum_i\|\hat\lambda_i\|^4)^{1/2}}{n^2}
       \left(\max_i u_i\sum_i u_i\right)^{1/2}
 =o_P(T).
\]
Hence $\|\Omega^\ast M_{\hat F}D_F^\ast\|_F
=O_{P^\ast}(Tq)+o_{P^\ast}(\sqrt T)$, so
\[
 J_{811}^\ast=\hat D_{nT}C_{nT}^\ast/T+
 o_{P^\ast}(q)+o_{P^\ast}((nT)^{-1/2}).
\]
For the block wild bootstrap this also follows directly from the factor
rate and $\|\Omega^\ast\|_{\rm op}=O_P(d_L)=o_P(\sqrt T)$
in Section~\ref{sup:bw}.

For $J_{812}^\ast$, use the same projection expansion as for
$m_1^\ast,\ldots,m_4^\ast$. Thus $J_{812}^\ast=\sum_{k=1}^4 J_{812k}^\ast$,
where the four terms correspond, in order, to
\[
 T(M_{\hat F}-M_{\hat F^\ast})=
 D_F^\ast H^{\ast\prime}\hat F'+D_F^\ast D_F^{\ast\prime}
 +\hat F H^\ast D_F^{\ast\prime}+\hat F K^\ast\hat F'.
\]
Assumption~\ref{bootstrap assu:1}(ii) gives
$\|\Omega^\ast\|_{\rm op}\le\|\Omega^\ast\|_F=O_P(\sqrt T)$.
By positive semidefiniteness and
Assumption~\ref{bootstrap assu:1}(iv),
\[
 \left\|\frac{\hat F'\Omega^\ast\hat F^\ast}{T}\right\|_{\rm op}
 \le
 \left\|\frac{\hat F'\Omega^\ast\hat F}{T}\right\|_{\rm op}^{1/2}
 \left\|\frac{\hat F^{\ast\prime}\Omega^\ast\hat F^\ast}{T}\right\|_{\rm op}^{1/2}
 =O_{P^\ast}(T^{1/4}).
\]
This holds pointwise for $\hat F^\ast$. As in the supplementary
proof of Bai's Lemma A.6, p.~10, the bound concerns a covariance
product. It requires no individual covariance operator bound.
For the third term, use $\hat F^\ast=\hat F H^\ast+D_F^\ast$ to obtain
\begin{align*}
 \left\|\frac{D_F^{\ast\prime}\Omega^\ast\hat F^\ast}{T}\right\|_{\rm op}
 &\le \|\Omega^\ast\|_{\rm op}^{1/2}d_F^\ast
 \left\|\frac{\hat F'\Omega^\ast\hat F}{T}\right\|_{\rm op}^{1/2}\|H^\ast\|
 +\|\Omega^\ast\|_{\rm op}d_F^{\ast2}\\
 &=O_{P^\ast}(T^{1/4}d_F^\ast+T^{1/2}d_F^{\ast2}).
\end{align*}
With common factor $L\|G^\ast\|/T$ and
$\|\hat F^\ast\|_{\rm op}=\sqrt T$, these bounds give
\begin{align*}
 \|J_{8121}^\ast\|&=O_{P^\ast}(T^{-3/4}d_F^\ast),&
 \|J_{8122}^\ast\|&=O_{P^\ast}(T^{-1/2}d_F^{\ast2}),\\
 \|J_{8123}^\ast\|&=O_{P^\ast}(T^{-3/4}d_F^\ast+T^{-1/2}d_F^{\ast2}),&
 \|J_{8124}^\ast\|&=O_{P^\ast}(T^{-3/4}\|K^\ast\|).
\end{align*}
By Proposition~\ref{Prop A.2.}, Lemma~\ref{lemma2}(a), slope
consistency and $n/T\to c\in(0,\infty)$, each term is
$o_{P^\ast}(q)+o_{P^\ast}((nT)^{-1/2})$. In particular,
\begin{eqnarray} \label{eq: J812ast}
J_{812}^\ast = o_{P^\ast} \left( \left\Vert \hat{\beta}^\ast - \hat{\beta} \right\Vert \right)  + o_{P^\ast}\left( \frac{1}{\min(n,T)} \right)+O_{P^\ast}\left( \frac{1}{\min(T\sqrt{n},T\sqrt{T})} \right),
\end{eqnarray}
in probability.

For $J_{82}^\ast$, expand the projection as
\begin{align*}
 J_{82}^\ast
 &=-\frac1{n\sqrt n T^2}\sum_i X_i'R^\ast\hat F^\ast G^\ast\hat\lambda_i
 +\frac1n\sum_i\frac{X_i'\hat F^\ast}{T} f^\ast G^\ast\hat\lambda_i
 =J_{821}^\ast+J_{822}^\ast,\\
 f^\ast&=\frac{\hat F^{\ast\prime}R^\ast\hat F^\ast}{\sqrt n T^2}.
\end{align*}
In $J_{821}^\ast$ the two parts $\hat F H^\ast$ and $D_F^\ast$
of $\hat F^\ast$ give $e_1^\ast$ and $e_2^\ast$.
Cauchy--Schwarz, $n^{-1}\sum_i\|\hat\lambda_i\|^2=O_P(1)$ and
Assumption~\ref{bootstrap assu:2}(iii) imply
\begin{align*}
 \|e_1^\ast\|&\le\frac{O_{P^\ast}(1)}{\sqrt n T}
 \left(\frac1n\sum_i\left\|\frac{X_i'R^\ast\hat F}T\right\|^2\right)^{1/2}
 =O_{P^\ast}\big((\sqrt n T)^{-1}\big),\\
 \|e_2^\ast\|&\le\frac{O_{P^\ast}(1)d_F^\ast}{\sqrt{nT}}
 \left(\frac1n\sum_i\left\|\frac{X_i'R^\ast}T\right\|_F^2\right)^{1/2}
 =o_{P^\ast}((nT)^{-1/2}).
\end{align*}
For $J_{822}^\ast$, use $\|J_{822}^\ast\|\le L\|G^\ast\|\|f^\ast\|$
and write
\begin{align*}
 \sqrt n T^2 f^\ast
 &=H^{\ast\prime}\hat F'R^\ast\hat F H^\ast
   +H^{\ast\prime}\hat F'R^\ast D_F^\ast
   +D_F^{\ast\prime}R^\ast\hat F H^\ast
   +D_F^{\ast\prime}R^\ast D_F^\ast\\
 &=\sqrt n T^2(f_1^\ast+f_2^\ast+f_3^\ast+f_4^\ast).
\end{align*}
Assumption~\ref{bootstrap assu:2}(iii) gives
$\|f_1^\ast\|=O_{P^\ast}((\sqrt n T)^{-1})$.
For the cross terms, independence and Cauchy--Schwarz give
\[
 E^\ast\|R^\ast\hat F\|_F^2
 \le\left(\frac1n\sum_i E^\ast\|\varepsilon_i^\ast\|^4\right)^{1/2}
     \left(\frac1n\sum_i E^\ast\|\hat F'\varepsilon_i^\ast\|^4\right)^{1/2}
 =O_P(\sqrt n T^2).
\]
Indeed, the second average equals
$E^\ast\|\hat F'R^\ast\hat F\|_F^2+
 n^{-1}\sum_i\|\hat F'\Omega_i^\ast\hat F\|_F^2=O_P(nT^2)$
by Assumptions~\ref{bootstrap assu:1}(iv) and
\ref{bootstrap assu:2}(iii) and positive semidefiniteness.
Since $\|R^\ast\|_F=O_{P^\ast}(T)$, we obtain
\begin{align*}
 \|f_2^\ast\|=\|f_3^\ast\|
 &\le\frac{\|H^\ast\|\|R^\ast\hat F\|_F d_F^\ast}{\sqrt n T^{3/2}}
 =O_{P^\ast}(n^{-1/4}T^{-1/2}d_F^\ast),\\
 \|f_4^\ast\|&\le\frac{\|R^\ast\|_F d_F^{\ast2}}{\sqrt n T}
 =O_{P^\ast}(n^{-1/2}d_F^{\ast2}).
\end{align*}
Hence $J_{82}^\ast=o_{P^\ast}(q)+o_{P^\ast}((nT)^{-1/2})$.

Collecting $J_2^\ast,J_7^\ast,J_{811}^\ast$ and using
$\hat a_{ij}=\hat a_{ji}$ and $\hat V_i=n^{-1}\sum_j\hat a_{ij}X_j$ yields
\begin{align*}
 \left(\frac1{nT}\sum_i A_i'M_{\hat F^\ast}X_i\right)\delta^\ast
 &=\frac1{nT}\sum_i A_i'M_{\hat F^\ast}\varepsilon_i^\ast
 +\frac1T\hat D_{nT}C_{nT}^\ast\\
 &\quad+o_{P^\ast}(q)+o_{P^\ast}((nT)^{-1/2}).
\end{align*}
The projection expansion used for \eqref{eq: J812ast} gives
$\|M_{\hat F^\ast}-M_{\hat F}\|_{\rm op}
=O_{P^\ast}(d_F^\ast+d_F^{\ast2}+\|K^\ast\|)=o_{P^\ast}(1)$.
By Cauchy--Schwarz, replacing $M_{\hat F^\ast}$ on the left by
$M_{\hat F}$ costs $o_{P^\ast}(q)$. Since
$(nT)^{-1}\sum_i A_i'M_{\hat F}X_i=\hat D_{nT}$, multiplying by
$\sqrt{nT}$ and using Lemma~\ref{lemma3} gives
\[
 \hat D_{nT}\Delta^*
 =\frac{1}{\sqrt{nT}}\sum_i\hat Z_i'\varepsilon_i^*
   +\sqrt{n/T}\,\hat D_{nT}C_{nT}^*
   +\sqrt{T/n}\,\xi_{nT}^*+r^*,
\]
where $\|r^*\|=o_{P^*}(1+\|\Delta^*\|)$ in probability.
The temporal term comes from the conditional mean of the error
outer products in the factor equation. For the cross-sectional term,
conditional independence and zero means give
\[
 \xi_{nT}^*=-\frac{1}{nT}\sum_{i,j}C_{ij}\varepsilon_i^{*\prime}\varepsilon_j^*,
 \qquad
 A_{nT}^*=E^*\xi_{nT}^*
 =-\frac{1}{nT}\sum_i C_{ii}\operatorname{tr}(\Omega_i^*)
 =\hat D_{nT}\Psi_{nT}^*.
\]
Here $C_{ij}=B_i\hat\lambda_j$ as in Assumption~\ref{bootstrap assu:quadratic}.
Let $\mathcal Q_{nT}^\ast$ denote the left-hand side of
\eqref{eq:quadratic-bias-check}. The role of this assumption is
parallel to Condition B$^\ast$(e) of
\citet[p.~159, Lemmas B.3--B.4]{GoncalvesPerron2014}, which separately
imposes convergence of a loading-weighted covariance. Their weights and
factor-augmented target differ from the IFE weights used here, so their
condition is not invoked as a proof of the present replacement.

\paragraph{Exact conditional variance of the quadratic-bias term.}
Cross-sectional independence and conditional zero means give
\begin{align*}
\xi_{nT}^\ast-A_{nT}^\ast
={}&-\frac1{nT}\sum_i C_{ii}
 \{\|\varepsilon_i^\ast\|^2-\operatorname{tr}(\Omega_i^\ast)\}\\
&-\frac1{nT}\sum_{i<j}(C_{ij}+C_{ji})
                    \varepsilon_i^{\ast\prime}\varepsilon_j^\ast.
\end{align*}
The centred diagonal terms and the different unordered
off-diagonal pairs are mutually uncorrelated, even when two pairs
share one index. For $i\ne j$,
$E^*(\varepsilon_i^{*\prime}\varepsilon_j^*)^2
=\operatorname{tr}(\Omega_i^*\Omega_j^*)$. Therefore
\[
E^\ast\|\xi_{nT}^\ast-A_{nT}^\ast\|^2
=\mathcal Q_{nT}^\ast.
\]
Conditional Chebyshev's inequality proves the required replacement
under Assumption~\ref{bootstrap assu:quadratic}.

For the cross-sectional term, Jensen's inequality and the fourth-moment
bound in the proof of Lemma~\ref{lemma3} give
$n^{-1}\sum_i\{\operatorname{tr}(\Omega_i^*)/T\}^2
\le(nT^2)^{-1}\sum_i E^*\|\varepsilon_i^*\|^4=O_P(1)$.
Together with
Assumption~\ref{bootstrap assu:1}(iv) and the LS fourth-moment bounds
in this section, Cauchy--Schwarz now bounds both
bias terms in probability.
Since $\hat D_{nT}\to_P D_0>0$ by Lemma~\ref{lemma_consistency_of_D}
and the score is conditionally tight by Assumption~\ref{bootstrap assu:Jstar},
absorbing the term $o_{P^*}(1)\|\Delta^*\|$ gives
$\Delta^*=O_{P^*}(1)$. Hence both $r^*$ and the remainder
$r_{Z,nT}^\ast$ in Lemma~\ref{lemma3} are $o_{P^*}(1)$.
Subtracting the two bias terms and applying the conditional score
central limit theorem gives
    \begin{eqnarray*}
      (\hat{D}_{nT}^{-1} J_{nT}^\ast \hat{D}_{nT}^{-1} )^{-1/2}  \sqrt{nT}(\hat{\beta}^\ast - \hat{\beta} - C_{nT}^\ast/T - \Psi_{nT}^\ast/n) \overset{d^\ast}{\to} N(0,I_{d_\beta}),
    \end{eqnarray*}
    in probability, which completes the proof.
\end{proof}

\subsection{Matching the limiting distribution}\label{sup:bias-match}
\begin{proof}[Bias calculations for Theorem~\ref{bootstrap consistency}]
Use the rotation $F^\circ=F^0H$, $\lambda_i^\circ=H^{-1}\lambda_i$ and
$G^\circ=H^{-1}GH^{-\prime}$ in the proof in Appendix~\ref{app:proofs}. Write
$\hat q_i=\hat G^{-1}\hat\lambda_i$, $q_i^\circ=(G^\circ)^{-1}\lambda_i^\circ$,
$v_i^*=\operatorname{tr}(\Omega_i^*)/T$ and $v_i=\operatorname{tr}(\Omega_i)/T$.
Both bias comparisons take the form
\[
 -\hat D_{nT}B_{nT}^*+D_{nT}B_{nT}
 =\frac1n\sum_i(\hat A_i^*\hat q_i-A_i^\circ q_i^\circ),
\]
where for $B=C$ and $B=\Psi$, respectively, the matrices $\hat A_i^*$ are
\[
 X_i'M_{\hat F}\Omega^*\hat F/T,\qquad
 (X_i-\hat V_i)'\hat F v_i^*/T.
\]
Obtain $\hat A_i$ by replacing $\Omega^*,v_i^*$ with $\Omega,v_i$,
and $A_i^\circ$ by further replacing $\hat F,\hat V_i$ with $F^\circ,V_i$.
The rotation identity in the proof in Appendix~\ref{app:proofs} justifies the latter representation.

For $C$, Cauchy--Schwarz bounds the covariance replacement by
\[
 \left\|\frac1n\sum_i(\hat A_i^*-\hat A_i)\hat q_i\right\|
 \le \left(\frac1n\sum_i\|\hat A_i^*-\hat A_i\|_F^2\right)^{1/2}
      \left(\frac1n\sum_i\|\hat q_i\|^2\right)^{1/2}=o_P(1)
\]
by Assumption~\ref{bootstrap assu:Omegastar}. For $\Psi$, the bound is
$\{n^{-1}\sum_i(v_i^*-v_i)^2\}^{1/2}
 \{n^{-1}\sum_i\|C_{ii}\|^2\}^{1/2}=o_P(1)$
by Assumption~\ref{bootstrap assu:sigma}. The second factor is $O_P(1)$
because the LS loading formula and fourth moments give
$n^{-1}\sum_i(\|\hat\lambda_i\|^4+\|X_i-\hat V_i\|_F^4/T^2)=O_P(1)$.

For the remaining terms, the LS consistency results of \citet{Bai2009}
give $n^{-1}\sum_i\|\hat q_i-q_i^\circ\|^2=o_P(1)$ by consistency of
the loadings and inverse Gram matrix. Boundedness of $\|\Omega\|_{\rm op}$
and $\max_i v_i$ implies $n^{-1}\sum_i\|\hat A_i\|_F^2=O_P(1)$ and
\begin{align*}
 \frac1n\sum_i\|\hat A_i-A_i^\circ\|_F^2
 &\le O_P(1)\left\{\frac{\|\hat F-F^\circ\|_F^2}{T}
 +\|M_{\hat F}-M_{F^\circ}\|_{\rm op}^2
 +\frac1{nT}\sum_i\|\hat V_i-V_i\|_F^2\right\}\\
 &=o_P(1).
\end{align*}
Cauchy--Schwarz applied to
$\hat A_i(\hat q_i-q_i^\circ)+(\hat A_i-A_i^\circ)q_i^\circ$
and Lemma~\ref{lemma_consistency_of_D} yield
$C_{nT}^*-C_{nT}=o_P(1)$ and $\Psi_{nT}^*-\Psi_{nT}=o_P(1)$.
Proposition~\ref{prop: general bootstrap} and
Assumption~\ref{bootstrap assu:Jstar} now give the same Gaussian
limit as Theorem~\ref{Thm1}. Continuity gives the uniform
lower-orthant approximation.
\end{proof}

\begin{lemma} \label{lemma_consistency_of_D}
    Assume Assumptions \ref{assu:1}--\ref{assu:5} hold. Then,
    \[
        \hat{D}_{nT}- D_{nT} = o_P(1).
    \]
\end{lemma}
The original-data result follows from \citet[Proposition 2, p.~1252]{Bai2009}.

\begin{proof}[Bootstrap counterpart]
Write $\delta^*=\hat\beta^*-\hat\beta$.
Under the maintained original-data assumptions and Assumptions \ref{bootstrap assu:1} and \ref{bootstrap assu:2}, the bootstrap information matrix satisfies
$\hat D_{nT}^\ast-\hat D_{nT}=o_{P^\ast}(1)$ in probability.
To see this, choose an orthogonal Procrustes matrix $Q^\ast$ such
that $T^{-1/2}\|\hat F^\ast-\hat FQ^\ast\|_F=o_{P^\ast}(1)$,
as follows from factor-space consistency above. The loading formula
gives the exact identity
\[
 \hat\lambda_i^\ast-Q^{\ast\prime}\hat\lambda_i
 =\{\hat F^{\ast\prime}\hat F/T-Q^{\ast\prime}\}\hat\lambda_i
  +\hat F^{\ast\prime}\varepsilon_i^\ast/T
  -\hat F^{\ast\prime}X_i\delta^\ast/T.
\]
The first term is mean-square negligible by the Procrustes bound
and $n^{-1}\sum_i\|\hat\lambda_i\|^2=O_P(1)$; the third is
mean-square negligible by coefficient consistency. For the second,
the uniform projection conclusion of Lemma \ref{lemma1} gives
\[
 \frac1n\sum_i\|\hat F^{\ast\prime}\varepsilon_i^\ast/T\|^2
 =\frac1{nT}\sum_i
       \varepsilon_i^{\ast\prime}P_{\hat F^\ast}\varepsilon_i^\ast
 =o_{P^\ast}(1).
\]
Thus $n^{-1}\sum_i
\|\hat\lambda_i^\ast-Q^{\ast\prime}\hat\lambda_i\|^2
=o_{P^\ast}(1)$. The loading Gram eigenvalue bound then implies
$\|P_{\hat\Lambda^\ast}-P_{\hat\Lambda}\|_{\rm op}
=o_{P^\ast}(1)$.
For each coordinate let $\mathcal X_k=(X_{it,k})_{t,i}$.
The information matrices have entries
\[
 (\hat D_{nT}^\ast)_{k\ell}
 =\frac1{nT}\operatorname{tr}\{
 \mathcal X_k'M_{\hat F^\ast}\mathcal X_\ell
                              M_{\hat\Lambda^\ast}\},
\]
and analogously for $\hat D_{nT}$. Consequently,
\[
 \|\hat D_{nT}^\ast-\hat D_{nT}\|_{\rm op}
 \le\frac{C\sum_k\|\mathcal X_k\|_F^2}{nT}
 \{\|P_{\hat F^\ast}-P_{\hat F}\|_{\rm op}
    +\|P_{\hat\Lambda^\ast}-P_{\hat\Lambda}\|_{\rm op}\}
 =o_{P^\ast}(1).
\]
This argument uses the existing uniform projection bound and loading
normal equations; it requires neither a sign-only rotation nor an
assumption of information-matrix consistency.
\end{proof}

\section{Validity of the block wild bootstrap}\label{sup:bw}
\subsection{Verification of the conditions for Theorem~\ref{wild bootstrap consistency}}
We give the bounds used in the proof in Appendix~\ref{app:proofs}. Write
$\hat\Phi=n^{-1}\sum_i\hat\varepsilon_i\hat\varepsilon_i'$,
$\Phi=n^{-1}\sum_i\varepsilon_i\varepsilon_i'$ and
$\delta_i=\hat\varepsilon_i-\varepsilon_i$.
Conditional on the data, including the partition,
$\Omega^*=W_\ell\odot\hat\Phi$ with $w_{ts}=(W_\ell)_{ts}=\I{b(t)=b(s)}$.
By Assumption~\ref{wild bootstrap assu:1}, the bootstrap errors have
mean zero without centring and are independent across individuals.
Within each individual, multiplier independence across blocks gives
\begin{align*}
&\operatorname{Cov}^\ast(\varepsilon_{it}^\ast\varepsilon_{is}^\ast,
          \varepsilon_{i\tau}^\ast\varepsilon_{iv}^\ast)\\
&\quad=
\hat\varepsilon_{it}\hat\varepsilon_{is}
\hat\varepsilon_{i\tau}\hat\varepsilon_{iv}
\left\{w_{t\tau}w_{sv}+w_{tv}w_{s\tau}
       +(\mu_4-3)w_{ts}w_{t\tau}w_{tv}\right\}.
\end{align*}
Across different individuals this covariance is zero. In particular,
\[
\operatorname{Var}^\ast(\varepsilon_{it}^\ast\varepsilon_{is}^\ast)
=\hat\varepsilon_{it}^2\hat\varepsilon_{is}^2
  \{1+(\mu_4-2)w_{ts}\}.
\]

\paragraph{Moment bounds for any selected partition.}
The row bounds in the proof of Lemma~\ref{lemma:block-xi-energy}
give $\sum_i\|\hat\varepsilon_i\|^4=O_P(nT^2)$ and
$\sum_i\|\hat\lambda_i\|^4=O_P(n)$. Thus the average residual
variance is $O_P(1)$. Also,
$\|\Omega^*\|_F^2/T\le\|\hat\Phi\|_F^2/T=O_P(1)$ by
Lemma~\ref{lemma:fourth_moment_residual} and \eqref{eq:Phi_bound}.
This proves Assumption~\ref{bootstrap assu:1}(i)--(ii).
For part (iii), Cauchy--Schwarz and Assumption~\ref{assu:1} give
\[
 \frac1{nT^2}\sum_{i,b}
 \left\|\sum_{t\in\mathcal B_b}X_{it}\hat\varepsilon_{it}\right\|^2
 \le\frac1{nT^2}\sum_i\|X_i\|_F^2\|\hat\varepsilon_i\|^2=O_P(1).
\]
Summing the product variances across independent individuals gives
$T^{-2}E^*\|R^*\|_F^2\le
\max(1,\mu_4-1)\sum_i\|\hat\varepsilon_i\|^4/(nT^2)=O_P(1)$.
The left side of Assumption~\ref{bootstrap assu:2}(i) equals
$(nT)^{-1}\sum_i\|\hat\lambda_i\|^2\|\hat\varepsilon_i\|^2=O_P(1)$
by the same row bounds.

\paragraph{Diagonal variance matching.}
Since $\sigma_{it}^{*2}=\hat\varepsilon_{it}^2$, the left side of
Assumption~\ref{bootstrap assu:sigma} is bounded by
\[
 \frac2n\sum_i\left|\frac1T\sum_t
    (\varepsilon_{it}^2-\sigma_{it}^2)\right|^2
 +2\max_i\frac{(\|\hat\varepsilon_i\|+\|\varepsilon_i\|)^2}{T}
         \frac{\sum_i\|\delta_i\|^2}{nT}.
\]
The first term has expectation $O(T^{-1})$ by
Assumption~\ref{wild bootstrap assu:2}. The fourth moments bound
the maximum by $O_P(\sqrt n)$, and $\sum_i\|\delta_i\|^2=O_P(n+T)$
by the proof of Lemma~\ref{lemma:fourth_moment_residual}. Thus the
second term is $O_P(\sqrt n/T)=o_P(1)$.

\paragraph{Projected covariance and block boundaries.}
Since $\ell=o_P(\sqrt T)$, choose deterministic
$L=o(\sqrt T)$ with $P(\ell\le L)\to1$. On this event every block lies
in at most two adjacent cells of a deterministic grid of width $L$.
The sampling and residual bounds hold uniformly over these lengths.
With $A=\Phi-\Omega$ and $\Omega_\ell=W_\ell\odot\Omega$, decompose
\[
 \Omega^*-\Omega=R+A_\ell+(\Omega_\ell-\Omega),\qquad
 R=W_\ell\odot(\hat\Phi-\Phi),\quad
 A_\ell=W_\ell\odot A.
\]
By Assumption~\ref{assu:3}(iii), $E|A_{ts}|^4\le C/n^2$.
For the $O(T/L)$ adjacent grid unions $I$, Cauchy--Schwarz gives
\[
 E\max_I\|A_{I,I}\|_F^4
 \le\sum_I |I|^2\sum_{t,s\in I}E|A_{ts}|^4\le CTL^3/n^2.
\]
Put $d_L=1+(TL^3/n^2)^{1/4}$, $\mathcal E=(\varepsilon_1,\ldots,\varepsilon_n)$
and $\mathcal D=(\delta_1,\ldots,\delta_n)$. Subscript $b$ selects
the rows in block $b$ and, for a covariance matrix, its columns as well.
Since $\|\Omega\|_{\rm op}=O(1)$, restriction to principal submatrices gives
$\|A_\ell\|_{\rm op}=O_P(d_L)$ and
$\max_b\|\mathcal E_b\|_{\rm op}^2/n=O_P(d_L)$.
Expanding $R$ block by block yields
\[
 \sum_b\|R_b\|_{\rm op}^2
 \le C\left(\max_b\frac{\|\mathcal E_b\|_{\rm op}^2}{n}
             +\frac{\|\mathcal D\|_F^2}{n}\right)
          \frac{\|\mathcal D\|_F^2}{n}=O_P(d_L).
\]
By $\|\hat F-F^0H\|_F^2=O_P(1)$ and the factor fourth moments,
$\max_{|I|\le L}\|\hat F_I\|_F^2/T=O_P((L/T)^{1/2}+T^{-1})$.
Multiplying the preceding bounds gives $\|R\hat F\|_F^2/T=o_P(1)$,
since $d_L=O(T^{1/8})$.

For the sampling term, the lag restriction gives
\[
 \frac{\|A_\ell F^0\|_F^2}{T}
 \le \frac{2L}{T}\sum_{|t-s|<L}|A_{ts}|^2\|F_s^0\|^2.
\]
The upper bound has expectation $O(L^2/n)=o(1)$ by Cauchy--Schwarz
and Assumptions~\ref{assu:2}(i) and \ref{assu:3}(iii).
Also $\|A_\ell(\hat F-F^0H)\|_F^2/T=O_P(d_L^2/T)=o_P(1)$.
Thus, for $G=R$ or $A_\ell$,
\[
 \frac1n\sum_i\|X_i'M_{\hat F}G\hat F/T\|_F^2
 \le\left(\frac1{nT}\sum_i\|X_i\|_F^2\right)
       \frac{\|G\hat F\|_F^2}{T}=o_P(1).
\]
The bound also holds with $I_T$ in place of $M_{\hat F}$.
Since $\|\Omega_\ell\|_{\rm op}\le\|\Omega\|_{\rm op}=O(1)$,
$\|\Omega^*\hat F\|_F/\sqrt T=O_P(1)$, proving
Assumption~\ref{bootstrap assu:1}(iv). This reduces
Assumption~\ref{bootstrap assu:Omegastar} to
\eqref{eq:block-boundary-match}.

If $\ell\to_P\infty$, use Assumption~\ref{wild bootstrap assu:4}
and split $D_\ell=\Omega-\Omega_\ell$ at fixed lag $m$.
By \eqref{eq:block-covariance-tail}, the absolute row sums bound
$\|D_{\ell,>m}\|_{\rm op}$ by $2\sum_{h>m}g_h$
and $\|D_{\ell,\le m}\|_{\rm op}$ by $2\sum_{h\ge0}g_h$.
The nonzero columns of $D_{\ell,\le m}$ have indices in the set $S$ of
periods within $m$ of an internal boundary. Since $|S|\le2m\lfloor(T-1)/\ell\rfloor$,
\[
 \frac1T\sum_{s\in S}\|F_s^0\|^2
 \le\left(\frac{2m}{\ell}\right)^{1/2}
     \left(\frac1T\sum_s\|F_s^0\|^4\right)^{1/2}=o_P(1).
\]
Thus $\|D_{\ell,\le m}F^0\|_F/\sqrt T=o_P(1)$. Letting $m\to\infty$
gives the same bound for $D_\ell$. Since $\|D_\ell\|_{\rm op}=O(1)$, the factor rate then gives
$\|D_\ell\hat F\|_F/\sqrt T=o_P(1)$, proving
\eqref{eq:block-boundary-match} by the projection inequality above.

\begin{lemma}[Block energy and Assumption~\ref{bootstrap assu:quadratic}]
\label{lemma:block-xi-energy}
For the within-individual block wild construction, put
\[
\kappa_{nT}
=\max_{i,b}\sum_{t\in\mathcal B_b}\hat\varepsilon_{it}^{\,2}.
\]
Under Assumptions \ref{assu:1}--\ref{assu:5} and \ref{wild bootstrap assu:1}, with $n/T\to c\in(0,\infty)$, if $\kappa_{nT}/T=o_P(1)$, then
Assumption~\ref{bootstrap assu:quadratic} holds under the original-data
moment and consistency bounds used in the proof below.
\end{lemma}

\begin{proof}
Each $\Omega_i^\ast$ is block diagonal with block
$\hat\varepsilon_{i,\mathcal B_b}
 \hat\varepsilon_{i,\mathcal B_b}^\prime$, so
$\|\Omega_i^\ast\|_{\rm op}\le\kappa_{nT}$ and
$\operatorname{tr}(\Omega_i^\ast)=\|\hat\varepsilon_i\|^2$.
Moreover,
\begin{align*}
\operatorname{Var}^\ast(\|\varepsilon_i^\ast\|^2)
&=(\mu_4-1)\sum_b
                \|\hat\varepsilon_{i,\mathcal B_b}\|^4\\
&\le(\mu_4-1)\kappa_{nT}\|\hat\varepsilon_i\|^2,\\
\operatorname{tr}(\Omega_i^\ast\Omega_j^\ast)
&\le\kappa_{nT}\operatorname{tr}(\Omega_j^\ast).
\end{align*}
Using $\|C_{ij}\|^2\le\|B_i\|_F^2\|\hat\lambda_j\|^2$,
the exact expression in (\ref{eq:quadratic-bias-check}) is bounded by
\[
\mathcal Q_{nT}^\ast
\le
\frac{C\kappa_{nT}}{n^2T^2}
\left(\sum_i\|B_i\|_F^2\right)
\left(\sum_j\|\hat\lambda_j\|^2\|\hat\varepsilon_j\|^2\right),
\]
where $C$ depends only on $\mu_4$.
Since $\|\hat F\|_{\rm op}=\sqrt T$ and
$\|\hat G^{-1}\|_{\rm op}=O_P(1)$, contraction by the estimated
loading annihilator gives
\[
\sum_i\|B_i\|_F^2
\le \frac{O_P(1)}T\sum_i\|X_i-\hat V_i\|_F^2
\le \frac{O_P(1)}T\sum_i\|X_i\|_F^2=O_P(n).
\]
The loading first-order condition and the residual projection
identity give the row-norm bounds
\[
\|\hat\lambda_i\|+
\frac{\|\hat\varepsilon_i\|}{\sqrt T}
\le O_P(1)\|\lambda_i\|
 +\frac{2\|\varepsilon_i\|}{\sqrt T}
 +\frac{2\|X_i\|_F}{\sqrt T}\|\hat\beta-\beta\|.
\]
The constants are uniform in $i$ on events where the factor
Gram matrices and their inverses are bounded.
Taking fourth powers and averaging, the original moment
assumptions and Jensen's inequality imply
\[
\frac1n\sum_i\|\hat\lambda_i\|^4=O_P(1),\qquad
\frac1{nT^2}\sum_i\|\hat\varepsilon_i\|^4=O_P(1).
\]
Consequently Cauchy--Schwarz gives
$\sum_j\|\hat\lambda_j\|^2\|\hat\varepsilon_j\|^2=O_P(nT)$.
Combining the bounds proves
$\mathcal Q_{nT}^\ast=O_P(\kappa_{nT}/T)=o_P(1)$.
No entrywise fourth-moment bound for the estimated factor rows is
used in this argument.
\end{proof}

\paragraph{A sufficient rate for the maximal block energy.}
For each grid cell $\mathcal C$ of width at most $L$,
$E(\sum_{t\in\mathcal C}\varepsilon_{it}^2)^4\le ML^4$. Hence
\[
 P\!\left\{\max_{i,\mathcal C}
 \frac1T\sum_{t\in\mathcal C}\varepsilon_{it}^2>\epsilon\right\}
 \le\frac{CnL^3}{\epsilon^4T^3}=o(1).
\]
This covers every block of length at most $L$ by the two-cell argument.
Use the exact decomposition
\[
 \delta_i=-X_i(\hat\beta-\beta)
 -(\hat F-F^0H)H^{-1}\lambda_i-\hat F(\hat\lambda_i-H^{-1}\lambda_i).
\]
The fourth moments imply
$\max_i(\|\lambda_i\|^2+\|X_i\|_F^2/T)=O_P(\sqrt n)$.
Since $\|H\|_{\rm op}+\|H^{-1}\|_{\rm op}=O_P(1)$,
$\|\hat\beta-\beta\|=O_P((nT)^{-1/2})$ and
$\|\hat F-F^0H\|_F^2+\sum_i\|\hat\lambda_i-H^{-1}\lambda_i\|^2=O_P(1)$,
the three squared block norms divided by $T$ are bounded uniformly by
\[
 O_P(\sqrt n/(nT)),\qquad O_P(\sqrt n/T),\qquad
 O_P(1)\max_{|I|\le L}\|\hat F_I\|_F^2/T,
\]
respectively. All are $o_P(1)$, so $\kappa_{nT}/T=o_P(1)$.

\paragraph{Weighted moments.}
Under Assumptions~\ref{wild bootstrap assu:3}--\ref{wild bootstrap assu:5},
we verify the weighted moment bounds uniformly over
$1\le\ell\le U=\lfloor\sqrt T\rfloor$.
For a matrix $Q$ with $T$ rows and a vector $v\in\mathbb R^T$, define
\[
 h_\ell(Q,v)=T^{-1}\sum_b\|Q_{\mathcal B_b}'v_{\mathcal B_b}\|^2.
\]
We first show that
\begin{equation}\label{eq:block-weight-energy}
 \frac1{n^2}\sum_{i,j}h_\ell(X_i,\hat\varepsilon_j)^2
 +\frac1n\sum_j h_\ell(\hat F,\hat\varepsilon_j)^2=O_P(1).
\end{equation}
For $Q=X_i$ or $F^0$, the bounded rows and
\eqref{eq:weight-linear-form-moment} give
$E(\|Q_{\mathcal B_b}'\varepsilon_{j,\mathcal B_b}\|^8\mid X,F^0,\Lambda)
\le C|\mathcal B_b|^4$. The triangle inequality in $L^4$ gives
$E[h_\ell(Q,\varepsilon_j)^4\mid X,F^0,\Lambda]\le C$, uniformly in $\ell$.
For fixed $\ell$, the oracle expression on the left of
\eqref{eq:block-weight-energy}, with $\hat\varepsilon_j,\hat F$
replaced by $\varepsilon_j,F^0$, is an average over $j$ of conditionally
independent variables with bounded first and second moments.
Chebyshev's inequality and a union bound over $U$ lengths bound the
probability of exceeding a sufficiently large fixed constant by $CU/n=o(1)$.

Put $R_F=\hat F-F^0H$.
For every such $Q$, $h_\ell(Q,\delta_j)\le CU\|\delta_j\|^2/T$.
Since $\sum_j\|\delta_j\|^2=O_P(n)$, the average over $j$ of the squares
of these bounds is $O_P(U^2 n/T^2)=O_P(1)$. Also,
$h_\ell(R_F,\hat\varepsilon_j)\le\|R_F\|_F^2\|\hat\varepsilon_j\|^2/T$.
Here $\|R_F\|_F+\|H\|_{\rm op}=O_P(1)$ and
$\sum_j\|\hat\varepsilon_j\|^4/(nT^2)=O_P(1)$.
These bounds prove \eqref{eq:block-weight-energy}.

For clarity, set $u_{ij}=h_\ell(X_i,\hat\varepsilon_j)$,
$v_j=h_\ell(\hat F,\hat\varepsilon_j)$ and $d_j=\|\hat\varepsilon_j\|^2/T$.
The two expressions in Assumption~\ref{bootstrap assu:2}(ii) equal
$n^{-1}\sum_j v_j$ and $n^{-1}\sum_j\|\hat\lambda_j\|^2v_j$.
Both are bounded in probability by \eqref{eq:block-weight-energy},
Cauchy--Schwarz, and $\sum_j\|\hat\lambda_j\|^4/n=O_P(1)$.
For independent centred multipliers with finite fourth moments,
$E^*\|\sum_b a_b\eta_{jb}\|^4\le C(\sum_b\|a_b\|^2)^2$.
Apply this inequality and Cauchy--Schwarz to the centred products in
Assumption~\ref{bootstrap assu:2}(iii), using independence across $j$.
The three expressions are bounded, respectively, by a constant times
\[
 n^{-2}\sum_{i,j}u_{ij}v_j,\qquad
 n^{-2}\sum_{i,j}u_{ij}d_j,\qquad
 n^{-1}\sum_j v_j^2.
\]
For the middle bound use $\varepsilon_{js}^*=\hat\varepsilon_{js}\eta_{jb(s)}$
and sum over $s$. Equation~\eqref{eq:block-weight-energy} and
$n^{-1}\sum_jd_j^2=O_P(1)$ give the required bounds.

\paragraph{Score covariance and conditional central limit theorem.}
Write $\mathcal X=(X,F^0,\Lambda)$ and $z_{it}=a'Z_{it}$ for a fixed
contrast $a$. By \eqref{eq:oracle-Z-localization} and the design
conditions, $\max_{it}|z_{it}|=O_P(1)$. Condition on $\mathcal X$
where this maximum is bounded by an arbitrarily large fixed $C$.
For deterministic $k\le U$ put
\[
 S^o_{ib}(k)=\sum_{t\in\mathcal B_b(k)}z_{it}\varepsilon_{it},
 \qquad J^o(k)=\frac1{nT}\sum_{i,b}S^o_{ib}(k)^2.
\]
By \eqref{eq:weight-linear-form-moment},
$E[|S^o_{ib}(k)|^4\mid\mathcal X]^{1/2}\le C_1|\mathcal B_b(k)|$.
Minkowski's inequality bounds the conditional $L^2$ norm of
$\sum_b S^o_{ib}(k)^2$ by $C_1T$. Independence across individuals
gives $\operatorname{Var}(J^o(k)\mid\mathcal X)\le C_2/n$.
Since $U/n\to0$, a union bound gives uniform $o_P(1)$ deviations
from the conditional means. At most $T\min(1,h/k)$ pairs at lag $h$
cross a boundary, so
\[
 \left|E[J^o(k)\mid\mathcal X]-\frac1{nT}\sum_i z_i'\Omega_i z_i\right|
 \le 2C^2\sum_{h\ge1}g_h\min(1,h/k)\longrightarrow0
 \qquad(k\to\infty).
\]
Evaluating at $k=\ell$ and using Assumption~\ref{assu:5}(ii)
gives $J^o(\ell)-a'J_{nT}a=o_P(1)$ since $P(\ell\le U)\to1$ and $\ell\to_P\infty$.

For $S_{ib}=\sum_{t\in\mathcal B_b}\hat Z_{it}\hat\varepsilon_{it}$,
the blockwise Cauchy--Schwarz bound in the proof in Appendix~\ref{app:proofs},
\eqref{eq:global-Z-projector-rate} and $\kappa_{nT}/T=o_P(1)$ give
$(nT)^{-1}\sum_{i,b}|a'S_{ib}-S^o_{ib}(\ell)|^2=o_P(1)$.
Polarization therefore yields
$J_{nT}^*=(nT)^{-1}\sum_{i,b}S_{ib}S_{ib}'=J_{nT}+o_P(1)$.
Equivalently, since Lemmas~\ref{lemma:infeasible bootstrap JnT}
and~\ref{lem:original-score-closure} give $\hat J_{nT}-J_{nT}=o_P(1)$,
the omitted cross-block sum satisfies
\[
 \hat J_{nT}-J_{nT}^*
 =\frac1{nT}\sum_i\sum_{\substack{t,s\\b(t)\ne b(s)}}
   \hat Z_{it}\hat Z_{is}'\hat\varepsilon_{it}\hat\varepsilon_{is}=o_P(1).
\]

The conditional score is $(nT)^{-1/2}\sum_{i,b}S_{ib}\eta_{ib}$.
By the maximal block bound in the proof in Appendix~\ref{app:proofs},
$\max_{i,b}\|S_{ib}\|^2/(nT)=o_P(1)$.
Alternatively, this follows from \eqref{eq:no-individual-score-domination}
whenever that condition is available directly.
Thus
\[
 \frac{\sum_{i,b}\|S_{ib}\|^4}{(nT)^2}
 \le \max_{i,b}\frac{\|S_{ib}\|^2}{nT}
       \operatorname{tr}(J_{nT}^*)=o_P(1).
\]
Multiplication by $\mu_4\|(J_{nT}^*)^{-1/2}\|_{\rm op}^4=O_P(1)$
gives an upper bound on the fourth-moment sum of the standardized contributions.
Conditional Lyapunov and Cram\'er--Wold give
Assumption~\ref{bootstrap assu:Jstar}(ii), completing the
verification for Theorem~\ref{bootstrap consistency}.\hfill\qedsymbol

\begin{remark}\label{rem:block-alternative}\normalfont
The same distributional conclusion holds under
Assumptions~\ref{assu:1}--\ref{assu:5},
\ref{wild bootstrap assu:1}, and \ref{wild bootstrap assu:2} and the rate
condition \eqref{eq:block-length-rate}, whenever
\eqref{eq:block-boundary-match}, Assumption~\ref{bootstrap assu:2}(ii)--(iii),
and Assumption~\ref{bootstrap assu:Jstar} can be verified directly at the
chosen block length. The sampling, residual-replacement and multiplier
calculations above establish the remaining conditions of
Theorem~\ref{bootstrap consistency} under these assumptions.

If every $\Omega_i$ is diagonal, we may drop $\ell\to_P\infty$
both here and in Theorem~\ref{wild bootstrap consistency}.
Indeed, for every partition,
\[
 W_\ell\odot\Omega_i=\Omega_i,\qquad
 \sum_{t,s:\,b(t)\ne b(s)} Z_{it}Z_{is}'\Omega_i(t,s)=0.
\]
Thus \eqref{eq:block-boundary-match} holds identically and
the oracle score covariance loses no terms across blocks.
These are the only two steps that use divergence of $\ell$.
The other bounds here and in Section~\ref{sup:variance} require
only $\ell\ge1$ and $\ell=o_P(\sqrt T)$ when $n/T\to c\in(0,\infty)$.
\end{remark}

\subsection{The feasible pilot under AR(1) errors}\label{sup:pilot}
We verify the pilot limit stated in
Section~\ref{subsec:andrews-block-length} for the stationary Gaussian
AR(1) example. First consider the true errors. Their sample means and
sample autocovariances at lags zero and one converge uniformly over $i$
to their population counterparts. Indeed, each uncentered sample lag
product has the form $\varepsilon_i'A\varepsilon_i$, with symmetric
$A$ satisfying $\|A\|_F^2=O(T^{-1})$. Diagonalizing
$\Omega_i^{1/2}A\Omega_i^{1/2}$ shows that the centred fourth moment
is at most $C\|\Omega_i^{1/2}A\Omega_i^{1/2}\|_F^4=O(T^{-2})$,
since $\sup_i\|\Omega_i\|_{\rm op}<\infty$. The sample means on each
of the two lagged subsamples have the same fourth-moment bound, and a
union bound uses $n/T^2\to0$. This also handles demeaning for the intercept.

To pass to the fitted residuals, put $P_F=I_T-M_F$ and write
\[
 \hat\varepsilon_i-\varepsilon_i=M_{\hat F}F^0\lambda_i
   -P_{\hat F}\varepsilon_i-M_{\hat F}X_i(\hat\beta-\beta).
\]
The LS rates give $\|P_{\hat F}-P_{F^0}\|_{\rm op}=O_P(T^{-1/2})$.
Conditional on the design, the Gaussian moments along each of the $r$
orthonormal columns spanning $F^0$ are uniformly bounded, so that
$\max_i\|P_{F^0}\varepsilon_i\|=O_P(n^{1/8})$ by the eighth-moment
bound. Also $\max_i\|\varepsilon_i\|/\sqrt T=O_P(n^{1/8})$.
The preceding identity and the bounded design now give
$\max_i\|\hat\varepsilon_i-\varepsilon_i\|=O_P(n^{1/8})$.
By Cauchy--Schwarz the largest change in either sample lag product is
$O_P(n^{1/4}/\sqrt T)=o_P(1)$, and the largest change in either sample
mean is $O_P(n^{1/8}/\sqrt T)=o_P(1)$. The population lag-zero variances
are bounded away from zero. Hence all fitted AR slopes converge uniformly
to $\rho$, the stationarity constraint is inactive with probability tending
to one, and the fitted innovation variances are uniformly bounded away
from zero with probability tending to one. Equation~\eqref{eq:andrews-alpha1}
is a weighted average of $4\hat\rho_i^2/(1-\hat\rho_i^2)^2$ with
nonnegative weights. Uniform convergence of the slopes gives
$\widehat\alpha(1)\to_P4\rho^2/(1-\rho^2)^2$. For $\rho=0$,
\eqref{eq:andrews-block-length} gives
$1\le\hat\ell\le1+1.1447\{T\widehat\alpha(1)\}^{1/3}=o_P(T^{1/3})$.
The diagonal case in Remark~\ref{rem:block-alternative} therefore
applies even if $\hat\ell$ does not diverge.

\subsection{A residual covariance bound}
\begin{lemma}\label{lemma:fourth_moment_residual}
Under Assumptions \ref{assu:1}--\ref{assu:5}, with
$n/T\to c\in(0,\infty)$,
\[
\frac{1}{n^2T}
\sum_{t=1}^T\sum_{s=1}^T
\sum_{i=1}^n\sum_{j=1}^n
\left(
\hat{\varepsilon}_{it}\hat{\varepsilon}_{is}
\hat{\varepsilon}_{jt}\hat{\varepsilon}_{js}
-
\varepsilon_{it}\varepsilon_{is}
\varepsilon_{jt}\varepsilon_{js}
\right)
=
o_P(1).
\]
\end{lemma}

\begin{proof}
With $\hat\Phi$ and $\Phi$ as above, the left side equals
$T^{-1}(\|\hat\Phi\|_F^2-\|\Phi\|_F^2)$. By the reverse triangle
inequality it suffices to show
\begin{align}
 T^{-1}\|\Phi\|_F^2&=O_P(1),\label{eq:Phi_bound}\\
 T^{-1}\|\hat\Phi-\Phi\|_F^2&=o_P(1).\label{eq:Phi_diff}
\end{align}
For \eqref{eq:Phi_bound}, expand $E\|\Phi\|_F^2$ over $i,j$.
Cross-sectional independence gives
$E(\varepsilon_i'\varepsilon_j)^2=\operatorname{tr}(\Omega_i\Omega_j)
\le CT$ for $i\ne j$, by Assumption \ref{assu:3}(ii).
The diagonal terms satisfy $E\|\varepsilon_i\|^4\le CT^2$.
Thus $E\|\Phi\|_F^2/T\le C(1+T/n)$.

For \eqref{eq:Phi_diff}, write
$n(\hat\Phi-\Phi)=\mathcal D\mathcal E'+\mathcal E\mathcal D'
+\mathcal D\mathcal D'$ with the matrices defined above. Thus
\[
 T^{-1}\|\hat\Phi-\Phi\|_F^2
 \le \frac6{n^2T}\|\mathcal D\mathcal E'\|_F^2
    +\frac3{n^2T}\|\mathcal D\mathcal D'\|_F^2=P_1+P_2.
\]
The residual decomposition, $\|\hat F\|_{\rm op}^2=T$ and the LS rates give
\begin{align*}
\|\mathcal D\|_F^2
&\le 3\|\hat\beta-\beta\|^2\sum_i\|X_i\|_F^2
 +3\|\hat F-F^0H\|_F^2\|H^{-1}\|_{\rm op}^2\sum_i\|\lambda_i\|^2\\
&\quad +3T\sum_i\|\hat\lambda_i-H^{-1}\lambda_i\|^2
 =O_P(n+T).
\end{align*}
By \eqref{eq:Phi_bound},
$\|\mathcal E\|_{\rm op}^2=n\|\Phi\|_{\rm op}=O_P(n\sqrt T)$.
When $n/T\to c\in(0,\infty)$, matrix Cauchy--Schwarz gives
\[
P_1\le\frac{6\|\mathcal D\|_F^2\|\mathcal E\|_{\rm op}^2}{n^2T}
=O_P(T^{-1/2}),\qquad
P_2\le\frac{3\|\mathcal D\|_F^4}{n^2T}=O_P(T^{-1}).
\]
This proves \eqref{eq:Phi_diff} and the lemma.
\end{proof}

\subsection{The Gaussian designs and the case of zero persistence}
\label{sup:gaussian}
DGPs~1 and~2 have unbounded design rows. We verify the conditions
of Remark~\ref{rem:block-alternative} for the feasible length
$\ell=\hat\ell$, with $n/T\to c\in(0,\infty)$ and multipliers
satisfying Assumption~\ref{wild bootstrap assu:1}.
Condition throughout on the variance sequence with
$1/2\le\sigma_i^2\le3/2$ and $\bar\sigma_n^2\to1$, an event of
probability one. This conditioning matters because with permanent
random scales the unconditional covariance of $\varepsilon_{it}^2$
and $\varepsilon_{i,t+h}^2$ tends to $\operatorname{Var}(\sigma_i^2)$.

Sections~\ref{sup:deriv}, \ref{sup:gpy-conditions} and~\ref{sup:gpy-jackknife}
verify Assumptions~\ref{assu:1}--\ref{assu:5} and the required
limits, including $\Psi_{nT}=o_P(1)$ conditional on the variances. The Gaussian moment formulas in
Section~\ref{sup:both} give Assumptions~\ref{wild bootstrap assu:2},
\ref{wild bootstrap assu:4} and~\ref{wild bootstrap assu:5}.
Write $\mathcal X=(X,F^0,\Lambda)$ and, as in Section~\ref{sup:deriv},
$F=F^0$. The error persistence is now denoted by $\theta$.

\paragraph{Feasible block length.}
Gaussian tails and the regressor equation give
$\max_{i,t}|X_{it}|=O_P(\log T)$ and
$\max_i(\|\lambda_i\|+\|P_F\varepsilon_i\|)=O_P(\sqrt{\log T})$.
For the second bound, condition on $\mathcal X$ and use the fixed
rank of $P_F$ and the uniform bound on $\|\Omega_i\|_{\rm op}$.
The uniform lag-zero bound in Section~\ref{sup:pilot} gives
$\max_i\|\varepsilon_i\|=O_P(\sqrt T)$. Applying the LS rates to
the residual decomposition there yields
\begin{align*}
 \max_i\|\delta_i\|
 &\le \|M_{\hat F}F\|_{\rm op}\max_i\|\lambda_i\|
     +\max_i\|P_F\varepsilon_i\|\\
 &\quad+\|P_{\hat F}-P_F\|_{\rm op}\max_i\|\varepsilon_i\|
     +\|\hat\beta-\beta\|\max_i\|X_i\|
 =O_P(\sqrt{\log T}).
\end{align*}
Replacing the errors by residuals changes the sample means and the
lag-zero and lag-one products by $O_P(\sqrt{\log T/T})$ uniformly
over $i$. Thus Section~\ref{sup:pilot} gives
$\widehat\alpha(1)\to_P\alpha_\theta=4\theta^2/(1-\theta^2)^2$ and
$\hat\ell/T^{1/3}\to_P1.1447\alpha_\theta^{1/3}$.
For $\theta>0$ this limit is positive. At $\theta=0$,
$\hat\ell=o_P(T^{1/3})$ and $\Omega_i=\sigma_i^2 I_T$.
In either case $P(\hat\ell\le L)\to1$ for $L=\lfloor T^{5/12}\rfloor$.
The proof of \eqref{eq:block-boundary-match} in
Section~\ref{sup:bw} uses only the factor rate, the factor fourth
moments and the covariance envelope for $\theta>0$. At $\theta=0$
the difference in \eqref{eq:block-boundary-match} is zero.

\paragraph{Weighted moments.}
For $Q=X_i$ or $F$ and $1\le k\le L$,
\eqref{eq:weight-linear-form-moment} and Minkowski's inequality give
\[
 \|h_k(Q,\varepsilon_j)\|_{L^4\mid\mathcal X}
 \le \frac CT\sum_b\|Q_{\mathcal B_b(k)}\|_F^2
 =C\|Q\|_F^2/T .
\]
Consequently the conditional $L^2$ norm of
$n^{-1}\sum_i h_k(X_i,\varepsilon_j)^2+h_k(F,\varepsilon_j)^2$
is bounded by
$C\{n^{-1}\sum_i\|X_i\|^4+\|F\|_F^4\}/T^2=O_P(1)$,
uniformly in $j,k$. Conditional independence across $j$, Chebyshev's
inequality and a union bound over $k$ give a conditional probability
of order $O_P(L/n)$ for any fixed positive deviation of the averages
over $j$ from their conditional means. Also, uniformly over $i,j,k$,
\[
 h_k(Q,\delta_j)
 \le \frac LT\max_t\|Q_{t\cdot}\|^2\|\delta_j\|^2
 =O_P(L\log^3 T/T)=o_P(1).
\]
The bound for $h_k(\hat F-FH,\hat\varepsilon_j)$ in
Section~\ref{sup:bw} is unchanged. This proves
\eqref{eq:block-weight-energy} and hence
Assumption~\ref{bootstrap assu:2}(ii)--(iii).

\paragraph{Score covariance and conditional central limit theorem.}
Since $Z=M_F(\mathbf 1_T\mathbf 1_n'+\Xi)M_\Lambda$, each entry
of the projected innovation is conditionally Gaussian given
$(F,\Lambda)$ with variance at most one. The projected constant
has maximum entry $O_P(1)$ since the sample means of the factors
and loadings are $O_P(T^{-1/2})$ and $O_P(n^{-1/2})$, respectively,
and their largest norms are $O_P(\sqrt{\log T})$. Thus
$\max_{it}|Z_{it}|=O_P(\sqrt{\log T})$.
For the scalar score, the same moment bound as above gives
\[
 \operatorname{Var}\{J^o(k)\mid\mathcal X\}
 \le\frac C{n^2T^2}\sum_i\|Z_i\|^4=O_P(1/n)
\]
by \eqref{eq:true-score-design-bounds}. The union bound over $k\le L$
therefore still applies. For $\theta>0$ the omitted covariances at
$k=\hat\ell$ contribute at most
$O_P(\log T)\sum_{h\ge1}\theta^h\min(1,h/\hat\ell)
=O_P(T^{-1/3}\log T)=o_P(1)$. At $\theta=0$ they vanish.
The blockwise Cauchy--Schwarz bound in the proof of
Theorem~\ref{wild bootstrap consistency} gives
\[
 \frac1{nT}\sum_{i,b}|S_{ib}-S_{ib}^o(\hat\ell)|^2
 =O_P(\kappa_{nT}/T+\hat\ell\log T/T)=o_P(1).
\]
Here the bound $\kappa_{nT}=o_P(T)$ in Section~\ref{sup:bw}
uses only fourth moments of the design. Since
$\max_{it}|\varepsilon_{it}|=O_P(\sqrt{\log T})$, the largest
squared oracle block sum is $O_P(L^2\log^2 T)=o_P(nT)$.
The last display implies $\max_{i,b}|S_{ib}|^2=o_P(nT)$ as well. The covariance comparison and conditional Lyapunov
argument in Section~\ref{sup:bw} now give
Assumption~\ref{bootstrap assu:Jstar}.

Remark~\ref{rem:block-alternative},
Proposition~\ref{prop:variance-reduction} and
Theorem~\ref{Hypothesis testing} therefore justify both unstudentized
and studentized inference for DGPs~1 and~2, including $\theta=0$.
The limits are the same for almost every variance sequence, so the
conclusions also hold when averaging over the variance draws.

\section{Studentization and cluster variance estimation}\label{sup:variance}
\subsection{The covariance of the original scores}
Re-estimating the factors and loadings changes both the residuals
and the projected regressors. We therefore bound the mean square
of the individual score errors. An aggregate score bound such as
\citet[Proposition~4.1]{BaiLiao2017} allows these errors to cancel.
For related variance calculations, see \citet[Proposition~2 and
Remark~8]{Bai2009} on uncorrelated errors and HAC estimation
\citep{NeweyWest1987}, \citet[Lemma~3.1]{GoncalvesKaffo2015}
on dynamic panels and \citet[Lemma~A.4(i)]{ConleyEtAl2023} on
spatial HAC estimation after refitting the slope.

\begin{lemma}\label{lemma:infeasible bootstrap JnT}
    Under Assumptions \ref{assu:1}--\ref{assu:5},
    \begin{align*}
        \frac{1}{nT}\sum_{i=1}^n \sum_{t=1}^T \sum_{s=1}^T \varepsilon_{it}\varepsilon_{is}Z_{it}Z_{is}^\prime - J_{nT} = o_P(1).
    \end{align*}
\end{lemma}

\begin{proof}
By polarization, it suffices to consider a fixed $a\in\mathbb R^{d_\beta}$.
Write $X_i,Z_i$ for the corresponding linear combinations of columns.
The scalar difference is $W_1+W_2$, where
\[
 W_1=\frac1{nT}\sum_i\{(Z_i'\varepsilon_i)^2-Z_i'\Omega_i Z_i\},
 \qquad
 W_2=\frac1{nT}\sum_i Z_i'\Omega_i Z_i-a'J_{nT}a=o_P(1)
\]
by Assumption~\ref{assu:5}(ii). For $W_1$, we localize to avoid
assuming fourth moments of the projected regressors. Write $F=F^0$,
$X=(X_1,\ldots,X_n)$, $V=X\Lambda/n$, $\alpha_i=Q_F^{-1}F'X_i/T$
and $A=Q_F^{-1}F'V/T$. Then
\begin{equation}
 Z_i=X_i-F\alpha_i-(V-FA)G^{-1}\lambda_i.
 \label{eq:oracle-Z-localization}
\end{equation}
Assumption~\ref{assu:4} permits conditioning on the full design
$(X,F,\Lambda)$. For $x_i=\|X_i\|/\sqrt T$ and $C\ge1$, let
$\mathcal D_C$ be the event
\[
 \max\left\{\|Q_F^{-1}\|,\|G^{-1}\|,\|F\|_F^2/T,
 n^{-1}\sum_i\|\lambda_i\|^4,n^{-1}\sum_i x_i^4\right\}\le C .
\]
By Assumptions~\ref{assu:1}--\ref{assu:2},
$\lim_{C\to\infty}\limsup_{n,T\to\infty}P(\mathcal D_C^c)=0$.
On $\mathcal D_C$, $\|V\|_F^2/T$, $\|A\|$ and
$n^{-1}\sum_i\|\alpha_i\|^4$ are bounded in terms of $C$ alone since
\[
 \|V\|_F^2/T\le
 \left(\frac1n\sum_i\|\lambda_i\|^2\right)
 \left(\frac1n\sum_i x_i^2\right),\qquad
 \|\alpha_i\|\le\|Q_F^{-1}\|
                  (\|F\|_F/\sqrt T)x_i.
\]
Form $Z_i^{C,K}$ by setting $\alpha_i$ and $\lambda_i$ in
\eqref{eq:oracle-Z-localization} individually to zero when their norms
exceed $K$, and setting the whole expression to zero off $\mathcal D_C$.
Since $\|V_{t\cdot}\|^4\mathbf1\{\mathcal D_C\}
\le C^2 n^{-1}\sum_j|X_{jt}|^4$, the bounds above and the design
moments give $\sup_{i,t}E|Z_{it}^{C,K}|^4\le C_{C,K}<\infty$.
Let $W_1^{C,K}$ be $W_1$ with $Z_i^{C,K}$ in place of $Z_i$.
By independence, H\"older's inequality and
Assumption~\ref{assu:3}(ii),(iv),
\[
 E|W_1^{C,K}|^2
 \le\frac{C_{C,K}}{n^2T^2}
       \sum_i\sum_{t,s,u,v}
       |\operatorname{Cov}(\varepsilon_{it}\varepsilon_{is},
                           \varepsilon_{iu}\varepsilon_{iv})|
 =O(n^{-1}).
\]

On $\mathcal D_C$, the fourth-moment bounds above give, for a constant
$C_C$ depending only on $C$,
\begin{align*}
 \delta_{C,K}&:=\frac1{nT}\sum_i\|Z_i-Z_i^{C,K}\|^2\\
 &\le\frac{C_C}{n}\sum_i\big\{
   \|\alpha_i\|^2\mathbf1\{\|\alpha_i\|>K\}
  +\|\lambda_i\|^2\mathbf1\{\|\lambda_i\|>K\}\big\}
 \le C_C/K^2.
\end{align*}
The uniform bound on $\|\Omega_i\|_{\rm op}$ implies
\[
 E\left[\left.
 \frac1{nT}\sum_i
       \{(Z_i-Z_i^{C,K})'\varepsilon_i\}^2
       \,\right|\,X,F,\Lambda\right]
 \le M\delta_{C,K}.
\]
On $\mathcal D_C$ the corresponding bound for the original
squared scores is $M(nT)^{-1}\sum_i\|Z_i\|^2\le C_C$.
Conditional Cauchy--Schwarz applied to the difference of squares
and its conditional mean therefore gives
$E(|W_1-W_1^{C,K}|\mid X,F,\Lambda)\le C_C/K$ there for $K\ge1$.
The variance bound at fixed $C,K$, followed by $K\to\infty$
and then $C\to\infty$, proves $W_1=o_P(1)$.
\end{proof}

\subsection{Approximating the individual scores}
For the scores $U_i,\hat U_i$ of Section~\ref{subsec:block-studentization},
write $\Delta\beta=\hat\beta-\beta$, $E_F=\hat F-F^0H$ and
$\Delta\lambda_i=\hat\lambda_i-H^{-1}\lambda_i$ for an invertible
alignment $H$. In the residual identity
\[
 \hat\varepsilon_i-\varepsilon_i=-X_i\Delta\beta-E_FH^{-1}\lambda_i
                                  -\hat F\Delta\lambda_i,
\]
the loading error drops out of the score because $\hat Z_i'\hat F=0$.
Thus
\begin{equation}\label{eq:exact-fitted-score-difference}
\begin{split}
\hat U_i-U_i
={}&\frac{(\hat Z_i-Z_i)^\prime\varepsilon_i}{\sqrt T}
 -\frac{\hat Z_i^\prime X_i\Delta\beta}{\sqrt T}\\
 &-\frac{\hat Z_i^\prime E_FH^{-1}\lambda_i}{\sqrt T}.
\end{split}
\end{equation}
The middle term has mean square bounded by
\[
 T\|\Delta\beta\|^2\frac1n\sum_i
 \frac{\|\hat Z_i\|_F^2}{T}\frac{\|X_i\|_F^2}{T}=O_P(n^{-1})
\]
by the slope rate and Cauchy--Schwarz. Indeed,
$\sum_i(\|X_i\|_F^4+\|\hat Z_i\|_F^4)=O_P(nT^2)$ by
Assumption~\ref{assu:1}, \eqref{eq:global-Z-projector-rate}
and \eqref{eq:true-score-design-bounds} below, since
$\sum_i\|\hat Z_i-Z_i\|_F^4\le(\sum_i\|\hat Z_i-Z_i\|_F^2)^2$.

Lemmas~\ref{lem:factor-score-bound} and~\ref{lem:original-score-closure}
control the last and first terms in mean square, supplementing the
bounds in \citet[Lemmas~A.3(iii), A.4(i) and A.10]{Bai2009}.
Lemma~\ref{lem:bootstrap-score-closure} gives the bootstrap analogue.

\begin{lemma}[A mean-square bound for the fitted-factor contribution]
\label{lem:factor-score-bound}
Let $\mathcal E=(\varepsilon_1,\ldots,\varepsilon_n)$,
$Q_F=F^{0\prime}F^0/T$, and $G=\Lambda'\Lambda/n$.
Let Assumptions~\ref{assu:1}--\ref{assu:5} hold with
$n/T\to c\in(0,\infty)$. Define
\[
 H=Q_F^{-1}F^{0\prime}\hat F/T,\qquad
 R_0=M_{F^0}\hat F=\hat F-F^0H.
\]
Then
\begin{equation}
 \frac1{nT}\sum_i
 \big\|\hat Z_i'(\hat F-F^0H)H^{-1}\lambda_i\big\|^2
 =o_P(1).
 \label{eq:factor-score-bound}
\end{equation}
The nonzero factor eigenvalues need not be distinct.
\end{lemma}

\begin{proof}
Let $H_B=G(F^{0\prime}\hat F/T)\Gamma_{nT}^{-1}$ denote the
rotation in \citet{Bai2009}. His Theorem~3, Proposition~A.1(ii)
and Lemma~A.10(i) give, respectively,
\[
 \|\hat\beta-\beta\|=O_P((nT)^{-1/2}),\quad
 \|\hat F-F^0H_B\|_F=O_P(1),\quad
 \sum_i\|\hat\lambda_i-H_B^{-1}\lambda_i\|^2=O_P(1).
\]
Projection gives $\|R_0\|_F\le\|\hat F-F^0H_B\|_F=O_P(1)$ and
\[
 H'Q_FH=I_r-R_0'R_0/T,\qquad
 H-H_B=Q_F^{-1}F^{0\prime}(\hat F-F^0H_B)/T=O_P(T^{-1/2}).
\]
Thus $H,H^{-1}$ and $H_B^{-1}$ are bounded in probability, and
$\sum_i\|(H^{-1}-H_B^{-1})\lambda_i\|^2=O_P(n/T)=O_P(1)$.
The same loading bound therefore holds with $H$ in place of $H_B$.
Assumption~\ref{assu:4} permits conditioning on the joint design.

The slope rate gives $\|D\|_F=O_P(1)$ for
$D=(X_1\Delta\beta,\ldots,X_n\Delta\beta)$. The factor and loading
rates give
\begin{equation}
 \frac1{nT}\sum_i\|\hat Z_i-Z_i\|_F^2=O_P(n^{-1}).
 \label{eq:global-Z-projector-rate}
\end{equation}
Indeed, for each regressor matrix $X$, apply the triangle inequality
to $\hat Z=M_{\hat F}XM_{\hat\Lambda}$ and $Z=M_{F^0}XM_\Lambda$,
using $\|X\|_F^2=O_P(nT)$ and operator-norm errors $O_P(n^{-1/2})$
for both projectors. We next show that
\begin{equation}
 R_0H^{-1}=L+R_F,\qquad
 L=M_{F^0}\mathcal E\Lambda G^{-1}/n,
 \qquad \|R_F\|_F=o_P(1).
 \label{eq:factor-first-order-for-score}
\end{equation}
By independence and Assumption~\ref{assu:3}(i)--(ii),
\[
 E\left\|\frac{\mathcal E\mathcal E'}{nT}\right\|_F^2
 =\frac{\sum_i E\|\varepsilon_i\|^4+
 \sum_{i\ne j}\operatorname{tr}(\Omega_i\Omega_j)}{n^2T^2}
 \le C(n^{-1}+T^{-1}).
\]
Also, for $\bar\Omega=n^{-1}\sum_i\Omega_i$,
\[
 \left\|\frac{\bar\Omega F^0}{T}\right\|_F=O_P(T^{-1/2}),
 \qquad
 \left\|\frac1{nT}\sum_i
       (\varepsilon_i\varepsilon_i'-\Omega_i)F^0\right\|_F
       =O_P(n^{-1/2}).
\]
The second bound follows by expanding the squared norm and using
exogeneity, $|E(F_s^{0\prime}F_u^0)|\le C$ and the repeated-index
terms in the first absolute covariance sum of
Assumption~\ref{assu:3}(iv). Since $\hat F=F^0H+R_0$, these
bounds give $\|\mathcal E\mathcal E'\hat F/(nT)\|_F=o_P(1)$.

Project the principal-components equation by $M_{F^0}$. Terms involving
$D$ are negligible since
\[
 \|D\Lambda/n\|_F=O_P(n^{-1/2}),\qquad
 \frac{\|\mathcal E\|_{\rm op}\|D\|_F\|\hat F\|_{\rm op}}
      {nT}=O_P(n^{-1/2}),
\]
where the latter bound uses $\|\mathcal E\|_{\rm op}\le
\|\mathcal E\|_F=O_P(\sqrt{nT})$.
Consequently,
\[
 R_0\Gamma_{nT}
   =M_{F^0}\mathcal E\Lambda Q_FH/n+o_P(1).
\]
The sample covariance matrix is within $o_P(1)$ of
$F^0GF^{0\prime}/T$ in operator norm, so its leading $r$ eigenvalues
stay bounded away from zero and $H\Gamma_{nT}-GQ_FH=o_P(1)$.
Thus $Q_FH\Gamma_{nT}^{-1}H^{-1}=G^{-1}+o_P(1)$.
Since independence across individuals and from the loadings gives
$\|\mathcal E\Lambda/n\|_F=O_P(\sqrt{T/n})=O_P(1)$,
\eqref{eq:factor-first-order-for-score} follows.

The original moment bounds imply
\begin{equation}
 \frac1n\sum_i\frac{\|Z_i\|_F^4}{T^2}=O_P(1),\qquad
 \frac1n\sum_i\|\lambda_i\|^2\frac{\|Z_i\|_F^2}{T}=O_P(1),
 \qquad \max_i\|\lambda_i\|^2=O_P(\sqrt n).
 \label{eq:true-score-design-bounds}
\end{equation}
Indeed, $\|Z_i\|_F/\sqrt T\le x_i+\|G^{-1}\|\|\lambda_i\|
n^{-1}\sum_j\|\lambda_j\|x_j$ for $x_i=\|X_i\|_F/\sqrt T$.
Apply Cauchy--Schwarz using $n^{-1}\sum_i(x_i^4+\|\lambda_i\|^4)=O_P(1)$.

Since $Z_i'F^0=0$ and $\sum_j a_{ij}^2=na_{ii}$,
\[
 E\left(\left\|T^{-1/2}Z_i'L\lambda_i\right\|^2
       \mid X,F^0,\Lambda\right)
 \le \frac{C a_{ii}}n\frac{\|Z_i\|_F^2}{T}.
\]
Averaging gives $o_P(1)$ by $a_{ii}\le\|G^{-1}\|\|\lambda_i\|^2$
and \eqref{eq:true-score-design-bounds}. Replacing $Z_i$ by
$\hat Z_i$ in this term costs at most
\[
 \|L\|_F^2\max_i\|\lambda_i\|^2
       \frac1{nT}\sum_i\|\hat Z_i-Z_i\|_F^2
       =O_P(n^{-1/2})=o_P(1).
\]
The same bounds give $(nT)^{-1}\sum_i
\|\lambda_i\|^2\|\hat Z_i\|_F^2=O_P(1)$ by
$\|\hat Z_i\|_F^2\le2(\|Z_i\|_F^2+\|\hat Z_i-Z_i\|_F^2)$.
Hence the $R_F$ term contributes $o_P(1)$ in mean square, proving
\eqref{eq:factor-score-bound}.
\end{proof}

\begin{lemma}[Original fitted-cluster-score approximation]
\label{lem:original-score-closure}
Under the conditions of Lemma~\ref{lem:factor-score-bound},
\begin{equation}
 \frac1{nT}\sum_i
   \|(\hat Z_i-Z_i)'\varepsilon_i\|^2=o_P(1),
 \qquad
 \frac1n\sum_i\|\hat U_i-U_i\|^2=o_P(1).
 \label{eq:original-score-closure}
\end{equation}
Thus original-data feasibility of the cluster covariance estimator
does not require a separate fitted-score assumption.
\end{lemma}

\begin{proof}
Take one $T\times n$ regressor matrix $X$ with columns $X_j$.
Write $F=F^0$, $P_F=I-M_F$, $P_\Lambda=I-M_\Lambda$,
$W=XM_\Lambda$ and $V=X\Lambda/n$. We can restrict attention to
events of arbitrarily high probability on which $\|Q_F^{-1}\|$
and $\|G^{-1}\|$ are bounded.

\emph{Averaged fourth-order bounds.} We first establish
\begin{align}
 A&=\frac1{nT^2}\sum_i\|F'\varepsilon_i\|^4=O_P(1),
 \label{eq:score-moment-A}\\
 B&=\frac1{n^2T^2}\sum_{i,j}
       \|F'\varepsilon_i\|^2|X_j'\varepsilon_i|^2=O_P(1),
 \label{eq:score-moment-B}\\
 C&=\frac1{nT^2}\sum_i
       \|F'\varepsilon_i\|^2\|\varepsilon_i\|^2=O_P(1).
 \label{eq:score-moment-C}
\end{align}
By exogeneity, we can separate design and error moments and use
\[
 E(\varepsilon_{it}\varepsilon_{is}
   \varepsilon_{iu}\varepsilon_{iv})
 =\operatorname{Cov}(\varepsilon_{it}\varepsilon_{is},
                     \varepsilon_{iu}\varepsilon_{iv})
  +\Omega_i(t,s)\Omega_i(u,v).
\]
H\"older's inequality bounds the design moments. The absolute
covariance sum averaged over $i$ is $O(T^2)$ by
Assumption~\ref{assu:3}(iv), including the subset with $u=v$
in \eqref{eq:score-moment-C}. The covariance products have the same
bound since $\sum_{t,s}|\Omega_i(t,s)|\le MT$. Thus all three
expectations are bounded and Markov's inequality applies.

\emph{The two projector expansions.}
The factor expansion in Lemma \ref{lem:factor-score-bound} gives
\begin{equation}
 P_{\hat F}-P_F
  =LQ_F^{-1}F'/T+FQ_F^{-1}L'/T+R_P,
 \quad L=M_F\mathcal E\Lambda G^{-1}/n,
 \quad \|R_P\|_{\rm op}=o_P(T^{-1/2}).
 \label{eq:factor-projector-score}
\end{equation}
Indeed, $\hat FH^{-1}=F+D_F$ with $F'D_F=0$ and $D_F=L+o_P(1)$
in Frobenius norm. In $(F+D_F)(TQ_F+D_F'D_F)^{-1}(F+D_F)'$,
quadratic terms are $O_P(T^{-1})$ in operator norm and substituting
$L$ in the linear terms costs $o_P(T^{-1/2})$.

The corresponding loading-space expansion is
\begin{equation}
 \begin{gathered}
 P_{\hat\Lambda}-P_\Lambda
  =KG^{-1}\Lambda'/n+\Lambda G^{-1}K'/n+R_Q,\\
 K=M_\Lambda\mathcal E'FQ_F^{-1}/T,
 \qquad \|R_Q\|_{\rm op}=o_P(n^{-1/2}).
 \end{gathered}
 \label{eq:loading-projector-score}
\end{equation}
Using $R_0$ and $D$ from Lemma~\ref{lem:factor-score-bound},
the loading equation gives
\[
 \hat\Lambda
  =\Lambda Q_FH+\mathcal E'FH/T
                  +\mathcal E'R_0/T-D'\hat F/T.
\]
The proof of Lemma \ref{lem:factor-score-bound} gives
$\|\mathcal E\|_{\rm op}=O_P((nT)^{1/2}
(n^{-1/2}+T^{-1/2})^{1/2})=o_P(T)$.
Consequently, $\|\mathcal E'R_0/T\|_F=o_P(1)$ and
$\|D'\hat F/T\|_F=O_P(T^{-1/2})$.
Also $\|\mathcal E'F/T\|_F=O_P(\sqrt{n/T})=O_P(1)$ and
$n^{-1}\Lambda'\mathcal E'F/T=O_P((nT)^{-1/2})$.
Thus, with $B_\Lambda=G^{-1}\Lambda'\hat\Lambda/n$,
$B_\Lambda-Q_FH=o_P(1)$, and
\[
 M_\Lambda\hat\Lambda B_\Lambda^{-1}=K+o_P(1)
 \quad\text{in Frobenius norm}.
\]
Since $\hat\Lambda B_\Lambda^{-1}=\Lambda+
M_\Lambda\hat\Lambda B_\Lambda^{-1}$ and $\|K\|_F=O_P(1)$,
the same expansion proves \eqref{eq:loading-projector-score},
again allowing repeated eigenvalues.

\emph{Factor-projector replacement.}
Decompose
\begin{equation}
 \hat Z-Z
  =-(P_{\hat F}-P_F)W
    -M_{\hat F}X(P_{\hat\Lambda}-P_\Lambda).
 \label{eq:Z-two-projectors}
\end{equation}
The term in \eqref{eq:factor-projector-score} involving
$F'\varepsilon_i$ contributes at most a constant times
\[
 \|L\|_F^2\frac1{nT^3}
          \sum_i\|W_i\|^2\|F'\varepsilon_i\|^2=o_P(1).
\]
Indeed, $\|L\|_F=O_P(1)$, and conditional on the design the sum
divided by $nT^3$ has expectation bounded by
$C\|F\|_F^2(n^{-1}\sum_i\|W_i\|^2)/T^3=O_P(T^{-1})$.
For the other linear term, condition on the design and use
cross-sectional independence to obtain
\[
 E(\|L'\varepsilon_i\|^2\mid X,F,\Lambda)
 \le C\|G^{-1}\|^2
 \left\{\frac Tn\frac1n\sum_j\|\lambda_j\|^2
                   +\frac{T^2}{n^2}\|\lambda_i\|^2\right\}.
\]
Here $E\|\varepsilon_i\|^4\le CT^2$ handles $j=i$ and the covariance
operator bound handles $j\ne i$. The mean square is $O_P(T^{-1})$ since
$n^{-1}\sum_i(\|W_i\|^2/T)(1+\|\lambda_i\|^2)=O_P(1)$.
The $R_P$ contribution is $o_P(1)$ by
$(nT^2)^{-1}\sum_i\|W_i\|^2\|\varepsilon_i\|^2=O_P(1)$
from conditional expectation.

\emph{Loading-projector replacement.}
The contribution from $XKG^{-1}\Lambda'/n$ is negligible because
\begin{equation}
 \|XK/n\|_F^2=O_P(n^{-1}),\qquad
 \frac1{nT}\sum_i\|\lambda_i\|^2\|\varepsilon_i\|^2=O_P(1).
 \label{eq:XK-score}
\end{equation}
Indeed, conditional on the design, $XK/n=W\mathcal E'FQ_F^{-1}/(nT)$
has second moment bounded by
$C\|Q_F^{-1}\|^2\|F\|_F^2\|W\|_F^2/(n^2T^2)=O_P(n^{-1})$.
The second bound also follows by conditional expectation.

For the other linear term, write
\[
 K_i=Q_F^{-1}F'\varepsilon_i/T
              -A_\Lambda'G^{-1}\lambda_i,\quad
 A_\Lambda=\Lambda'\mathcal E'FQ_F^{-1}/(nT),\quad
 \|A_\Lambda\|_F=O_P((nT)^{-1/2}).
\]
The averaged squared score contributed by the first part of $K_i$
and $M_FV$ is bounded by
\[
 \frac1{nT^3}\sum_i\|F'\varepsilon_i\|^2
                                   \|V'M_F\varepsilon_i\|^2=o_P(1).
\]
To see this, Cauchy--Schwarz across individuals gives
\[
\|V'M_F\varepsilon_i\|^2\le
\left(\frac1n\sum_j\|\lambda_j\|^2\right)
\left(\frac1n\sum_j|X_j'M_F\varepsilon_i|^2\right).
\]
Since $n^{-1}\sum_j\|X_j'F/T\|^2=O_P(1)$, expanding $M_F$
bounds the two contributions by $O_P(1)B/T$ and $O_P(1)A/T$,
both $O_P(T^{-1})$.
Replacing $M_F$ by $M_{\hat F}$ costs at most
$O_P(1)\|V\|_F^2\|P_{\hat F}-P_F\|_{\rm op}^2 C/T
=O_P(n^{-1})$.
The second part of $K_i$ is negligible because $\|A_\Lambda\|_F^2=o_P(1)$
and
\[
 \frac1{nT}\sum_i\|\lambda_i\|^2
                         \|V'M_{\hat F}\varepsilon_i\|^2=O_P(1).
\]
Indeed the $M_F$ part follows by conditional covariance and
$\|V\|_F^2=O_P(T)$. The difference is bounded by
$\|V\|_F^2\|P_{\hat F}-P_F\|_{\rm op}^2
(nT)^{-1}\sum_i\|\lambda_i\|^2\|\varepsilon_i\|^2=O_P(1)$.

To handle $R_Q$, note
\begin{equation}
 \|X'M_{\hat F}\mathcal E\|_F^2=O_P(n^2T).
 \label{eq:XE-global-score}
\end{equation}
The unprojected bound follows by conditional covariance.
For the projected part use
$\|X'\hat F/\sqrt T\|_{\rm op}=O_P(\sqrt{nT})$ and
$\|\hat F'\mathcal E/\sqrt T\|_F=O_P(\sqrt n)$.
The latter follows from $\hat F=FH+R_0$,
$\|F'\mathcal E/\sqrt T\|_F=O_P(\sqrt n)$, and
$\|R_0'\mathcal E/\sqrt T\|_F\le
\|R_0\|_F\|\mathcal E\|_{\rm op}/\sqrt T=O_P(\sqrt n)$.
The squared diagonal norm of a matrix is bounded by its squared
Frobenius norm. Therefore the $R_Q$ contribution is at most
\[
 \frac{\|R_Q\|_{\rm op}^2}{nT}
                   \|X'M_{\hat F}\mathcal E\|_F^2=o_P(1).
\]
Summing over the fixed number of regressors proves the first part
of \eqref{eq:original-score-closure}. The second follows from
\eqref{eq:exact-fitted-score-difference}, the slope bound following
it and Lemma~\ref{lem:factor-score-bound} with $E_F=R_0$.
\end{proof}

\subsection{The re-estimated bootstrap scores}\label{sup:prop-variance}
\begin{lemma}[Re-estimated bootstrap cluster scores]
\label{lem:bootstrap-score-closure}
Under the conditions of Theorem~\ref{wild bootstrap consistency}
or the alternative conditions in Remark~\ref{rem:block-alternative},
\eqref{eq:bootstrap-score-approximation} and
\eqref{eq:no-individual-score-domination} hold. The conclusion applies
to a block length selected from the original data subject to
\eqref{eq:block-length-rate}, with the relaxation in
Remark~\ref{rem:block-alternative} for diagonal $\Omega_i$.
\end{lemma}

\begin{proof}
Condition on the original data and the partition. All bootstrap
orders hold in probability. We use only the unstudentized slope rate
from Theorem~\ref{wild bootstrap consistency} or
Remark~\ref{rem:block-alternative}.

\smallskip\noindent\emph{The three sources of score error.}
Put $F=\hat F$, $A=\hat\Lambda$, $a_i=\hat\lambda_i$ and
$g_i=\varepsilon_i^*$. Write $\mathcal E=(g_1,\ldots,g_n)$ and
$\Delta_\beta^*=\hat\beta^*-\hat\beta$. Let $P,Q$ project onto
the columns of $F,A$, respectively, and let $P_+,Q_+$ be the
corresponding projectors after bootstrap re-estimation. Put
$M=I_T-P$, $M_+=I_T-P_+$, $\Delta P=P_+-P$ and $\Delta Q=Q_+-Q$.
By $\hat Z_i^{*\prime}\hat F^*=0$ and
\eqref{eq:residual-based-bootstrap-DGP},
\begin{align*}
 \hat U_i^*-U_i^{*,o}&=D_{i,Z}^*-D_{i,\beta}^*+D_{i,F}^*,
 & D_{i,Z}^*&=T^{-1/2}(\hat Z_i^*-\hat Z_i)'g_i,\\
 D_{i,\beta}^*&=T^{-1/2}\hat Z_i^{*\prime} X_i\Delta_\beta^*,
 & D_{i,F}^*&=T^{-1/2}\hat Z_i^{*\prime} M_+F a_i .
\end{align*}
For the slope term, as in the re-estimation argument of
\citet[Lemma~A.4(i)]{ConleyEtAl2023}, use
$\|\Delta_\beta^*\|=O_{P^*}((nT)^{-1/2})$.
Assumption~\ref{assu:1} gives $\max_i\|X_i\|_F^2=O_P(T\sqrt n)$.
Both projections in the fitted regressor contract the Frobenius
norm of each stacked regressor, so
\[
 \frac1n\sum_i\|D_{i,\beta}^*\|^2
 \le \|\Delta_\beta^*\|^2\max_i\|X_i\|_F^2
            \frac{\sum_i\|X_i\|_F^2}{nT}
 =O_{P^*}(n^{-1/2}).
\]
We prove the stronger, separate bounds
\begin{equation}\label{eq:bootstrap-nuisance-score}
 \frac1n\sum_i\big(\|D_{i,Z}^*\|^2+\|D_{i,F}^*\|^2\big)
 =o_{P^*}(1).
\end{equation}

\smallskip\noindent\emph{Bounds conditional on the original data.}
By Lemma~\ref{lemma:block-xi-energy} and the proof of
Theorem~\ref{wild bootstrap consistency},
$\max_i\|\Omega_i^*\|_{\rm op}\le\kappa=\kappa_{nT}=o_P(T)$. Also
\begin{equation}\label{eq:star-score-energy}
 \max_i\|\hat\varepsilon_i\|^2=O_P(T),\qquad
 \sum_{i,t}\hat\varepsilon_{it}^4=O_P(nT).
\end{equation}
By Assumption~\ref{wild bootstrap assu:2},
$\sum_i\operatorname{Var}(\|\varepsilon_i\|^2)\le CnT$, so the largest
absolute deviation from the individual means is $O_P(\sqrt{nT})$.
Thus $\max_i\|\varepsilon_i\|^2=O_P(T)$.
For $\delta_i=\hat\varepsilon_i-\varepsilon_i$, the LS bound
$\sum_i\|\delta_i\|^2=O_P(n)$ gives the first claim and
$\sum_{i,t}\delta_{it}^4\le(\sum_i\|\delta_i\|^2)^2=O_P(n^2)$.
Since $\sum_{i,t}\varepsilon_{it}^4=O_P(nT)$, the second follows.

For any original-data weights $w_i\ge1$ with
$\sum_i w_i^2=O_P(n)$, let $\mathcal E_w$ have columns
$\sqrt{w_i}g_i$. Then
\begin{equation}\label{eq:weighted-star-error-op}
 \|\mathcal E_w\|_{\rm op}=o_{P^*}(T).
\end{equation}
In fact, independence across individuals, the multiplier fourth
moment and \eqref{eq:star-score-energy} give
\begin{align*}
 E^*\|\mathcal E_w\|_{\rm op}^4
 &\le E^*\operatorname{tr}\{(\mathcal E_w\mathcal E_w')^2\}\\
 &=\sum_i w_i^2 E^*\|g_i\|^4+
   \sum_{i\ne j}w_iw_j\operatorname{tr}(\Omega_i^*\Omega_j^*)\\
 &\le C\sum_i w_i^2\|\hat\varepsilon_i\|^4+
       \kappa\sum_{i,j}w_iw_j\|\hat\varepsilon_j\|^2=o_P(T^4).
\end{align*}
The terms in the last line are $O_P(nT^2)$ and
$O_P(\kappa n^2T)$, respectively. Conditional Markov's inequality
proves \eqref{eq:weighted-star-error-op}, including $w_i=1$.

\smallskip\noindent\emph{Rates for both estimated spaces.}
Let $D=(X_1\Delta_\beta^*,\ldots,X_n\Delta_\beta^*)$, and put $N=\mathcal E-D$. The slope rate gives
$\|D\|_F=O_{P^*}(1)$. Thus $\|N\|_{\rm op}=o_{P^*}(T)$.
Assumption~\ref{bootstrap assu:2}(ii) and
\eqref{eq:star-score-energy} with $\operatorname{tr}(Q)=r$ give
\[
 E^*\|P\mathcal E\|_F^2=T^{-1}\sum_i E^*\|F'g_i\|^2=O_P(n),
 \quad E^*\|\mathcal E Q\|_F^2=\sum_i Q_{ii}\|\hat\varepsilon_i\|^2=O_P(T).
\]
The matrix $\mathcal Y=FA'+N$ with columns $Y_i^*-X_i\hat\beta^*$
has leading singular spaces with projectors $P_+,Q_+$.
By the strong-factor condition, LS rates and Weyl's inequality,
its $r$th singular value $s$ satisfies $s^{-1}=O_{P^*}(T^{-1})$.
Projecting the singular vector equations gives
\begin{align*}
 s\|(I_T-P)P_+\|_F
 &\le \|NQ_+\|_F
 \le \|NQ\|_F+\|N\|_{\rm op}\|\Delta Q\|_F,\\
 s\|(I_n-Q)Q_+\|_F
 &\le \|N'P_+\|_F
 \le \|N'P\|_F+\|N\|_{\rm op}\|\Delta P\|_F .
\end{align*}
The terms $\|NQ\|_F$ and $\|N'P\|_F$ are $O_{P^*}(\sqrt T)$.
For equal-rank projectors,
$\|\Delta P\|_F^2=2\|(I_T-P)P_+\|_F^2$, and likewise for $Q$.
Adding the bounds and absorbing the term with
$\|N\|_{\rm op}/s=o_{P^*}(1)$ yields
\begin{equation}\label{eq:star-score-spaces}
 \|\Delta P\|_F+\|\Delta Q\|_F=O_{P^*}(T^{-1/2}).
\end{equation}
Only separation of the signal space from its complement is used.

\smallskip\noindent\emph{Projected regressors.}
For one $T\times n$ regressor matrix $X$ set $W=X(I_n-Q)$ and
$B=MX$. Since $\hat Z=MW$ and $\hat Z^*=M_+X(I_n-Q_+)$,
\begin{equation}\label{eq:star-score-Z}
 \hat Z^*-\hat Z=-\Delta P\,W-M_+X\Delta Q,\qquad
 \|\hat Z^*-\hat Z\|_F^2=O_{P^*}(T),
\end{equation}
using \eqref{eq:star-score-spaces} and $\|X\|_F^2=O_P(nT)$.
The Frobenius rate alone does not control the score because the
projectors and $g_i$ depend on the same multipliers.

Let $W_i$ denote column $i$ of $W$. We use
\[
 \sum_i\|W_i\|^4=O_P(nT^2),\qquad
 \sum_t\|B_{t\cdot}\|^4=O_P(Tn^2).
\]
For the first bound, $\|W_i\|\le\|X_{\cdot i}\|+
\|X\|_F\sqrt{Q_{ii}}$ and
$Q_{ii}\le\|(A'A/n)^{-1}\|_{\rm op}\|a_i\|^2/n$.
The second follows by transposition using $P_{tt}=\|F_{t\cdot}\|^2/T$.
Here $\sum_i\|a_i\|^4=O_P(n)$ and
$\sum_t\|F_{t\cdot}\|^4=O_P(T)$ follow from the original fourth
moments and the LS alignment rates.

For the first term in \eqref{eq:star-score-Z}, take
$w_i=1+\|W_i\|^2/T$ in \eqref{eq:weighted-star-error-op}. Then
\[
 \frac1{nT}\sum_i|g_i'\Delta P W_i|^2
 \le \frac1n\|\Delta P\mathcal E_w\|_F^2
 \le \frac1n\|\Delta P\|_F^2\|\mathcal E_w\|_{\rm op}^2
 =o_{P^*}(1).
\]
For the second term, independence of the multipliers and two
applications of Cauchy--Schwarz give
\begin{align*}
 E^*\|B'g_i\|^4
 &\le C\left(\sum_b
   \|B_{\mathcal B_b,\cdot}'\hat\varepsilon_{i,\mathcal B_b}\|^2
                 \right)^2 \\
 &\le C\ell^2\left(\sum_t\|B_{t\cdot}\|^4\right)
                    \left(\sum_t\hat\varepsilon_{it}^4\right).
\end{align*}
Expanding the inner products of block sums gives a constant
depending only on $\mu_4$, uniformly in the dimension. Summing gives
$\sum_i E^*\|B'g_i\|^4=O_P(\ell^2 n^3T^2)=o_P(T^6)$
since $\ell=o_P(\sqrt T)$ and $n/T\to c\in(0,\infty)$. Consequently
\[
 \max_i\|X'M_+g_i\|
 \le \max_i\|B'g_i\|+
    \|X\|_{\rm op}\|\Delta P\|_F\|\mathcal E\|_{\rm op}
 =o_{P^*}(T^{3/2}).
\]
Writing $[\Delta Q]_{\cdot i}$ for column $i$ now gives
\[
 \frac1{nT}\sum_i|g_i'M_+X[\Delta Q]_{\cdot i}|^2
 \le\frac{\|\Delta Q\|_F^2}{nT}\max_i\|X'M_+g_i\|^2=o_{P^*}(1).
\]
Summing over the fixed number of regressors proves
$n^{-1}\sum_i\|D_{i,Z}^*\|^2=o_{P^*}(1)$.

\smallskip\noindent\emph{Fitted factors.}
Let $R=M_+\mathcal Y$ be the matrix of refitted residuals and put
$L_A=A(A'A)^{-1}$. Since $RQ_+=0$ and $QL_A=L_A$,
\[
 M_+F=R(Q-Q_+)L_A-M_+ N L_A
      =-M\mathcal E L_A+R_F^*,\qquad
 \|R_F^*\|_F=o_{P^*}(1).
\]
Indeed, $\|R\|_{\rm op}=s_{r+1}(\mathcal Y)\le\|N\|_{\rm op}$
and $\|L_A\|_{\rm op}=O_P(n^{-1/2})$, so the first term is
$o_{P^*}(1)$ in Frobenius norm by \eqref{eq:star-score-spaces}.
The terms from $D$ and $\Delta P\mathcal E$ are bounded by
$(\|D\|_F+\|\Delta P\|_F\|\mathcal E\|_{\rm op})
\|L_A\|_{\rm op}=o_{P^*}(1)$.
Also $\|M_+F\|_F\le\sqrt T\|\Delta P\|_F=O_{P^*}(1)$.

In $D_{i,F}^*$, replacing $\hat Z_i^*$ by $\hat Z_i$ costs at most
\[
 \frac{\|M_+F\|_F^2\max_i\|a_i\|^2}{nT}
       \sum_i\|\hat Z_i^*-\hat Z_i\|_F^2
 =O_{P^*}(n^{-1/2})
\]
in mean square, since $\max_i\|a_i\|^2=O_P(\sqrt n)$.
The remainder $R_F^*$ contributes $o_{P^*}(1)$ because
$\sum_i\|\hat Z_i\|_F^2\|a_i\|^2=O_P(nT)$ by the fourth-moment
bounds on $W_i$ and $a_i$. For the leading term,
$L_A a_i=Q_{\cdot i}$, $M\hat Z_i=\hat Z_i$, and conditional
independence across individuals imply
\begin{align*}
 \frac1{nT}\sum_i E^*\|\hat Z_i'M\mathcal E L_A a_i\|^2
 &=\frac1{nT}\sum_{i,j}Q_{ji}^2
       \operatorname{tr}(\hat Z_i'\Omega_j^*\hat Z_i)\\
 &\le\frac{\kappa}{nT}\sum_i Q_{ii}\|\hat Z_i\|_F^2
 =O_P(\kappa/n)=o_P(1).
\end{align*}
This proves \eqref{eq:bootstrap-nuisance-score} and hence
\eqref{eq:bootstrap-score-approximation}.

\smallskip\noindent\emph{No dominant individual.}
Under Assumption~\ref{wild bootstrap assu:3},
$\sum_b\|S_{ib}\|^2\le\kappa\|\hat Z_i\|_F^2$ suffices since
$\max_i\|\hat Z_i\|_F^2=O_P(T)$ by
\eqref{eq:oracle-Z-localization} and \eqref{eq:global-Z-projector-rate}.

For Remark~\ref{rem:block-alternative}, the sample fourth moments of
the factor rows, $\alpha_i$, $G^{-1}\lambda_i$ and the rows of
$V=X\Lambda/n$ are $O_P(1)$ as in the proof of
Lemma~\ref{lemma:infeasible bootstrap JnT}. In particular,
$\|V_{t\cdot}\|^4\le(n^{-1}\sum_i\|\lambda_i\|^2)^2 n^{-1}\sum_i|X_{it}|^4$.
Summing the fourth powers of the products in \eqref{eq:oracle-Z-localization}
gives $\sum_{i,t}\|Z_{it}\|^4=O_P(nT)$. Conditional Markov's inequality
and Assumptions~\ref{assu:3}--\ref{assu:4} then give
$\sum_{i,t}\|Z_{it}\varepsilon_{it}\|^4=O_P(nT)$.

We also have $\max_i\|\delta_i\|^2=O_P(\sqrt n)$. Indeed, the
original residual projection gives
\[
 \delta_i=M F^0\lambda_i-M X_i(\hat\beta-\beta)-P\varepsilon_i .
\]
The first two terms satisfy the bound by
$\|MF^0\|_F=O_P(1)$, $\max_i\|\lambda_i\|^2=O_P(\sqrt n)$ and
the original slope rate. For the third, \eqref{eq:score-moment-A}
gives $\max_i\|P_{F^0}\varepsilon_i\|^2=O_P(\sqrt n)$, while
$\|P-P_{F^0}\|_{\rm op}^2\max_i\|\varepsilon_i\|^2=O_P(T/n)$
by the original factor rate and the proof of
\eqref{eq:star-score-energy}.

Finally, decompose $\hat Z_{it}\hat\varepsilon_{it}$ into
$Z_{it}\varepsilon_{it}$, $(\hat Z_{it}-Z_{it})\hat\varepsilon_{it}$
and $Z_{it}\delta_{it}$. Blockwise Cauchy--Schwarz bounds the
maximum over $i$ of the sum of squared block sums for these three
terms, respectively, by
\begin{align*}
 &\ell\sqrt T\left(\sum_{i,t}
       \|Z_{it}\varepsilon_{it}\|^4\right)^{1/2}
          =O_P(\ell T\sqrt n),\\
 &\kappa\sum_i\|\hat Z_i-Z_i\|_F^2=o_P(nT),\\
 &\max_i\|\delta_i\|^2
      \left(\ell\sum_{i,t}\|Z_{it}\|^4\right)^{1/2}
          =O_P(\sqrt n\sqrt{\ell nT}).
\end{align*}
The middle bound uses \eqref{eq:global-Z-projector-rate}. All three
are $o_P(nT)$ since $\ell=o_P(\sqrt T)$ and $n/T\to c\in(0,\infty)$, which proves
\eqref{eq:no-individual-score-domination}.
\end{proof}

\Needspace{5\baselineskip}
\pdfbookmark[3]{Proof of Proposition~\ref{prop:variance-reduction}}{proof-prop-variance}
\begin{proof}[Proof of Proposition~\ref{prop:variance-reduction}]
Lemma~\ref{lemma:infeasible bootstrap JnT} gives
$n^{-1}\sum_iU_iU_i'\to_P J$. Since
$\|(u+d)(u+d)'-uu'\|_F\le2\|u\|\|d\|+\|d\|^2$,
Cauchy--Schwarz and \eqref{eq:original-score-approximation} give
$\hat J_{nT}\to_P J$.

Put $\widetilde J^*=n^{-1}\sum_i U_i^{*,o}U_i^{*,o\prime}$.
Its conditional expectation is $J_{nT}^*$, which converges to $J$
under either set of conditions. Conditional independence and the
multiplier fourth-moment bound give
\[
 E^*\|\widetilde J^*-J_{nT}^*\|_F^2
 \le\frac{C}{n^2T^2}\sum_i\Big(\sum_b\|S_{ib}\|^2\Big)^2
 \le C\max_i\Big\{\frac{\sum_b\|S_{ib}\|^2}{nT}\Big\}
          \operatorname{tr}(J_{nT}^*)=o_P(1)
\]
by \eqref{eq:no-individual-score-domination}. Thus
$\widetilde J^*\to_{P^*}J$ in probability. Applying the same
outer-product inequality conditionally with
\eqref{eq:bootstrap-score-approximation} and
$n^{-1}\sum_i\|U_i^{*,o}\|^2=\operatorname{tr}(\widetilde J^*)$
gives $\hat J_{nT}^*-\widetilde J^*=o_{P^*}(1)$ in probability.
\end{proof}

\subsection{One multiplier per individual}\label{sup:individual}
We derive the limiting distribution for the cluster wild bootstrap
in Section~\ref{subsec:individual-multiplier}. Suppose
Assumptions~\ref{assu:1}--\ref{assu:5},
\ref{wild bootstrap assu:2} and~\ref{wild bootstrap assu:5}
hold, $n/T\to c\in(0,\infty)$ and the multipliers satisfy
Assumption~\ref{wild bootstrap assu:1} with one block per individual.
Write $\hat\beta_{\rm cl}^*$ for the resulting LS estimator,
$e_i=\hat\varepsilon_i$ and $\varepsilon_i^*=e_i\eta_i$.
We verify the conditions of Proposition~\ref{prop: general bootstrap}
directly since $\ell=T$ violates \eqref{eq:block-length-rate}.

The bounds for any partition in Section~\ref{sup:bw} give
Assumptions~\ref{bootstrap assu:1}(i)--(iii),
\ref{bootstrap assu:2}(i) and~\ref{bootstrap assu:sigma}.
Since $\hat F'e_i=0$, both $\Omega_i^*\hat F$ and $R^*\hat F$
vanish. This gives Assumptions~\ref{bootstrap assu:1}(iv)
and~\ref{bootstrap assu:2}(ii) and leaves only the middle
bound in \ref{bootstrap assu:2}(iii). Independence gives
\[
 \frac1n\sum_i E^*\|X_i'R^*/T\|_F^2
 =\frac{\mu_4-1}{n^2T^2}\sum_{i,j}\|X_i'e_j\|^2\|e_j\|^2=O_P(1).
\]
Indeed, $\max_j\|e_j\|^2=O_P(T)$ by the original-data argument
for \eqref{eq:star-score-energy}. Conditional second moments give
$\sum_{i,j}\|X_i'\varepsilon_j\|^2=O_P(n^2T)$, and
$\sum_{i,j}\|X_i'\delta_j\|^2\le
\sum_i\|X_i\|_F^2\sum_j\|\delta_j\|^2=O_P(n^2T)$.

The design bounds in the proof of Lemma~\ref{lemma3} give
$\sum_i\|B_i\|_F^4+\sum_i\|\hat\lambda_i\|^4=O_P(n)$.
Thus $\sum_i\|C_{ii}\|^2=O_P(n)$ and
$\sum_{i,j}\|C_{ij}\|^4=O_P(n^2)$.
The diagonal part of \eqref{eq:quadratic-bias-check} is
$O_P(1/n)$ since $\operatorname{Var}^*(\|\varepsilon_i^*\|^2)
=(\mu_4-1)\|e_i\|^4$. For the off-diagonal part,
$\operatorname{tr}(\Omega_i^*\Omega_j^*)=(e_i'e_j)^2$ and
$\sum_{i,j}(e_i'e_j)^2=n^2\|\hat\Phi\|_F^2=O_P(n^2T)$
by Lemma~\ref{lemma:fourth_moment_residual}. Cauchy--Schwarz gives
\[
 \frac{\sum_{i,j}\|C_{ij}\|^2(e_i'e_j)^2}{n^2T^2}
 \le\frac{\max_{i,j}|e_i'e_j|}{n^2T^2}
 \left\{\sum_{i,j}\|C_{ij}\|^4\sum_{i,j}(e_i'e_j)^2\right\}^{1/2}
 =O_P(T^{-1/2}).
\]
Using $\|C_{ij}+C_{ji}\|^2\le2(\|C_{ij}\|^2+\|C_{ji}\|^2)$
proves Assumption~\ref{bootstrap assu:quadratic}.

Finally, $J_{nT}^*=\hat J_{nT}\to_P J$ by
Lemmas~\ref{lemma:infeasible bootstrap JnT} and~\ref{lem:original-score-closure}.
By \eqref{eq:weight-linear-form-moment} and
\eqref{eq:true-score-design-bounds},
$\sum_i E(\|U_i\|^4\mid\mathcal X)=O_P(n)$.
Hence $\max_i\|U_i\|^2/n=o_P(1)$, and
\eqref{eq:original-score-approximation} gives the same result
for $\hat U_i$. Thus
$n^{-2}\sum_i\|\hat U_i\|^4\le
(\max_i\|\hat U_i\|^2/n)\operatorname{tr}(\hat J_{nT})=o_P(1)$.
Conditional Lyapunov applied to $n^{-1/2}\sum_i\hat U_i\eta_i$
gives Assumption~\ref{bootstrap assu:Jstar}(ii).
Since $C_{nT}^*=0$ exactly and $\Psi_{nT}^*\to_P\Psi_0$
by the second bias comparison in Section~\ref{sup:bias-match},
Proposition~\ref{prop: general bootstrap} yields, in probability,
\[
 \sqrt{nT}(\hat\beta_{\rm cl}^*-\hat\beta)
 \xrightarrow{d^*}N\!\left(\Psi_0/\sqrt c,\ D_0^{-1}JD_0^{-1}\right).
\]
The limiting mean therefore omits $\sqrt c\,C_0$.

\clearpage
\section{The fixed-loading bootstrap}

\label{app:gpy-proof}
\noindent\textit{Proof of Proposition~\ref{prop:gpy-variance}.}
We use the notation of Section~\ref{subsec:gpy-variance} and the calculations in Section~\ref{sup:deriv} above.
Condition on the individual variances and put
$S=\operatorname{diag}(\sigma_1^2,\ldots,\sigma_n^2)$ and
$\bar\sigma_n^2=\operatorname{tr}(S)/n\to1$. The bounds below hold
for every such sequence with $1/2\le\sigma_i^2\le3/2$.
Write $\mathcal E=(\varepsilon_1,\ldots,\varepsilon_n)$,
$\widehat{\mathcal E}=(\hat\varepsilon_1,\ldots,\hat\varepsilon_n)$,
$P=P_F$, $\Pi=P_\Lambda$, $M=I_T-P$ and $N=I_n-\Pi$.
Hats on the projections denote their estimated counterparts. Put
\[
 d=\mathbf 1_T+F\mathbf 1_2,\quad
 B_F=F+\mathbf 1_T\mathbf 1_2'+\delta F_-,\quad
 X=d\mathbf 1_n'+B_F\Lambda'+\Xi .
\]

\subsection{Conditions on the panel and the multipliers}\label{sup:gpy-conditions}
The Gaussian factors, loadings and regressor innovations have finite
moments of all orders, and the two normalized Gram matrices converge
to $I_2$. A change of basis can normalize the loading matrix without
changing either projection. The complete factor and loading arrays,
including the initial factor, are independent of the error array.
Thus the lagged interaction in DGP~2 preserves exogeneity.

To check identification, let $P_1$ and $P_2$ be any rank-two
orthogonal projectors of dimensions $T$ and $n$, respectively.
Since $X-\Xi$ has rank at most three,
$\Xi-(I_T-P_1)X(I_n-P_2)=(\Xi-X)+P_1X+(I_T-P_1)XP_2$
has rank at most seven. The best rank-seven approximation bound gives
\[
 \inf_{P_1,P_2}
 \frac{\|(I_T-P_1)X(I_n-P_2)\|_F^2}{nT}
 \ge \frac{\|\Xi\|_F^2-7\|\Xi\|_{\rm op}^2}{nT}
 \xrightarrow{P}1,
\]
where $\|\Xi\|_{\rm op}=O_P(\sqrt T)$ by the Gaussian matrix norm
bound. This verifies the identification conditions in both
Assumption~\ref{assu:1} and \citet[Lemma~2.1]{GaoPengYan2024}.
The same arguments apply to each time half, with $n/(T/2)\to2c$.

The stationary moving-average representation of the error vector
has coefficient matrices $\sqrt{1-\theta^2}\,\theta^j S^{1/2}$,
$j\ge0$, and independent standard Gaussian innovations.
The operator norm and the maximum absolute row and column sums of
these matrices decrease geometrically. This verifies item~2 of
Example~1 in \citet{GaoPengYan2024}, as required by their Lemma~2.1.
Conditioning matters here. With permanent random scales, the
unconditional covariance of $\varepsilon_{it}^2$ and
$\varepsilon_{i,t+h}^2$ tends to $\operatorname{Var}(\sigma_i^2)$
as $h\to\infty$. The conditional conclusions hold for almost every
sequence of variance draws and have the same limiting constants.

The moment and covariance restrictions in Assumption~\ref{assu:3}
follow from Gaussian moments, independence across individuals and
$\sup_t\sum_s|\theta|^{|t-s|}<\infty$. In particular, Gaussian
fourth-moment factorization bounds the two unnormalized covariance
sums in part~(iv) by $O(nT^2)$ and $O(n^2T)$, respectively.
For the first sum, only equal individuals contribute and the two
covariance products each have time sum $O(T^2)$. For the second,
only matched pairs of individuals contribute, with time sum $O(T)$
per pair. Independence and the eighth-moment bound give part~(iii).

For the deterministic counterexample take
$\eta_t=b^{-1/2}\sum_{j=0}^{b-1} e_{t-j}$ with
$b=\lceil T^{1/3}\rceil$ and independent $N(0,1)$ variables $e_j$
independent of the data. This sequence is $(b-1)$-dependent with
Bartlett covariance and finite fourth moments. The Bartlett kernel
is Lipschitz with nonnegative Fourier transform, and $b\to\infty$
and $b/T\to0$. Thus GPY's Assumption~2 holds.

\subsection{The time jackknife}\label{sup:gpy-jackknife}
Put $v=\mathbf 1_n/\sqrt n$, $a=\mathcal E v$ and
$z_t=n^{-1/2}\sum_i\xi_{it}\varepsilon_{it}$, where $\xi_{it}$ is
the regressor innovation. Let $Z^o=\mathbf 1_T\mathbf 1_n'+\Xi$.
Since $\|P\mathbf 1_T\|+\|\Pi\mathbf 1_n\|=O_P(1)$ and both
projections have fixed rank, $Z=MZ^oN$ satisfies
$\|Z-Z^o\|_F=O_P(\sqrt T)$. The covariance operator of
$\operatorname{vec}(\mathcal E)$ is $S\otimes R_\theta$, with
uniformly bounded norm. Conditional on the design the score is Gaussian,
and its normalized variance satisfies
\[
 \frac{\operatorname{tr}(Z'R_\theta ZS)}{nT}
 =\frac{\operatorname{tr}(Z^{o\prime}R_\theta Z^o S)}{nT}+o_P(1)
 \xrightarrow{P}L(\theta)+1 .
\]
Indeed, the constant contributes
$\bar\sigma_n^2\mathbf 1_T'R_\theta\mathbf 1_T/T\to L(\theta)$.
The innovation quadratic form has normalized mean $\bar\sigma_n^2$
and variance $O((nT)^{-1})$. The cross product has mean zero and
the same variance order. The bound by a constant times
$\|Z^o\|_F^2/(nT)$ gives uniform integrability, so the expectations
converge as well. This verifies Assumption~\ref{assu:5}. Replacing
$Z$ by $Z^o$ in the normalized score costs $o_P(1)$ by the
conditional variance bound.

Apply the LS expansion in Section~\ref{sup:general} to the full sample and to each half. On an interval $I$ of length $m=T$ or $T/2$,
the limits in Section~\ref{sup:deriv} are the same
by stationarity. In particular the cross-sectional term is negligible
also conditional on the scales. To see this directly,
both $\Lambda'S\mathbf 1_n$ and $\Lambda'\mathbf 1_n$ are
$O_P(\sqrt n)$ by their second moments. Since
$\Lambda'S\Lambda(\Lambda'\Lambda)^{-1}=O_P(1)$, we obtain
$\Lambda'SN\mathbf 1_n=O_P(\sqrt n)$. Also,
$\Lambda'SN\Xi'F=O_P(\sqrt{nT})$ by conditional Gaussian moments.
The term involving $B_F\Lambda'$ drops out since $N\Lambda=0$.
Thus $\Lambda'SNX'F/(nT)=o_P(1)$, with the same argument on each
half. Since $D_{nT}\to2$, the expansion gives
\[
 \hat\beta_I-\beta_0
 =\frac{1}{2m\sqrt n}\sum_{t\in I}(a_t+z_t)
   +\frac{C_\delta}{m}+o_P(T^{-1}),\qquad
 C_\delta=-\frac{\delta\theta(1-\rho^2)}{1-\rho\theta}.
\]
The average of the two half-sample linear terms equals the full-sample
linear term, while each half has leading bias $2C_\delta/T$. Hence
\[
 \sqrt{nT}(\hat\beta_{\rm JK}-\beta_0)
 =\frac{1}{2\sqrt T}\sum_{t=1}^T(a_t+z_t)+o_P(1)
 \overset{d}{\longrightarrow}N(0,V_{\rm JK}).
\]

\subsection{The bootstrap denominator and score}
Write $\Delta=\hat\beta-\beta_0=O_P(T^{-1})$ and
$U=\mathcal E-\Delta X$. The two nonzero singular values of
$F\Lambda'$ have order $T$, and $\|U\|_{\rm op}=O_P(\sqrt T)$
since $\|\mathcal E\|_{\rm op}=O_P(\sqrt T)$ and
$\|X\|_F=O_P(T)$. The residual from the leading rank-two fit
has $\|\widehat{\mathcal E}\|_{\rm op}\le\|U\|_{\rm op}$.
Consequently $\|\hat M F\Lambda'\|_{\rm op}\le2\|U\|_{\rm op}$,
and similarly for the right projection. It follows that
\[
 \|\hat M F\|_F+\|\hat N\Lambda\|_F=O_P(1),\qquad
 \|\hat P-P\|_F+\|\hat\Pi-\Pi\|_F=O_P(T^{-1/2}).
\]
For the left projectors, use the identity
$\|\hat P-P\|_F^2=2\|\hat M F(F'F)^{-1/2}\|_F^2$.
The right projection bound gives $\|X(\hat N-N)\|_F=O_P(\sqrt T)$.
Since
$XN=(d\mathbf 1_n'+\Xi)N$, $\|d\|^2/T\to3$ and
$\|\Pi\mathbf 1_n\|=O_P(1)$, the common component contributes
3 and the innovation contributes 1 to $H/(nT)$. Their normalized
cross product is $o_P(1)$ by independence, giving $H/(nT)\xrightarrow{P}4$.

Let $\hat q=s/\sqrt n$, $q_t=d_t a_t+z_t$ and
$u=\widehat{\mathcal E}v$. We show that
\begin{equation}\label{eq:gpy-score-replacement}
 \|u-a\|=O_P(1),\qquad
 \|\hat q-q\|=O_P(\sqrt{\log T}).
\end{equation}
The identity $\widehat{\mathcal E}\hat\Pi=0$ gives
$\hat q=(X\odot\widehat{\mathcal E})v$. Also
\[
 \widehat{\mathcal E}-\mathcal E
 =\hat M F\Lambda'-P\mathcal E+D_e,\qquad
 D_e=-(\hat P-P)\mathcal E-\Delta\hat M X,\qquad
 \|D_e\|_F=O_P(1).
\]
Multiplying by $v$ gives the first bound because
$\Lambda'v=O_P(1)$ and $\|Pa\|=O_P(1)$. For the second, the error
from $d\mathbf 1_n'$ has norm bounded by
$\max_t|d_t|\,\|u-a\|=O_P(\sqrt{\log T})$. For $B_F\Lambda'$ use
$\widehat{\mathcal E}\Lambda=\widehat{\mathcal E}\hat N\Lambda$.
Its contribution has norm at most
\[
 \max_t\|(B_F)_{t\cdot}\|\,
 \|\widehat{\mathcal E}\|_{\rm op}\|\hat N\Lambda\|_F/\sqrt n
 =O_P(\sqrt{\log T}).
\]
For $\Xi$, the bound on the $\hat M F\Lambda'$ term is
$\max_t\|\Xi_{t\cdot}\Lambda/\sqrt n\|\,\|\hat M F\|_F
=O_P(\sqrt{\log T})$. The expected squared norm of the term
involving $P\mathcal E$ conditional on $F,\mathcal E$ is
$\|P\mathcal E\|_F^2/n=O_P(1)$ by independence of $\Xi$. The
remainder is bounded by
$\max_t\|\Xi_{t\cdot}\|\,\|D_e\|_F/\sqrt n=O_P(1)$.
The stated row bounds follow from Gaussian tails.

\subsection{Long-run variance}
By \eqref{eq:gpy-law},
$\widehat V_{\rm GPY}^\ast=(\hat q'K(b)\hat q/T)/\{H/(nT)\}^2$.
Since $\|K(b)\|_{\rm op}\le1+2b$ and $\|q\|=O_P(\sqrt T)$,
\eqref{eq:gpy-score-replacement} implies
\[
 T^{-1}|\hat q'K(b)\hat q-q'K(b)q|
 =O_P(T^{-1/6}\sqrt{\log T})=o_P(1).
\]
Independence and $E(d_td_{t+h})=1+2\rho^{|h|}$ give
\[
 \gamma_h=E(q_tq_{t+h})
 =\bar\sigma_n^2\{(1+2\rho^{|h|})\theta^{|h|}+\I{h=0}\}.
\]
The innovation in $z_t$ makes it serially uncorrelated and
orthogonal to $d_s a_s$ for every $s$.

For $0\le h<T$, the variance of
$\tilde\gamma_h=T^{-1}\sum_{t=1}^{T-h}q_tq_{t+h}$
is bounded by $C/T$ uniformly in $h$. To verify this, first
consider $d_ta_t$. Gaussian moment factorization bounds the
covariance of two lag-$h$ products separated by $k$ by
$C(r^{|k|}+r^{|k-h|}+r^{|k+h|})$ with $r=\max\{\rho,|\theta|\}<1$.
Indeed every term remaining after subtraction of the product of
expectations contains a covariance across the two pairs.
Conditional on $\mathcal E,F$, the $z_t$ are independent centred
normals. Products involving $z_t$ at disjoint pairs have zero
conditional covariance. There are only $O(T)$ overlapping pairs
for each $h$, with uniformly bounded moments. For $h=0$ the
conditional mean of $z_t^2$ is $n^{-1}\sum_i\varepsilon_{it}^2$,
whose covariance at lag $k$ is $O(\theta^{2|k|}/n)$.
These bounds establish the assertion.

For any fixed $C_1$, the expected sum of
$|\tilde\gamma_h-E\tilde\gamma_h|$ over $0\le h\le C_1T^{1/3}$
is $O(T^{-1/6})$. This controls the stochastic error uniformly
over the required bandwidths. Since
$E\tilde\gamma_h=(1-h/T)\gamma_h$ and the covariances have a
common summable bound, $b\xrightarrow{P}\infty$ implies
\[
 T^{-1}q'K(b)q\xrightarrow P 1+L(\theta)+2L(\rho\theta).
\]
Division by the squared limiting denominator proves
\eqref{eq:gpy-ratio}. When $\theta=0$, all off-diagonal population
covariances vanish. In that case the argument needs only
$b\ge1$ and $b=O_P(T^{1/3})$.

\subsection{The feasible bandwidth}
For \eqref{eq:gpy-bandwidth}, define
$J_{ts}^{(Q)}=|t-s|\I{1\le|t-s|\le Q_T}$.
Since $\|J^{(Q)}\|_{\rm op}=O(Q_T^2)$, replacing $u$ by $a$ in
$u'J^{(Q)}u/T$ costs $O_P(Q_T^2/\sqrt T)=o_P(1)$ by
\eqref{eq:gpy-score-replacement}. The uniform lag variance bound
for the Gaussian process $a_t$ gives the same order for the
weighted sum of sample autocovariance errors. The Bartlett argument
applies to the denominator of the pilot. Thus
\[
 \frac{u'J^{(Q)}u}{T}\xrightarrow P
       \frac{2\theta}{(1-\theta)^2},\qquad
 \frac{u'K(T^{1/3})u}{T}\xrightarrow P L(\theta).
\]
For $\theta>0$, $b/T^{1/3}\xrightarrow{P}\{6\theta^2/(1-\theta^2)^2\}^{1/3}$.
For $\theta=0$, $b=o_P(T^{1/3})$ and the lower bound is 10.
The preceding zero-lag argument already gives the variance limit.

For completeness, the feasible width also diverges when $\theta=0$.
Write $m=Q_T$, $J_m=J^{(Q)}$ and $L_0=\Lambda(\Lambda'\Lambda)^{-1}$.
Using $\widehat{\mathcal E}\hat\Pi=0$ gives
\[
 \hat M F=\widehat{\mathcal E}(\Pi-\hat\Pi)L_0-\hat M U L_0
         =-M\mathcal E L_0+O_P(T^{-1/2})
\]
in Frobenius norm by the projection bounds and
$\|L_0\|_{\rm op}=O_P(n^{-1/2})$. Consequently
\[
 e=u-a=-\hat P a-M\mathcal E\Pi v-\Delta\hat M Xv+O_P(T^{-1/2}).
\]
We have $\|J_m\|_{\rm op}=O(m^2)$ and
$\|J_m a\|=O_P(\sqrt{Tm^3})$. Since $P$ is independent of $a$
and has fixed rank, $\|P J_m a\|=O_P(m^2)$. The projection rates
give $\|\hat P J_m a\|=O_P(m^2)$ and $\|\hat P a\|=O_P(1)$.
Also $a'J_m Xv=O_P(Tm^2)$ by conditioning on $X$.
Conditional on the design, $a'J_m\mathcal E\Pi v$ has mean zero
since $\operatorname{tr}(J_m)=0$, and variance
$O_P(\|J_m\|_F^2/n)$ by Gaussian moments and
$\|\Pi v\|=O_P(n^{-1/2})$. Since $\|\mathcal E\Pi v\|=O_P(1)$,
$\|Xv\|=O_P(T)$ and $\|e\|=O_P(1)$, these bounds yield
\[
 u'J_m u-a'J_m a=2a'J_m e+e'J_m e
 =O_P(m^2)=o_P(\sqrt{Tm^3}).
\]
The components of $a$ are independent $N(0,\bar\sigma_n^2)$.
Since $\operatorname{tr}(J_m^2)\sim(2/3)Tm^3$ and
$\|J_m\|_{\rm op}/\|J_m\|_F\to0$, diagonalizing $J_m$ and applying
the Lyapunov central limit theorem gives
\[
 \frac{u'J_m u}{\sqrt{Tm^3}}\overset{d}{\longrightarrow}N(0,4/3),
 \qquad
 \frac b m\overset{d}{\longrightarrow}(2\chi_1^2)^{1/3}.
\]
The latter limit has no mass at zero, which proves the assertion.

\subsection{The two projection comparisons}
We establish the variance limits for the two modifications reported in Table~\ref{tab:gpy-diagnostic}.
When $F\mathbf 1_2$ is omitted from the regressor, the calculation
above applies with $d_t=1$. The denominator then converges to 2
after normalization, and the leading score is $a_t+z_t$.
For the original regressor with $\hat Z=\hat M X\hat N$ in both
parts of \eqref{eq:gpy-law}, $\|\hat Z\|_F^2/(nT)\xrightarrow{P}2$ by the
projection rates. Its normalized score vector is
$(\hat M X\odot\widehat{\mathcal E})v$. We verify that its distance
from $a+z$ is $O_P(\sqrt{\log T})$.

First, $\|\hat M d-\mathbf 1_T\|=O_P(1)$ and
$\max_t|u_t|=O_P(\sqrt{\log T})$, giving the bound for the common
component. The same bound for $B_F$ follows from
$\max_t\|(\hat M B_F)_{t\cdot}\|=O_P(\sqrt{\log T})$. In fact,
$\max_t\|\hat P_{t\cdot}\|=O_P(\sqrt{\log T/T})$ by comparison
with $P$. Finally,
$\|(\hat P-P)\Xi\|_F=O_P(1)$, so its contribution paired with
$\widehat{\mathcal E}/\sqrt n$ is $O_P(1)$ in norm.
For $P\Xi$, the term paired with $\mathcal E/\sqrt n$ has conditional
expected squared norm bounded by $C\|P\Xi\|_F^2/n=O_P(1)$ given the
design. The remaining part is bounded by
$\max_t\|(P\Xi)_{t\cdot}\|\,\|\widehat{\mathcal E}-\mathcal E\|_F/\sqrt n
=O_P(\sqrt{\log T})$. Thus both comparisons yield the same limiting
variance $V_{\rm JK}$ in the two designs by the Bartlett argument.
\hfill$\square$